\documentclass[11pt,a4paper,DIV=12,numbers=noenddot,sfdefaults=off]{scrartcl}
\pdfoutput=1

\usepackage[utf8]{inputenc}
\usepackage[T1]{fontenc}
\usepackage{lmodern}

\usepackage{amsmath,amsfonts,bbm,latexsym,amssymb}
\usepackage{braket}
\usepackage{bm}
\usepackage{slashed}
\usepackage{cancel}
\usepackage{MnSymbol}

\usepackage{graphicx}
\usepackage{epsfig}
\usepackage{grffile}
\usepackage{float}
\usepackage{placeins}
\usepackage{pdflscape}
\usepackage{booktabs}
\usepackage{array}
\usepackage{makecell}
\usepackage{subcaption}

\usepackage[normalem]{ulem}
\usepackage{comment}
\usepackage{fancyvrb}
\usepackage{soul}
\usepackage{xspace}
\usepackage[dvipsnames]{xcolor}

\usepackage[format=plain,labelfont={bf},font={small}]{caption}
\usepackage{authblk}

\usepackage{orcidlink}

\DeclareOldFontCommand{\rm}{\rmfamily}{\mathrm}
\DeclareOldFontCommand{\bf}{\bfseries}{\mathbf}
\DeclareOldFontCommand{\it}{\itshape}{\mathit}
\DeclareOldFontCommand{\sf}{\sffamily}{\mathsf}
\DeclareOldFontCommand{\tt}{\ttfamily}{\mathtt}
\DeclareOldFontCommand{\sl}{\slshape}{\mathit}
\DeclareOldFontCommand{\sc}{\scshape}{\mathrm}

\usepackage[
  backend=bibtex,
  bibencoding=utf8,
  sorting=none,
  url=true,
  doi=false,
  style=phys,
  biblabel=brackets,
  subentry=false,
  eprint=true,
  maxbibnames=5
]{biblatex}
\PassOptionsToPackage{
    bookmarks=true,
    linktocpage,
    colorlinks=true,
    allbordercolors=white,
    allcolors=blue
}{hyperref}

\numberwithin{equation}{section}
\newcommand{\email}[1]{\href{mailto:#1}{\nolinkurl{#1}}}

\newcommand{\beq}{\begin{eqnarray}}
\newcommand{\eeq}{\end{eqnarray}}

\definecolor{darkgreen}{rgb}{0.13, 0.50, 0.09}

\begin{document}

\titlehead{
\begin{flushright}
    KA-TP-44-2026 
\end{flushright}
}

\title{Bubble Wall Dynamics and Gravitational Wave Signals in Extended Scalar Sectors}
\date{}

\author[1]{Rafael Boto\thanks{\email{rafael.boto@kit.edu}}\orcidlink{0000-0002-9093-205X}}
\author[1]{Carlo Branchina\thanks{\email{carlo.branchina@kit.edu}}\orcidlink{0000-0001-8218-8219}}
\author[2]{Stefania De Curtis\thanks{\email{stefania.decurtis@fi.infn.it}}\orcidlink{0000-0002-9676-136X}}
\author[3,4]{Luigi Delle Rose\thanks{\email{luigi.dellerose@unical.it}}\orcidlink{0000-0002-2123-5883}}
\author[1]{Margarete Mühlleitner\thanks{\email{milada.muehlleitner@kit.edu}}\orcidlink{0000-0003-3922-0281}}
\author[5,6]{Rui Santos\thanks{\email{rasantos@fc.ul.pt}}\orcidlink{0000-0002-7948-0355}}

\affil[1]{Institute for Theoretical Physics, Karlsruhe Institute of Technology\\
76128 Karlsruhe, Germany}

\affil[2]{INFN, Sezione di Firenze, Via Sansone, 1, I-50019 Sesto Fiorentino (FI), Italy}

\affil[3]{Dipartimento di Fisica, Università della Calabria, I-87036 Arcavacata di Rende, Cosenza, Italy}

\affil[4]{INFN, Gruppo Collegato di Cosenza, Arcavacata di Rende, I-87036, Cosenza, Italy}

\affil[5]{Centro de Física Teórica e Computacional, Faculdade de Ciências, Universidade de Lisboa\\
Campo Grande, Edifício C8, 1749-016 Lisboa, Portugal}

\affil[6]{Departamento de Física, Faculdade de Ciências, Universidade de Lisboa\\
1749-016 Lisboa, Portugal}

\maketitle

\begin{abstract}
\vspace*{-1.8cm}
\noindent
The prediction of cosmological observables from a first-order electroweak phase transition requires a consistent description of the dynamics of expanding bubbles. In particular, out-of-equilibrium effects in the plasma significantly affect the wall expansion and, in turn, the predicted gravitational wave (GW) spectrum. In this work, we integrate numerical routines for bubble dynamics into the public code \texttt{BSMPT}, establishing a unified computational framework connecting the finite-temperature vacuum structure, nucleation, phase-transition dynamics and GW predictions. The Boltzmann equation describing transport in the plasma is solved using a previously developed iterative approach, which allows for a consistent inclusion of out-of-equilibrium effects. We demonstrate the framework through applications to the $\mathbb{Z}_2$-symmetric Real Singlet extension and the Real 2-Higgs-Doublet Model, performing the first systematic study of bubble dynamics in phenomenologically viable regions of the latter. We find that out-of-equilibrium effects are essential for describing stronger transitions, for which the local thermal equilibrium approximation fails to yield stationary solutions. The additional friction is crucial for a consistent description of scenarios close to the detectability threshold at LISA.

\end{abstract}

\clearpage

\tableofcontents

\section{Introduction}

The thermal history of the Universe establishes a fundamental connection between particle physics and cosmology, providing the framework to understand how the electroweak (EW) vacuum emerged in the early Universe. Interactions with a thermal bath tend to destabilise the Higgs condensate, raising the possibility that the EW vacuum was reached through a phase transition as the Universe cooled. In the Standard Model (SM), the electroweak phase transition (EWPT) is a smooth crossover \cite{Kajantie:1995kf,Kajantie:1996mn,Csikor:1998eu}, whereas theories beyond the SM (BSM) can modify the pattern of symmetry breaking and support a first-order EWPT.

Strong first-order phase transitions are particularly interesting because they connect microscopic particle-physics dynamics with macroscopic cosmological evolution. They can, for instance, provide the departure from thermal equilibrium required by one of the three Sakharov conditions \cite{Sakharov:1967dj} for successful EW baryogenesis~\cite{Kuzmin:1985mm,Cohen:1990it,Cohen:1993nk,Rubakov:1996vz,Trodden:1998ym}, and source a stochastic gravitational-wave (GW) background~\cite{Weir:2017wfa,Caprini:2018mtu}. For sufficiently strong transitions, the signal may be detectable by upcoming space-based interferometers such as the Laser Interferometer Space Antenna (LISA) \cite{2017arXiv170200786A,Cutting:2018tjt,Guo:2020grp,Schmitz:2020syl,Caprini:2024hue}, providing a potential probe of new physics at the electroweak scale complementary to collider searches.

A quantitative connection between a particle-physics model and its cosmological relics requires following the transition from the identification of its phases, through the nucleation of true-vacuum bubbles, to their dynamical evolution. 
Nucleated bubbles expand through the surrounding plasma sustained by the pressure difference between the phases, driving the species coupled to the scalars out of thermal equilibrium. The back-reaction of the perturbed plasma generates a friction opposing the wall acceleration. When it balances the driving force, the wall approaches a terminal velocity $v_w$, with stationary scalar and plasma spatial profiles\footnote{By plasma profile, the temperature and fluid velocity profiles are meant.} in its rest frame.

The study of vacuum decay in multi-scalar theories has long been a major computational issue. Over the past decade, dedicated numerical codes have been developed for thermal phase transitions \cite{Wainwright:2011kj,Masoumi:2016wot,Athron:2019nbd,Sato:2019wpo,Guada:2020xnz,Bardsley:2021lmq,Basler:2024aaf,Athron:2024xrh,Matuszak:2026xsz}, making these calculations increasingly accessible. Among these, \texttt{BSMPT}~\cite{Basler:2018cwe,Basler:2020nrq,Basler:2024aaf} provides a tool for the determination of both bubble nucleation and of the GW spectrum. Connecting these two stages, however, requires knowledge of the dynamics. 
The interplay of scalar and plasma profiles governs the redistribution of the energy released during the transition and the efficiency of the different GW production mechanisms. Likewise, EW baryogenesis depends on space-dependent field configurations and CP-violating transport to generate a baryon asymmetry.
A treatment of the wall dynamics is therefore essential, yet in the current \texttt{BSMPTv3} version the wall velocity $v_w$ must be supplied externally, or fixed through approximate formulae, to set the relevant fluid profiles.

A first-principles determination of the dynamics remains a major challenge. 
The plasma-wall system is described by coupled scalar equations of motion, hydrodynamic conservation laws, governing the plasma profiles, and Boltzmann equations, capturing the
 departure from local equilibrium. Solving the integro-differential Boltzmann equations is the main computational bottleneck. Traditionally, moment-based methods have been used to reduce them to a network of fluid equations, but commonly used truncations \cite{Moore:1995si,Moore:1995ua} have been recently shown to produce unphysical features and yield  unreliable predictions for the bubble wall friction~\cite{Laurent:2020gpg, Dorsch:2021nje,DeCurtis:2022hlx}. 
A simplification frequently adopted consists in assuming local thermal equilibrium (LTE) for the plasma species, avoiding the Boltzmann equation altogether. Although it provides valuable insights, the LTE approximation is insufficient for a reliable description of the wall dynamics, as out-of-equilibrium (OOE) effects can significantly alter the results~\cite{DeCurtis:2023hil,DeCurtis:2024hvh,Ekstedt:2024fyq,Krajewski:2024zxg,Branchina:2025adj,Krajewski:2026kcm,Branchina:2026nql,Dorsch:2026lmo}.

Significant progress has been made recently with the development of a numerical method that allows one to solve the Boltzmann equation from first principles without resorting to any simplifying ansatz \cite{DeCurtis:2022hlx}. The approach is based on an iterative technique, where the collision integral, the most challenging computational step, is evaluated through successive approximations. Further developments substantially reduced the computational cost \cite{DeCurtis:2023hil, DeCurtis:2024hvh}, enabling applications to a simple BSM model \cite{Branchina:2025jou,Branchina:2025adj,Branchina:2026nql}, which has shown the efficiency of the method in extensive parameter scans.

In this work, we integrate the numerical routines for bubble wall dynamics developed in Refs.~\cite{DeCurtis:2022hlx,DeCurtis:2023hil,DeCurtis:2024hvh,Branchina:2025jou,Branchina:2025adj,Branchina:2026nql} into \texttt{BSMPT}~\cite{Basler:2018cwe,Basler:2020nrq,Basler:2024aaf}, fully connecting the two previously separate codes. This establishes, for the first time, a single self-consistent framework for the study of the EWPT linking all the stages of computation: from the finite-temperature scalar potential and the determination of its minima, through bubble nucleation and non-equilibrium wall dynamics, to the resulting GW spectrum. The unified code will be released in a follow-up of the present paper as program version \texttt{BSMPTv5}.

This represents an important advance over previous analyses and implementations, which have typically either focused on the static properties of the transition (phase tracing and nucleation), and determined the GW spectrum by taking  fixed values or simplified estimates for the wall velocity (see e.g.~\cite{Kakizaki:2015wua,Hashino:2016xoj,Beniwal:2017eik,Dorsch:2016nrg,Ellis:2018mja,Ellis:2022lft,Biekotter:2022kgf,Aoki:2023lbz,Basler:2024aaf,Athron:2024xrh,Lee:2025hgb,Bittar:2025lcr,Matuszak:2026xsz,Biermann:2026wzh}), or have focused on the determination of the dynamical plasma-wall solution, while taking the initial conditions at nucleation from external sources (see e.g.~\cite{Kozaczuk:2015owa,Laurent:2020gpg,Friedlander:2020tnq,Lewicki:2021pgr,Laurent:2022jrs,Ekstedt:2024fyq,Branchina:2025adj,Krajewski:2026kcm,Branchina:2026nql,Dorsch:2026lmo}).
We demonstrate the framework and its impact on the resulting GW spectrum through the application to two different models. We first consider  the $\mathbb{Z}_2$-symmetric singlet extension of the SM (SSM), without imposing any external constraints. This provides both a benchmark against existing results and a test-bed for investigating the conditions that maximise the GW signal.
We then turn to the Real 2-Higgs-Doublet Model (R2HDM), where we impose theoretical and experimental constraints, and present the first systematic study of bubble dynamics in phenomenologically viable parameter regions of the model. 

The remainder of the paper is structured as follows.  Section \ref{sec: dynamics} introduces the framework used to describe the dynamics of the phase transition, including the hydrodynamic, scalar-field, and Boltzmann equations. In Section \ref{sec:program}, we describe the implementation of this framework and its integration into the \texttt{BSMPT} computational pipeline. We apply the framework to the SSM in Section \ref{sec:rxsm}, where we discuss the resulting bubble dynamics and GW signature. Section \ref{sec:2hdm} is devoted to the R2HDM application, starting with an introduction of the model and the constraints imposed, and followed by a presentation of our results. We consider both one-step and multi-step phase transitions. Section \ref{sec:conclusions} provides the conclusions, while Appendix \ref{sec: GW appendix} contains additional material on the wall velocity dependence of the GW signal.

\section{From Nucleation to Steady-State Bubbles: Dynamics of the Phase Transition}
\label{sec: dynamics}

After nucleation, the dynamical evolution of a bubble in the plasma is governed by its interaction with the surrounding particles. Initially, the bubble experiences a stage of accelerated expansion driven by the pressure difference between the two phases across the wall. The presence of the expanding bubble pushes the plasma out of equilibrium, triggering a back-reaction from it. In fact, to ensure energy-momentum conservation, non-trivial temperature and velocity profiles, $T(z)$ and $v_p(z)$, respectively, are developed along the direction of wall propagation (chosen to be the $z$-axis here), such that the equilibrium properties become local. Furthermore, the field-dependent nature of particle masses is such that, across the phase transition front, non-vanishing scalar field gradients drive the distribution functions of species coupled to the wall away from local equilibrium.

These effects generate a friction that hinders the acceleration and deforms the scalar field profiles, as compared to those emerging from the bounce at nucleation. If the generated friction is strong enough as to counterbalance the outward pressure, a stationary regime sets in, where the bubble keeps expanding at a constant velocity, the bubble wall velocity $v_w$, and the plasma profiles $T(z)$ and $v_p(z)$ freeze (in a frame co-moving with the bubble). Conversely, if the transition was too strong for the plasma to build up enough friction and match the outward pressure, the wall would keep accelerating indefinitely to the speed of light, $v_w = 1$. This case is typically referred to as that of a "runaway" bubble.

In the approach described below, we assume that a stationary regime has been reached, and write down a set of equations to determine the corresponding solution. The approach we follow is Boltzmann-based \cite{Moore:1995si,Moore:1995ua}, that is we describe thermalisation through a set of Boltzmann equations, which include the major source of friction for non-relativistic walls. As recently shown in \cite{Ai:2025bjw, Ramsey-Musolf:2025jyk}, other sources of friction, which are greatly suppressed in the non-relativistic regime and are at present hardly included in the Boltzmann approach, become relevant for ultra-relativistic bubbles and tend to stop the acceleration somewhere at $v_w\lesssim 1$, i.e.~before the wall reaches the exact runaway limit. As such, when a solution cannot be found within our approach, we conclude that the transition is an ultra-relativistic detonation, rather than a runaway. In such cases, we set the velocity to the representative value of $v_w=0.95$ and proceed to the calculation of the gravitational wave spectrum. We checked that the results in this regime only bear a mild dependence on the precise value chosen for $v_w$ by comparing to the GW signal obtained with $v_w = 0.99$. 

Within our approach, the equations we have at our disposal to describe the stationary solution discussed above can be divided in three groups: (i) hydrodynamic equations enforcing conservation of energy and momentum, (ii) equations of motion for the scalar fields and (iii) transport equations describing the evolution of the species distribution functions, in particular their deviation from thermal equilibrium. We briefly review them in the following.

\subsection{Hydrodynamic Description of the Plasma}

\subsubsection{Hydrodynamic Equations}
The basic ingredient to derive the hydrodynamic equations for the plasma is the stress-energy tensor 
\begin{equation}
T_{\mu\nu}^{pl}=\sum_i\int\frac{d^3k}{(2\pi)^3 2 E_k}k_\mu k_\nu\, f_i(k,x), 
\label{eq: stress tensor plasma}
\end{equation}
where the sum extends over all the species in the plasma with distribution functions $f_i(k,x)$. For each of them, we conveniently separate an LTE distribution $f_{0,i} (k,x)$ from deviations $\delta f_i (k,x)$ with respect to it,
\begin{equation}
\label{eq: distribution function splitting}
 f_i(k,x) = f_{0,i}(k,x) + \delta f_i(k,x), 
\end{equation}
with 
\begin{equation}
\label{eq: LTE distribution function}
f_{0,i}(k,x)=\frac{1}{e^{\beta(x)k^\mu u_{\mu}(x)}\pm 1}\,,
\end{equation}
where the $\pm$ sign refers to bosons and fermions, respectively, and $u_\mu \equiv \gamma(1, \vec v_p)$ is the plasma four-velocity, with $\gamma$ denoting the Lorentz factor.

By Lorentz-invariance, the equilibrium stress-energy tensor takes the perfect-fluid form
\begin{equation}
\label{eq: lte stress tensor}
T_{\mu \nu}^{^{\rm LTE}} = w\, u_\mu u_\nu - g_{\mu \nu}\, p\,,
\end{equation}
where $p$ is the pressure and $w$ the enthalpy density.
Indicating collectively with $\phi=(\phi_1,\dots,\phi_n)$ the $n$ fields participating in the transition, the pressure $p$ in a phase at temperature $T$ is given by the thermal contribution to the effective potential evaluated at $\phi=\bar\phi_{_T}\equiv \braket{\phi}_{T}$, 
\begin{equation}
\label{eq: V_T}
p=-V_{\text T}(\bar \phi_{_T},T)=T\sum_i (\mp\,  n_i ) \int \frac{d^3p}{(2\pi)^3} \ln \left(1\mp e^{-E_i(\bar\phi_{_T})/T}\right), 
\end{equation} 
where the sum is over all the fields that couple to the scalars (the upper/lower signs are for bosons/fermions, respectively), with $n_i$ degrees of freedom and 
\begin{equation}
E_i(\bar\phi_{_T}) = \sqrt{p^2+m^2_i(\bar\phi_{_T})}
\end{equation}
the corresponding energy. The energy density $e$, the enthalpy density 
\begin{eqnarray}
w = e + p = T\,\partial_{_T} p,
\end{eqnarray}
and the entropy density 
\begin{eqnarray}
s=\partial_{_T}p
\end{eqnarray}
are then obtained from $p$. 

The stress-energy tensor of the scalar fields is given by
\begin{equation}
T^{\phi}_{\mu \nu}= \sum_{j=1}^n \left[\partial_\mu \phi_j \partial_\nu \phi_j -g_{\mu \nu}\frac{(\partial \phi_j)^2}{2}  \right] + g_{\mu\nu} V_{T=0}(\phi) , 
\label{eq: stress tensor scalars}
\end{equation}
where $V_{T=0}$ is the zero-temperature effective potential. The total stress-energy tensor of the system is then given by the sum of the two components, 
\begin{equation}
T_{\mu\nu} = T^{pl}_{\mu \nu} + T^{\phi}_{\mu \nu}\,.
\end{equation}
For a planar wall expanding in the $z$-direction, the hydrodynamic equations are obtained imposing the conservation of the corresponding energy-momentum tensor components $T^{30}$ and $T^{33}$,
\begin{equation}
\partial_z T^{30} = 0\,, \qquad \partial_z T^{33} = 0\,. 
\label{eq: stress tensor conservation}
\end{equation}
Integration of the two equations above yields
\begin{align}
		\label{eq: hydro eq 1}
		T^{30} \equiv w\, \gamma^2 v_p + T^{30}_{\rm OOE} = c_1, \\
		\label{eq: hydro eq 2}
		T^{33} \equiv \sum_{j=1}^n\frac{(\partial_z \phi_j)^2}{2} - V(\phi, T) + w\, \gamma^2 v_p^2 + T^{33}_{\rm OOE} = c_2,
\end{align}
where $T^{\mu\nu}_{\rm OOE}$ stands for the OOE contributions to $T_{\mu\nu}^{pl}$, namely $T_{\mu\nu}^{pl}= T_{\mu\nu}^{\rm LTE} + T_{\mu\nu}^{\rm OOE}$, and   
\begin{eqnarray}
V(\phi,T)= V_{T=0} + V_T = V_{T=0} - p
\end{eqnarray}
is the finite-temperature effective potential.  The integration constants $c_{1/2}$ are determined by the asymptotic values of the plasma velocity and temperature, $v_{ \pm}$ and $T_{\pm}$, respectively, and in turn from $T_{\pm}$ the asymptotic minima $\phi_{\pm}$  in the two phases at large $z$ are found. As is typical in the literature, we use the subscript $+$ for quantities in front of the wall, and the subscript $-$ for quantities behind it.

Integrating the  conservation equations across the bubble wall, and demanding that the field gradients and the OOE contributions vanish sufficiently far away from it, the velocity and temperature on the two sides are found to be related by the matching conditions 
\begin{equation}
\label{eq: matching eq}
v_+ v_- = \frac{p_+ - p_-}{e_+ - e_-}\,, \qquad \qquad
\frac{v_+}{v_-}= \frac{e_-+ p_+}{e_+ + p_-}\,. 
\end{equation}
In the equations above, we performed the usual redefinition of the pressure $p\to p-V_{T=0}$. Similarly, for the energy density $e \to e + V_{T=0}$, while the enthalpy $w  = e+p$ remains unaffected.

All the quantities appearing here are determined from the effective potential, as shown above. However, without loss of generality the matching equations \eqref{eq: matching eq} can be conveniently re-expressed in the form usually found in the literature by writing
\begin{equation}
\label{eq: splitting p}
	p_\pm=\frac13 a_\pm T_{\pm}^4-\epsilon_\pm\,.
\end{equation}
The functional form in \eqref{eq: splitting p} mimics the bag equation of state \cite{Espinosa:2010hh}, though $a$ and $\epsilon$ are generic temperature-dependent parameters, and the splitting \eqref{eq: splitting p} does not entail an assumption on the equation of state governing the plasma.  To keep the bag-type form of the enthalpy density 
\begin{eqnarray}
w_\pm = 4/3 \,a_\pm\,T_\pm^4
\end{eqnarray}
and the energy density
\begin{eqnarray}
e_\pm= a_\pm\, T_\pm^4 + \epsilon_\pm
\end{eqnarray}
on the two sides of the wall, 
we choose $a$ and $\epsilon$ to satisfy the condition
\begin{equation}
T^4\partial_{_T} a/3 - \partial_{_T}\epsilon = 0\,
\label{eq: splitting condition}
\end{equation}
in both phases. This is such that 
\begin{eqnarray}
\epsilon_\pm = (e_\pm - 3 p_\pm)/4 = w_\pm/4 -  p_\pm\,,
\end{eqnarray}
and it is thus understood to be the trace of the stress-energy tensor for homogeneous fields $\phi_\pm \equiv \braket{\phi}_{_{T=T_\pm}}$ in each of the phases. Plugging \eqref{eq: splitting p} in \eqref{eq: matching eq} finally yields
\begin{equation}
\label{eq: matching eq alpha-r}
v_+ v_- = \frac{1-(1-3\alpha_+)r}{3-3(1+\alpha_+)r}, \qquad
\frac{v_+}{v_-}= \frac{3+(1-3\alpha_+)r}{1+3(1+\alpha_+)r},
\end{equation}
where 
\begin{equation}
\label{eq: alpha and r}
\alpha_+\equiv (\epsilon_+-\epsilon_-)/a_+ T_+^4, \qquad\quad r\equiv a_+ T_+^4/a_- T_-^4.
\end{equation}
The quantity $\alpha_+$ gives a measure of the variation of ${\rm Tr}(T_{\mu\nu})$ between the two phases, while $r$ measures the ratio of enthalpies.  
Far away from the bubble wall, all perturbations die out and the scalar contribution reduces to a constant that is incorporated in $T_{\mu\nu}^{^{\rm LTE}}$ through the shifted $p$ and $e$. 
Since no other length scale is present, assuming spherical symmetry in this regime, the plasma profiles evolve according to a self-similar dynamical solution, where quantities only depend on the dimensionless variable $\xi = r/t$, with $r$ the distance from the centre of the bubble and $t$ the time from nucleation. In terms of the coordinate $\xi$, the wall is located at $\xi_w = v_w$. 

Projecting the equation $\partial_\mu T^{\mu\nu}_{_{\rm LTE}}=0$ along the fluid flow and in the orthogonal direction, $u_\nu \partial_\mu T^{\mu\nu}_{_{\rm LTE}}=0$ and $\bar u_\nu \partial_\mu T^{\mu\nu}_{_{\rm LTE}}=0$ with $\bar u_\mu$ such that $\bar u_\mu u^\mu =0$ and $\bar u^2=1$, we find the equations satisfied by the plasma in this regime (from now on we use $v_p$ for $|\vec v_p|$)
\begin{align}
	(\xi - v_p)\frac{\partial_\xi e}{w}&=2\frac{v_p}{\xi}+\left(1-\gamma^2v_p(\xi-v_p)\right)\partial_\xi v_p,\\
    \label{eq: eq diff plasma intermediate}
	(1-v_p\,\xi)\frac{\partial_\xi p}{w}&=\gamma^2(\xi-v_p)\partial_\xi v_p.
\end{align}
Using the definition of the speed of sound, $c_s^2=dp/de$, we can write the equations explicitly for $v_p(\xi)$ and $T(\xi)$ as 
\begin{align}
	\label{eq: diff eq plasma 1}
	2\frac{v_p}{\xi}&=\gamma^2(1-v_p\,\xi)\left(\frac{\mu^2}{c_s^2}-1\right)\partial_\xi v_p,\\
	\label{eq: diff eq plasma 2}
	\partial_\xi T&=\gamma^2\mu\, T\,\partial_\xi v_p,
\end{align}
where $\mu$ is the Lorentz-transformed fluid velocity 
\begin{equation}
	\mu(\xi, v_p)=\frac{\xi-v_p}{1-\xi v_p}.
\end{equation}

From the various ingredients recalled above, we see that consistent solutions to the hydrodynamic equations require that the profiles $T(z)$ and $v_p(z)$ obtained from \eqref{eq: hydro eq 1} and \eqref{eq: hydro eq 2}, which at large $z$ freeze to $T_\pm$ and $v_\pm$, are matched to the self-similar dynamical profiles that characterise the evolution of an unperturbed plasma. Depending on the velocity of the bubble wall, three classes of solutions can be found. We briefly review them and describe their main properties in the following.

\subsubsection{Hydrodynamic Regimes}
\label{sec: general overview}

To give an account of the various hydrodynamic regimes, we discuss here how the solution to the set of equations introduced in the previous section evolves with the wall velocity. For further details, we refer to Refs.~\cite{Espinosa:2010hh,Gyulassy:1983rq}.

In addition to $v_w$, two other reference velocities are needed to classify the solution: the speed of sound inside the plasma, $c_s^-$, which is determined from the potential as 
\begin{eqnarray}
c_s^-= \left[s/(T\partial_{_T}s)\right]_- =  \left[\partial_{_T}V/(T\partial_{_T}^2V)\right]_-\,,
\end{eqnarray}
and the so-called Jouguet velocity $v_{_J}$, which is defined as follows. Given $\alpha_+$, in terms of $v_\pm$, the matching conditions \eqref{eq: matching eq} admit two classes of solutions, one with $v_+>v_-$, and another with $v_+<v_-$. On the first branch, the function $v_+(v_-)$ has a minimum at $v_- = c_s^-$. This defines the Jouguet velocity
\begin{eqnarray}
v_{_J} = v_+(c_s^-)\big|_{\alpha_+}\,.
\end{eqnarray}

With these ingredients at hand, we are now in the position to discuss the types of hydrodynamic profiles. 

\paragraph{Deflagration.} For subsonic bubbles, $v_w<c_s^-$, the solution is called a deflagration. The plasma behind the wall is unperturbed, so $v_-$ corresponds to the wall velocity. The expanding bubble generates a shock ahead of it, so the plasma is perturbed in the shell between the wall, located at $\xi = \xi_w$, and the shock front, at $\xi=\xi_{sh}$. In front of it, all perturbations discontinuously die out, and the plasma is unperturbed for $\xi>\xi_{sh}$. Using, as for the wall, the $\pm$ subscript for quantities on the two sides of the shock, we then have $T_{sh,+}=T_n$, with $T_n$ the nucleation temperature.
Entering the shell from the outside, and further evolving toward $\xi_w$, the plasma is heated up and decelerated, so at the front we have $T_{sh,+}<T_{sh,-}$,  $v_{sh, +} > v_{sh,-}$, and also $T_+>T_{sh,-}$. 
Overall, the solution can be pictured as a "slow" wall following a compression wave. Crossing the wall toward the inside, the plasma is accelerated, $v_- > v_+$, and the temperature is lowered, $T_-<T_+$. This comes at the expense of the enthalpy, and indeed one finds $r < 1$. The relative magnitude of $T_-$ and $T_n$ cannot be determined in general. 

\paragraph{Hybrid.} For $c_s^-\le v_w< v_{_J}$ the solution is called hybrid, since it has both properties of deflagrations and detonations (which we will discuss in a moment). 
Hybrid walls are preceded by a shock front and are followed by a rarefaction wave.
Properties of the shock front and within the shock shell are the same as for deflagrations. The matching at the bubble wall follows the $v_- > v_+$ branch as well. The crucial difference with deflagrations is that the supersonic wall does not sweep away all perturbations, and the latter slowly decrease behind it. On hybrid solutions, it is always assumed\footnote{There is no conclusive proof at present that hybrid solutions with $v_->c_s^-$ are not allowed, but various arguments suggest these cannot be realised \cite{Laine:1993ey,Kurki-Suonio:1995rrv,Barni:2025mud}.} that $c_s^- = v_-$. Besides the fact that $v_w$ does not correspond to $v_-$, hybrids share many similarities with deflagrations at the computational level\footnote{Although the wall velocity for hybrids does not directly correspond to either $v_-$ or $v_+$, it determines the Lorentz transformation between the wall and plasma frames, thus entering Eqs.~(\ref{eq: diff eq plasma 1}) and (\ref{eq: diff eq plasma 2}).}, and it is common to refer to them as (supersonic) deflagrations.

\paragraph{Detonation.} When $v_w\ge v_{_J}$ the solution is called a detonation. For this combustion regime, the plasma ahead of the wall is unperturbed, and it is followed by a rarefaction wave. As such, the temperature in front of the wall coincides with the nucleation temperature, $T_+ = T_n$, and $v_+$ is identified with the bubble wall velocity, $v_+=v_w$. As particles get inside the wall, they are decelerated from $v_+$ to $v_- < v_+$, while the temperature behind the wall is $T_->(a_+/a_-)^{1/4}\, T_+$. In fact, the deceleration is compensated by an increase in enthalpy, and since in most cases we expect $a_+>a_-$, it typically leads to a heating of the plasma. 

\subsection{Scalar Equations of Motion}
\label{sec: scalar EoMs}

For a stationary wall with slowly varying scalar fields $\phi_j$, having large widths $L_j$ (i.e.~length scale of variation) compared to the mean free path $l\sim1/T$ of particles in the plasma, the equations of motion (EoMs) read\footnote{The additional contributions  beyond the WKB approximation found in~\cite{Ai:2025bjw,Ramsey-Musolf:2025jyk} become relevant only in the $v_w\to 1$ limit and are omitted.}~\cite{Moore:1995ua,Moore:1995si} 
\begin{equation}
\label{eq: scalar EOMs}
{\rm EoM}_j \equiv - \partial^2_z \phi_j + \frac{\partial V}{\partial \phi_j} + F_j^{\rm OOE}(z) = 0\,.
\end{equation}
The term 
\begin{equation}
\label{eq: F out def}
	F^{\rm OOE}_j(z) = \sum_i \mathcal F^{\rm OOE}_{ij}(z) =\sum_i \frac{n_i}{2}\frac{\partial m^2_i}{\partial \phi_j}\int\frac{d^3p}{(2\pi)^3 E_p} \,\delta f_i,
\end{equation}
where the sum over the index $i$ extends over all species in the plasma,
stands for the out-of-equilibrium contribution of all such particles, and determines the bubble-wall friction\footnote{Together with a local equilibrium term arising from the temperature gradient, see below.}.

As it emerges from the equation above, the non-equilibrium contribution of a given species to the wall dynamics is  proportional to its coupling $\partial m^2_i/\partial\phi_j$ to the wall itself, that for a typical mass term $m^2_i = (m_{0,i}^2+\sum_k\lambda_{i,k} \phi_k^2/2)$, 
where $m_{0,i}^2$ is included to account for field-independent contributions, is simply $\lambda_{i,j}\phi_j$. So, unless large discrepancies between the momentum integrals of $\delta f_i$ develop among species, only particles strongly coupled to the wall give sizeable contributions to its dynamics, with $\mathcal F^{\rm OOE}_{i_1,j}/\mathcal F^{\rm OOE}_{i_2,j}\sim \lambda_{i_1,j}/\lambda_{i_2,j}$. This point is crucial for reducing the number of Boltzmann equations that need to be solved, thereby simplifying the  problem.  

In this respect, unless the BSM sector contains additional strongly coupled species, the typical approach is to either restrict oneself to only top quark contributions or to include also the $SU(2)$ gauge bosons, assuming all other particles to be in local equilibrium.
Including $W$ bosons in a calculation that goes beyond the approximation typically adopted in the literature by including thermal masses in the Boltzmann equation\footnote{To be precise, the approximation typically adopted in the literature includes the appropriate thermal masses only in the propagators of the amplitudes entering the collision integrals, in order to screen infrared divergences. The amplitudes themselves  are evaluated using massless kinematics. As for the Liouville operator, only the $T=0$ mass is included. }, it has been recently shown that the overall friction is largely dominated by the top quark~\cite{Branchina:2026nql}. Previous results where $W$ bosons appear to provide sizeable contributions were shown to be an artifact of the
computation. Although the inclusion of thermal masses strongly damps bosonic contributions, it was shown to have a negligible effect on fermionic ones. Therefore, results obtained with only top quark perturbations and ignoring thermal masses in the Boltzmann equation were found to be reliable, with corrections of at most a few percent. 
Building on these results, in our analysis we will adopt the top-quark-only approximation and neglect thermal masses.

An approximate solution to the scalar EoMs can be found by taking a $\tanh$, i.e.~kink ansatz 
\begin{equation}
\label{eq: tanh ansatz}
\phi_j(z)=\phi_{j,+}+\frac{\phi_{j,-}-\phi_{j,+}}{2}\left[1+\tanh\left(\frac{z-z_j}{L_j}\right)\right],
\end{equation}
where we chose to orient the $z$-axis opposite to the propagation of the bubble, so the interior is found at $z>z_j$, and $\phi_{j,\pm}$ are the minima on the two sides of the wall,
\begin{equation}
\label{eq: vevs in out}
	\frac{\partial V}{\partial \phi_j}\Bigg|_{\phi_-,T_-}=0, \qquad \qquad \frac{\partial V}{\partial \phi}\Bigg|_{\phi_+,T_+}=0\,.
\end{equation} 
The scale symmetry of the problem allows to shift the coordinate $z$ so as to fix the centre of one profile, say $\phi_1$, to $z=0$, thereby setting $z_1 = 0$. Nevertheless, the $\tanh$ profile chosen here is a two-parameter-ansatz per field. In fact, despite fixing $z_1$, only the upstream temperature, and in turn $\phi_+$, is known\footnote{Independently of the combustion regime, $T_+$ is obtained from $T_n$. }. The minima inside the wall are determined from \eqref{eq: vevs in out} once $T_-$ is known, and $T_-$ is determined from \eqref{eq: matching eq alpha-r} once $v_w$ is known. Therefore, the independent unknown variables in the ansatz \eqref{eq: tanh ansatz} are the $n$ widths $L_j,\,  j=1,\dots,n$, the $n-1$ displacements $z_j,\, j=2,\dots,n$, and the wall velocity $v_w$. 

Given the $2n$-parameter $\tanh$ ansatz, one can recast the $n$ dynamical equations~\eqref{eq: scalar EOMs} into a system of $2n$ integral constraints,
\begin{align}
	P_j &= \int_{-\infty}^{+\infty} dz \,E_j \,\phi_j' = 0, \qquad \qquad  G_j = \int_{-\infty}^{+\infty} dz \,E_j \left(\frac{2\phi_j -(\phi_{j,+} + \phi_{j,-})}{\phi_{j,-}-\phi_{j,+}}\right) \phi_j' = 0\,,
\label{eq: constraints}
\end{align}
where $'$ denotes derivative with respect to $z$. 
The precise form of the constraints is not really of importance, as long as one projects the EoM onto a symmetric and an anti-symmetric function of $z-z_j$. The two integrals have a simple physical interpretation: $P_j$ represents the pressure acting on the $\phi_j$ profile, while $G_j$ is the corresponding pressure gradient (see Refs.~\cite{Moore:1995si,Moore:1995ua}). This choice of constraint is particularly suitable, as vanishing of $P_j$ is necessary for the expansion to reach a stationary regime, and $G_j=0$ fixes the width of the profile.  

When solving the equations, we find it convenient to trade the $n$ constraints $P_j$ for the combinations $P_{tot} \equiv \sum_j P_j$ and $\Delta_j \equiv P_j - P_1$. With a little algebra, the total pressure can be easily expressed as
\begin{equation}
\label{eq: Ptot}
P_{tot}=\Delta \widetilde V-\int dz\,\left(\partial_{_T}\widetilde V \right)\, T'+\int dz \, F^{\rm OOE},
\end{equation}
where $\widetilde V$ is obtained from the potential by dropping field-independent terms\footnote{Field-independent terms do not matter in Eq.~\eqref{eq: scalar EOMs}. However, when splitting $\sum _j(\partial_{\phi_j} V)\phi'_j$ into $dV/dz$ and $(\partial_{_T}V) \,T'$ to separate the potential difference from hydrodynamic friction, the two individual terms $dV/dz$ and $(\partial_{_T}V) T'$ will both contain field-independent contributions if $V$ is not replaced with $\widetilde V$ before doing so. These terms cancel between each other, but make the physical interpretation of the individual contributions in Eq.~\eqref{eq: Ptot} more obscure. For example, large negative contributions proportional to $T^4$ can be such that for deflagrations/hybrids, transitions with $\Delta V > 0$ and $\Delta \widetilde V <0 $ are found.}, 
\begin{eqnarray}
\widetilde V(\phi,T)\equiv V(\phi,T) -V (0,T) \, 
\end{eqnarray} 
so that $\Delta \widetilde V=\widetilde V(\phi_-,T_-)-\widetilde V(\phi_+,T_+) <0$ 
and $F^{\rm OOE} = \sum_j F_j^{\rm OOE} \phi_j'$. 
As thermal masses are at most included as constant terms~\cite{Branchina:2026nql} (that is, ignoring their $z$-dependence), $F^{\rm OOE}$ takes the simple form 
\begin{equation}
F^{\rm OOE}=\sum_i \frac{n_i}{2} \left(m^2_i\right)' \int \frac{d^3p}{(2\pi^3)E_p}\, \delta f_i\,.
\end{equation}
Vanishing of $P_{tot}$ ensures balance between the outward pressure $\Delta V$ and the friction $\int dz (\partial_{_T} V) \,T'+\int dz \, F^{\rm OOE}$. The advantage of exchanging the set of $P_j$ with $P_{tot}$ and $\Delta_j$ is that, numerically, we find that $P_{tot}$ depends mainly on $v_w$, and $\Delta_j$ on $z_j$.  Finally, the pressure gradients $G_j$ have an explicit $L_j^{-2}$ dependence, so each one of them mainly depends on the corresponding width. 

\subsection{Transport in the Plasma}

\subsubsection{Boltzmann Equation in the Presence of a Bubble Wall}
\label{sec: Boltzmann general}

In the bubble wall background~\eqref{eq: tanh ansatz}, the particles in the plasma experience a non-vanishing force arising from the induced space-dependence of their mass. The Boltzmann equation describing the statistical evolution of a species $i$ with distribution function $f_i$ reads (in the wall reference frame)
\begin{equation}
\label{eq: Boltzmann starting point}
\mathcal L[f_i]\equiv \left(\frac{p_z}{E_p}\partial_z-\frac{\left(m_i^2(z)\right)'}{2 E_p}\partial_{p_z}\right) f_i = - \mathcal C_i[f]\,,
\end{equation}
where $(m^2_i)' = \partial_z m^2$. The collision operator $\mathcal C_i[f]$ describes local interactions that tend to thermalise the system, and depends on the distribution functions of all the species.  

Splitting $f_i$ as in \eqref{eq: distribution function splitting}, $f_i = f_{0,i} + \delta f_i$, we can expand \eqref{eq: Boltzmann starting point} to linear order in $\delta f$ to get
\begin{equation}
\label{eq: linearised Boltzmann}
\mathcal L\left[\delta f_i\right] = \frac{p_z}{E_p}\mathcal S_i - \overline{\mathcal C}_i[\delta f]\,,
\end{equation}
where  $\overline{\mathcal C}_i[\delta f]$ is the linearised collision operator, and we used $\mathcal C[f_{0}] = 0$. The source term $(p_z/E_p) \mathcal S_i \equiv -\mathcal L\left[f_{0,i}\right]$ arises from the action of the Liouville operator on the equilibrium distribution function, 
\begin{equation}
\mathcal L\left[f_{0,i}\right] = \frac{f_{0,i}'}{E_p}\left[p_z\left(\beta'\gamma (E_p -v_p p_z) + \beta\gamma'(E_p-v_p p_z)-\beta\gamma v_p' p_z\right) -\frac{(m^2)'}{2}\beta \gamma v_p\right]\,,
\end{equation}
where, in agreement with common notation, 
\begin{equation}
f_{0,i}' \equiv \partial_{(\beta p^\mu u_\mu)} f_{0,i} = \frac{e^{\beta p^\mu u_\mu}}{\left(e^{\beta p^\mu u_\mu} \pm 1\right)^2},
\end{equation}
while the $'$ symbol on all other factors has the standard meaning of derivative with respect to $z$. 
In recent investigations \cite{DeCurtis:2024hvh}, contributions beyond linear order have been found to be negligible in the determination of the wall dynamics, and for all practical means it is sufficient to restrict to the linearised equation, as we do in the following.  

The collision operator $\mathcal C_i[f]$ gives the Boltzmann equation its integro-differential character, which is at the core of the difficulties in dealing with it. We consider here only thermalisation by $2 \leftrightarrow 2$ processes, as the latter are known to provide the main contribution to $\overline{\mathcal C}_i[\delta f]$ in this context. The collision integral is then
\begin{equation}
\label{eq: collision integral}
\mathcal C_i[f]=\frac{1}{4 N_p E_p} \sum_\alpha\int \frac{d^3 \vec k\, d^3\vec {p'}\,d^3\vec{k'}}{(2\pi)^5 2E_k \,2 E_{p'}\, 2 E_{k'}}\left|\mathcal M_{i,\alpha}\right|^2 \delta^4(p+k-p'-k')\mathcal P_i[f]\,, 
\end{equation}
where $N_p$ stands for the degrees of freedom and $E_p$ for the energy of particle $i$. The sum is over all the processes with amplitude $\mathcal M_{i,\alpha}$ that include the given particle $i$ either in the initial or in the final state.
The population factor $\mathcal P_{i}[f]$ is defined as
\begin{equation}
	\mathcal P_i[f]= f_i(p)f(k)\left(1\pm f(p')\right) \left(1\pm f(k')\right)-f(p')f(k')\left(1\pm f_i(p)\right)\left(1\pm f(k)\right)\,, 
\end{equation}
with the $\pm$ signs for bosons and fermions, respectively. The distribution functions $f$ appearing in $\mathcal P_i$ with no subscript depend on the particles involved in the process $\alpha$.

The linearised collision operator is obtained by expanding $\mathcal P_i[f]$ to linear order in $\delta f$,
\begin{equation}
\label{eq: linearised population}
\overline{\mathcal P}_i=f_{0,i}(p)f_0(k)\left(1\pm f_0(p')\right)\left(1\pm f_0(k')\right)\sum_{l\in \left(p,\,k,\,p',\,k'\right)}\frac{\mp \delta f(l)}{\left(f_0(l)\right)'}\,,
\end{equation}
where the $\mp$ sign in front of $\delta f$ is for incoming ($l=p,k$) or outgoing  ($l=p',k'$) particles, respectively. Here and in the following, we often use the short-hand notation where we only explicitly write the dependence of $f_0$ and $\delta f$ on the four-momentum, to distinguish the different contributions. The distributions are understood to also depend on coordinates. Anticipating on the notation we will use below, $\delta f(p)=\delta f(p_\perp,p_z,z)$, with $p_\perp = (p_x,p_y)$. 

Equation~\eqref{eq: linearised population} is given by the sum of four different terms: one is proportional to $\delta f(p)$ and contains the perturbation only as a multiplicative factor, while in the other ones $\delta f$ depends on one of the integrated momenta. Without loss of generality, we use this distinction to write the linearised collision operator as the sum of two structurally different terms,
\begin{equation}
\label{eq: collision_lin}
\overline{\mathcal C}_i = - \frac{f_{0,i}(p)}{E_p} \left[
\frac{\mathcal Q_i}{f'_{0,i}(p)}\delta f_i(p)  +\braket{\delta f}_i\right]\,.
\end{equation}
The term proportional to $\delta f(p)$ contains the $\mathcal Q$-kernel function 
\begin{equation}
	\mathcal Q_i\equiv  \frac{1}{4N_p}\frac{1}{(2\pi)^5}\int d^3 \vec k\, d^3\vec {p'}\,d^3\vec{k'} \sum_\alpha \overline{\mathcal R}_{i\alpha}\,,
\end{equation}
where
\begin{equation}
	\overline{\mathcal R}_{i\alpha} \equiv   \left|\mathcal M_{i,\alpha}\right|^2  \left[\frac{f_0(k) (1\pm f_0(p'))(1\pm f_0(k'))}{2E_k 2E_{p'}2E_{k'}}\right]_\alpha\,\delta^4(p+k-p'-k')\,,
\end{equation}
the subscript $\alpha$ outside the square bracket stressing that the factors inside of it depend on the species participating in the process $\alpha$. The second term in $\overline{\mathcal C}_i$ contains the integrated factors of $\delta f$, and we defined the bracket 
$\braket{\delta f}_i$ to express it. Given their different kinematic properties, we find it convenient to split the bracket into an annihilation and a scattering one, $\braket{\delta f}_i=\braket{\delta f}_{i,a} - \braket{\delta f}_{i,s}$ with
\begin{align}
	\braket{\delta f}_{i,a} &\equiv  \frac{1}{4N_p (2\pi)^5} \int d^3 \vec k\, d^3\vec {p'}\,d^3\vec{k'} \sum_\alpha \overline{\mathcal R}_{i\alpha} \left(\frac{\delta f(k)}{f'_0(k)}\right)_\alpha\,, 
\label{eq:bracket1}\\
	\braket{\delta f}_{i,s} &\equiv  \frac{1}{4N_p (2\pi)^5}\int d^3 \vec k\, d^3\vec {p'}\,d^3\vec{k'}\sum_{l=\{p',k'\}}\sum_{\alpha} \overline{\mathcal R}_{i\alpha} \left(\frac{\delta f(l)}{f'_0(l)}\right)_\alpha\,.\label{eq:bracket2}
\end{align}
The annihilation bracket $\braket{\delta f}_{i,a}$ contains contributions where the non-equilibrium distribution $\delta f$ depends on the initial state momentum $k$, whereas the scattering one is for processes where the perturbation $\delta f$ depends on one of the final state momenta, $p'$ or $k'$.  

Plugging the expression \eqref{eq: collision_lin} in the Boltzmann equation, we write it as (for $p_z\ne 0$) 
\begin{equation}
\label{eq: linearised Boltzmann final}
\left(\partial_z-\frac{\left(m_i^2\right)'}{2 p_z}\partial_{p_z}- \frac{f_{0,i}}{f'_{0,i}}\frac{\mathcal Q_i}{p_z}\right)   \delta f_i = \mathcal S_i + \frac{f_{0,i}}{p_z}\braket{\delta f}_i\,,
\end{equation}
with $\mathcal S_i$ introduced in \eqref{eq: linearised Boltzmann}.
The dependence of $\overline{\mathcal C}_i$ on integrals of $\delta f$, which in Eq.~\eqref{eq: linearised Boltzmann final} is encoded in the bracket $\braket{\delta f}_i$, represents the most complicated aspect of the equation, and prevents us from finding a closed-form analytic solution, while also making it uneasy to develop numerical approaches.

A method that addresses these issues and allows to solve the equation numerically through an iterative procedure, where the bracket contribution is refined via successive approximations, was recently proposed in Ref.~\cite{DeCurtis:2022hlx}. At each iteration, $\braket{\delta f}_i$ from the previous step is treated as a function of phase space variables only. This reduces the integro-differential equation to a first-order partial differential equation, which can be solved analytically using the method of characteristics, as reviewed below. 
The resulting $\braket{\delta f}_i$, evaluated on the solution, then serves as input for the next iteration, and the process is repeated until convergence.

As prescribed by the method of characteristics, in the approach of Ref.~\cite{DeCurtis:2022hlx} the solution to the partial differential equation \eqref{eq: linearised Boltzmann final} is determined integrating along the characteristic curves of the Liouville operator, which are found to satisfy the equations ($\tau$ is used to parametrise the curves)
\begin{align}
\label{eq: characteristic curves eq}
	\frac{dz}{d\tau}=1\,, 
	\qquad \qquad 
	\frac{dp_z}{d\tau}=-\frac{(m^2_i)'}{2p_z}\,,
	\qquad \qquad 
	\frac{dp_\perp}{d\tau}=0\,.
\end{align}
On the flow paths, the orthogonal momentum $p_\perp$ and the energy $E_z^2\equiv p_z^2+m^2(z)$ along the direction of propagation are conserved, so that 
\begin{equation}
    \mathcal L\Big|_{\rm paths} = \left(\frac{p_z}{E_p}\frac{\partial}{\partial z} -\frac{\left(m_i^2(z)\right)'}{2 E_p}\partial_{p_z}\right)_{\rm paths} =  \frac{p_z}{E_p}\frac{d}{dz}\Bigg|_{\rm paths} .
\end{equation}
Having in mind the application to a typical electroweak phase transition pattern, we consider here a mass increasing with $z$, so that $\Delta m^2\equiv m^2\big|^{z\to +\infty}_{z\to-\infty} > 0$. Equation~\eqref{eq: characteristic curves eq} defines three classes of trajectories: (i) flow paths for particles moving towards the bubble wall with large enough momentum $p_z$ that are able to cross it; (ii) flow paths for particles moving towards the bubble wall that are unable to cross it, and are reflected at $z=\bar z$ before reaching it; (iii) flow paths for particles moving away from the bubble wall. Details can be found in Ref.~\cite{DeCurtis:2022hlx}. 

Along the flow paths, the Boltzmann equation reduces to 
\begin{equation}
\label{eq:Boltzmann_paths}
	\left(\frac{d}{dz} - \frac{f_{0,i}}{f'_{0,i}}\frac{\mathcal Q_i}{p_z}\right) \delta f_i = \mathcal S_i + \frac{f_{0,i}}{p_z}\braket{\delta f}_i \ \ \longrightarrow  \ \ \left(\frac{d}{dz} - \frac{\overline{\mathcal Q}_i}{p_z}\right) \delta f_i = \overline{\mathcal S}_i\,,  
\end{equation}
where we defined 
\begin{equation}
\overline{\mathcal Q}_i =  \frac{f_{0,i}}{f'_{0,i}}\mathcal Q_i\,,\qquad \quad
\overline{\mathcal S}_i = \mathcal S_i + \frac{f_{0,i}}{p_z}\braket{\delta f}_i\,.
\end{equation}
Treating $\overline{\mathcal S}=\overline{\mathcal S}(p_\perp,p_z,z)$ as a function of phase space variables, the equation along the trajectories is easily solved. For later use, we provide here the final form of the solutions on the three classes of paths (see \cite{DeCurtis:2022hlx} for further details).  
Defining 
\begin{eqnarray}
\mathcal W(p_\perp,p_z,z) \equiv \int_{-\infty}^z\,dy \,\frac{\overline{\mathcal Q}}{p_z}\,,
\end{eqnarray}
where 
the integration is to be performed on the path\footnote{Equation~\eqref{eq: characteristic curves eq} allows us to trivially swap the parameter $\tau$ for the coordinate and use the latter to parametrise the path.} $\zeta=\{p_z(y),y\}$ connected to the point $(p_z,z)$, and omitting the species subscript for notational simplicity, the solution reads 
\begin{align}
\label{eq: Boltzmann solution 1}
\delta f =& \,e^{\mathcal W_+}\int_{-\infty}^z dy \, \overline{\mathcal S} e^{-\mathcal W_+} \,\,\,\qquad \qquad\qquad\quad\qquad\qquad\qquad\,  \text{for}\,\, p_z>0,\, E_z > M\\
\delta f =& -e^{\mathcal W_-}\int_z^{+\infty} dy \, \overline{\mathcal S} e^{-\mathcal W_-} \qquad \,\qquad\qquad\qquad\qquad\qquad  \text{for}\,\, p_z<0,\, E_z > M 
\\
\delta f =&\left(e^{\mathcal W_+}\int_{-\infty}^z dy \, \overline{\mathcal S} e^{-\mathcal W_+}\right)\theta(p_z)  \qquad\qquad\qquad\qquad\qquad  \text{for}\,\, E_z < M \nonumber\\
\label{eq: Boltzmann solution 3}
+& \left(
e^{\mathcal W_-+\Delta \overline{\mathcal W}}\int_{-\infty}^{\bar z}dy\,\overline{\mathcal S} e^{-\mathcal W_+}+e^{\mathcal W_-}\int_{\bar z}^z dy\,\overline{\mathcal S} e^{-\mathcal W_-}
\right)\theta(-p_z) \,,
\end{align}
where $M\equiv \max_z m(z)$ is the mass inside the wall, $\mathcal W_\pm$ are for the two branches with positive and negative $p_z$, respectively, and $\Delta \overline{\mathcal  W} = \mathcal W_+(\bar z)-\mathcal W_-(\bar z)$. In practice, $\mathcal W_+$ is integrated either over the flow path (i), Eq.~\eqref{eq: Boltzmann solution 1}, or the flow path (ii), Eq.~\eqref{eq: Boltzmann solution 3} before the turning point $\bar z$, while $\mathcal W_-$ is integrated either over the flow path (iii) or the flow path (ii) after $\bar z$. 

The expressions above make it particularly transparent how the iterative numerical method works. At a given step $n$, one evaluates in sequence $\left(\mathcal W_{\pm}\right)_n$ and $(\delta f_i)_n$ in the phase space $\mathcal P=\{p_\perp,p_z,z\}$ from the solutions to Eq.~\eqref{eq:Boltzmann_paths}, where in $\overline{\mathcal S}_i$ the brackets $\left(\braket{\delta f}_i\right)_{n-1}$ computed at step $n-1$ are included. Similarly, the source term also depends on the plasma and field profiles, and these were previously computed with the $n-1$ solution $(\delta f_i)_{n-1}$. Integrals of $(\delta f_i)_n$ are then evaluated to determine the refined brackets $\left(\braket{\delta f}_i\right)_n$ to be used at next iteration, as well as the back-reaction on hydrodynamic and scalar equations (see Eqs.~\eqref{eq: hydro eq 1}, \eqref{eq: hydro eq 2} and \eqref{eq: scalar EOMs}), so that the new profiles to be used at iteration $n+1$ are found.

\subsubsection{Collision Integral: Spectral Decomposition and Legendre Modes}

As mentioned in the previous section, the evaluation of the collision integral represents the most delicate issue of the whole program, irrespective of the method chosen to solve the Boltzmann equation. The approach we follow makes use of a distinction between the $\mathcal Q$-term and the brackets to isolate the more challenging part of the computation. 
The integral defining  the $\mathcal Q$-term  does not depend on $\delta f$, and it can be computed a priori once the relevant amplitudes are known.
On the other hand,
the brackets introduce a dependence on integrals of $\delta f$ and represent the real bottleneck, as they need to be re-evaluated at each step. Simplifying their expression to minimise computational complexity is crucial.

To deal with the brackets, we adopt here the spectral method proposed in Refs.~\cite{DeCurtis:2023hil,DeCurtis:2024hvh} (see also Ref.~\cite{Branchina:2026nql}). It is based on a convenient reformulation of the collision integral that allows to identify an iteration-independent kernel $\mathcal K$, which can be then computed a priori, reducing the bracket evaluation within the steps to a simple one-dimensional integration. 

Since in our numerical analysis we adopt the top-quark-only approximation, to simplify the equations in the following we present the spectral method by restricting to the out-of-equilibrium contributions of the top quark only, thereby setting $\delta f_i = 0$ for $i\ne t$. Defining the annihilation and scattering kernels 
\begin{align}
 \mathcal K_{pk}^a &=\frac{1}{(2\pi)^5}\int d^3\vec{p'} \,d^3\vec k' \sum_{\alpha\in \{\alpha_a\}}|\mathcal M_{t,\alpha}|^2\, \frac{(1\pm f_0(p'))(1\pm f_0(k'))}{2E_{p'}\,2E_{k'}}\Bigg|_\alpha \, \, \delta^4(p+k-p'-k')\,,\label{eq:Ka_top}\\
 \mathcal K_{pp'}^s &=\frac{1}{(2\pi)^5}\int d^3\vec k \,d^3\vec k'\sum_{\alpha\in \{\alpha_s\}}|\mathcal M_{t,\alpha}|^2\, \frac{e^{\beta p'^\mu u_\mu}f_0(k)(1\pm f_0(k'))}{2E_k\,2E_{k'}}\Bigg|_\alpha\,\, \delta^4(p+k-p'-k')\,,\label{eq:Ks_top}
\end{align}
with $\{\alpha_a\}$ and $\{\alpha_s\}$ the set of annihilation and scattering processes with a top quark in the initial ($\{\alpha_a\}$) or final ($\{\alpha_s\}$) state, 
the bracket $\braket{\delta f}_t$ takes the compact form  
\begin{equation}
\braket{\delta f}_{t} = \frac{1}{4 N_p} \int \frac{d^3 \vec q}{2E_q}  f_{0,t}(q) \,\mathcal K_{pq}\,\frac{\delta f_t(q)}{\left(f_{0,t}(q)\right)'}\,,
\label{eq: bracket kernel}
\end{equation}
where $\mathcal K_{pq}\equiv \mathcal K^a_{pq}-\mathcal K^s_{pq}$.

The integral kernel $\mathcal K_{pq}$ depends on\footnote{As commonly done in the literature, we ignore here the $z$-dependence of collision kernels induced by the masses and the temperature. Thermal masses are included in the denominator of propagators only as constant terms.} the magnitude of the external momentum $\vec p$ and of the integrated momentum $\vec q$, and on the relative angle $\theta_{pq}$ between the two, hence our notation $\mathcal K_{pq}\equiv \mathcal K(|\vec p\,|,|\vec q\,|,\cos\theta_{pq})$. The angular dependence can be conveniently separated through a Legendre decomposition
\begin{equation}
\label{eq: K Legendre decomposition}
\mathcal K_{pq}(|\vec p\,|,|\vec q\,|,\cos\theta_{pq})= \sum_{l=0}^\infty \frac{2l+1}{2} \mathcal G_l(|\vec p\,|,|\vec q\,|)P_l(\cos\theta_{pq})\,.
\end{equation}
Similarly, expressing both the momenta in spherical coordinates, we decompose the perturbations on the Legendre basis (same for $\delta f_t(|\vec q\,|,\cos\theta_q, z)$),
\begin{equation}
\label{eq: perturbations Legendre decomposition}
	\delta f_t(|\vec p\,|,\cos\theta_p, z)= \sum_{l=0}^\infty \frac{2l+1}{2}\psi_{l,t}(|\vec p\,|,z) P_l(\cos\theta_p)\,.
\end{equation}
Using $\cos\theta_{pq}=\cos\theta_p\cos\theta_q+\sin\theta_p\sin\theta_q\cos(\phi_q-\phi_p)$ and the orthogonality of Legendre polynomials,
we can perform the integration over the azimuthal angle $\phi_q$ and over $\cos\theta_q$ to get the expression of the bracket in the Legendre basis
\begin{equation}
\braket{\delta f}_t = \frac{\pi}{4 N_p}\int \mathcal D q\,\sum_{l=0}^\infty \frac{2l+1}{2}\mathcal G_{l,pq}\,\frac{\psi_{l,t}(q)}{\left(f_{0,t}(q)\right)'}P_l(\cos\theta_p)\,,
\end{equation}
where we defined the non-trivial integration measure $\mathcal Dq \equiv f_{0,t}(q) |\vec q\,|^2dq/E_q$.

The two individual kernels $\mathcal K^a_{pq}$ and $\mathcal K^s_{pq}$, and, with them, the combined $\mathcal K_{pq}$ as well as their respective Legendre components, are symmetric under the exchange $p\leftrightarrow q$. 
The symmetry allows us to view the bracket $\braket{\delta f}_t$ as the result of the application of a Hermitian operator $\mathcal O[g]=\sum_l \mathcal O_l[g]$ on the perturbation $\delta f_t$, given the definition of an appropriate scalar product. For instance, a suitable choice is $f\cdot g = \int \mathcal Dq \,f(|\vec q\,|)\, g(|\vec q\,|)\,$. The Legendre block operators
\begin{equation}
    \mathcal O_l[g] = \int \mathcal D q\,\, \mathcal G_{l,pq}\,  g(|\vec q\,|) 
\end{equation}
are themselves Hermitian, and can be spectral-decomposed in their basis of eigenfunctions $\{\zeta_{l,i}\}$,
\begin{equation}
\mathcal G_{l,pq}=\sum_i \lambda_{l,i}\, \zeta_{l,i}(|\vec p\,|)\zeta_{l,i}(|\vec q\,|)\,,
\end{equation}
where $\{\lambda_{l,i}\}$ is the corresponding set of eigenvalues. 
On the spectral basis, the bracket reduces to
\begin{equation}
\braket{\delta f}_t = \frac{\pi}{4 N_p}\sum_{l=0}^\infty  \sum_i \frac{2l+1}{2} \lambda_{l,i}\, \zeta_{l,i}(|\vec p\,|) P_l(\cos\theta_p)\int \mathcal D q\,\zeta_{l,i}(|\vec q\,|)\frac{\psi_{l,t}(q)}{\left(f_{0,t}(q)\right)'}\,. 
\label{eq: bracket decomposed}
\end{equation}

As anticipated, in the final expression of the bracket \eqref{eq: bracket decomposed} the remaining integration to be performed within the steps is one-dimensional. Computing the kernel $\mathcal K_{pq}$ beforehand, it can be diagonalised so that its eigenfunctions and eigenvectors are determined once and for all. This reduces the computational effort of evaluating the bracket to minimal terms, allowing to use the iterative procedure for large scans of the parameter spaces of the considered models. The extension of the method presented here to include non-equilibrium contributions from other species beyond the top quark is straightforward, and simply requires to diagonalise the appropriate number of integral kernels $\mathcal K_{pq}$. 

\subsubsection{Numerical implementation\label{sec:brackets_numerical}}

We adopt common approximations in the computation of the collision kernels $\mathcal Q$ and $\mathcal K$. Following standard practice in the literature, we use the leading-log approximation, restricting to the dominant $t$ and $u$ channel contributions to $2\to2$ processes. The corresponding amplitudes are given in Table \ref{tab:amplitudes}. 
As previously mentioned, thermal masses are only included to screen the infrared divergences of the propagators. We do so by considering the electric mass of the gluons $m_g$ and the  thermal mass of the quarks $m_q$, which are given by~\cite{Moore:1995si,Weldon:1982bn}
\begin{equation}
m_g^2=2g_s^2 T_n^2\,, \qquad  m_q^2=\frac{g_s^2}{6} T_n^2\,. 
\end{equation}

\begin{table}[t]
	\centering
	{\small
		\begin{tabular}{c|c}
			process & $|{\cal M}|^2$\\
			\hline
			\rule{0pt}{1.75em}$t \bar t \to gg$ & $\displaystyle \frac{128}{3} g_s^4 \left[ \frac{ut}{(t - m_q^2)^2} +  \frac{ut}{(u- m_q^2)^2} \right ]$\\
			\rule{0pt}{1.75em}$tg \to tg$ & $\displaystyle- \frac{128}{3} g_s^4 \frac{su}{(u-m_q^2)^2} + 96 g_s^4 \frac{s^2 + u^2}{(t - m_{g}^2)^2}$\\
			\rule{0pt}{1.75em}$tq \to tq$ & $\displaystyle192 g_s^4 \frac{s^2 + u^2}{(t - m_g^2)^2}$\\
		\end{tabular}
	}
\caption{Amplitudes for the processes relevant to the top quark in the leading-log approximation. In the $t q \to t q$ channel, the contributions from all six quarks and antiquarks have been summed up. They depend on the Mandelstam variables $s,t,u$, the strong coupling constant $g_s$ and the thermal gluon and quark masses, $m_g$ and $m_q$, respectively.}
\label{tab:amplitudes}
\end{table}

The collision kernels and the brackets are evaluated by a suitable discretisation of momentum space on a finite lattice, following Refs.~\cite{DeCurtis:2023hil,DeCurtis:2024hvh,Branchina:2026nql}. We choose the orthonormal basis ${e_m(q)}$ to have non-vanishing elements only at the grid point $|\vec q\,|_m$. Taking the scalar product $f\cdot g = \int \mathcal Dq \,f(|\vec q\,|)\, g(|\vec q\,|)\,$, this yields
\begin{equation}
	e_m(q_n)=\delta_{mn}
	\left[\frac{d|\vec q\,|_m}{dm}\frac{|\vec q\,|^2_m}{E_{q,m}} \,f_{0,t}(q_m)\right]^{-1/2}.  
	\label{eq: basis}
\end{equation}

To improve the resolution of the infrared region, and in particular to obtain an accurate reconstruction of the scattering kernel $\mathcal K^s_{pq}$, which exhibits pronounced peaks arising from forward scattering configurations $p\sim q$~\cite{DeCurtis:2024hvh,Branchina:2026nql}, the momentum grid points are distributed quadratically according to 
\begin{equation}
	\beta \,q_n = 20 \,(n/N_{\rm tot})^2 \,,
\end{equation}
with $N_{\rm tot}=100$ the total number of points, $n=1,\cdots,N_{\rm tot}$ covering the range $\beta |\vec q\,| \le 20$. On the grid, the kernel operators $\mathcal G_l$ are represented as $N_{\rm tot}\times N_{\rm tot}$ Hermitian matrices,
\begin{equation}
	\mathcal U_{l,ab}=e_a\cdot \mathcal G_l\cdot e_b\,.
\end{equation}
From their diagonalisation we obtain the eigenvalues ${\lambda_{l,i}}$ and eigenvectors ${v_{l,i}}$, hence reconstructing the eigenfunctions ${\zeta_{l,i}(q)}$ by interpolation.

As already mentioned, the collision kernels $\mathcal Q$ and $\mathcal K$ are iteration-independent and depend on the model only through the scattering amplitudes entering the collision integrals. 
Therefore, for given a model with its underlying parameters, the numerical evaluation of $\mathcal Q$ and the diagonalisation of $\mathcal K$ and/or $\mathcal G_l$ can, in general, be performed a priori. Moreover, since the amplitudes relevant for the top quark thermalisation are the QCD ones listed in Table \ref{tab:amplitudes}, the kernels are model-independent in the top-quark-only approximation. We therefore compute them only once and use them throughout our analysis for the various models.

\section{Numerical Strategy: Including the Wall Dynamics in BSMPT
\label{sec:program}
}

\subsection{State-of-the-art: Phase Transitions and Thermodynamic Parameters}

The goal of our analysis is to consistently calculate the GW  signature of the EWPT in BSM models by 
following the full pipeline from the model definition to the signal while accounting for the dynamics from first principles. 
For both models used here, namely the SSM and the R2HDM, we consider the loop-corrected effective potential including thermal corrections,
\begin{eqnarray}
V (\phi, T) = V_{\text{tree}} (\phi) + V_{\text{CW}} (\phi,T) + V_\text{T} (\phi,T) + V_\text{CT} (\phi) \,,
\end{eqnarray}
where $V_{\text{tree}}$ is the tree-level contribution, $V_{\text{CW}}$ the usual Coleman-Weinberg potential in the $\overline{\text {MS}}$ scheme, and $V_{\text{CT}}$ is the counterterm potential that we introduce for an on-shell-like  renormalisation at $T=0$, as described in previous versions of \texttt{BSMPT}~\cite{Basler:2018cwe,Basler:2020nrq,Basler:2024aaf}. Finally, the term $V_\text{T}$ stands for the thermal contribution, and, before resummation, it has the form already encountered in Sec.~\ref{sec: dynamics}. Since the analytic calculation of $V_{\rm T}$ for a generic mass term cannot be carried out, to avoid any expansion or approximation we pre-compute thermal tables by numerically evaluating $V_{\rm T}$ (and its derivative) as a function of the squared mass $m^2$ (see Eq.~\eqref{eq: V_T}), then using interpolated functions throughout the code.

The precise expressions of  $V_{\text {CW}}$ and $V_{\rm T}$ depends on the resummation scheme chosen\footnote{\texttt{BSMPT} computes the effective potential in the standard $4$D approach with leading-order high temperature resummation for scalar and longitudinal gauge boson modes. More advanced approaches to resummation have been proposed~\cite{Dolan:1973qd,Cornwall:1974vz,Espinosa:1992gq,Amelino-Camelia:1992qfe,Buchmuller:1993bq,Boyd:1993tz,Amelino-Camelia:1993rvt}, with recent developments in gap partial dressing~\cite{Curtin:2016urg,Curtin:2022ovx,Bahl:2024ykv,Bittar:2025lcr,Berthiaume:2026dkt,Qiu:2026bje,Zhao:2026tob,Munzenberg:2026pla} and 2PI methods~\cite{Klose:2026pux,Li:2026fuy}. Gauge dependence of the effective potential~\cite{Jackiw:1974cv,Nielsen:1975fs,Metaxas:1995ab,Fukuda:1975di,Vilkovisky:1984st,Fradkin:1983nw,DeWitt:1985sg,Branchina:2003ek,Gies:2006wv,Andreassen:2014eha,Andreassen:2014gha} and its impact on cosmological phase-transitions observables~\cite{Kobes:1990dc,Laine:1994zq,Patel:2011th,Garny:2012cg,Ekstedt:2020xrz,Hirvonen:2021zej,Lofgren:2021ogg,Liu:2026ask} remain an important theoretical uncertainty, and a general framework applicable to multi-field models is still lacking to the best of our knowledge. Nonetheless, the qualitative features for bubble dynamics obtained in our analysis are expected to be less sensitive to this issue~\cite{Ou:2026yos}.}, with both the Arnold-Espinosa~\cite{Arnold:1992rz} and Parwani~\cite{Parwani:1991gq} methods implemented in \texttt{BSMPT}. 
In the Parwani scheme, one-particle irreducible (1PI) daisy diagrams are directly resummed at the level of the original 4D theory, so field-dependent bosonic masses are shifted in both $V_{\rm CW}$ and $V_{\rm T}$, $m^2(\phi)\to m^2_T(\phi)\equiv m^2(\phi)+m^2_{\rm th}$, with $m^2_{\rm th}$ the thermal mass, and $V_{\rm CW}$ inherits a $T$-dependence. Differently, in the Arnold-Espinosa scheme the resummation is performed a posteriori only on the cubic term arising from the integration of Matsubara zero modes, and is included in the loop-corrected potential by shifting 
\begin{equation}
V_{\rm T}\to V_{\rm T} - {\rm Re}\left\{\left[(m^2(\phi)+m^2_{\rm th})^{3/2}-(m^2(\phi))^{3/2}\right]\frac{T}{12 \pi}\right\}\,.
\end{equation}
A small comment here is in order. When using the high-temperature expansion $m^2/T^2\ll 1$ for the thermal integral, the $(m^2(\phi))^{3/2}$ contribution cancels the opposite term originating from $V_{\rm T}$ to leave $(m^2_T(\phi))^{3/2}$, so that the thermal contribution to the effective potential is real as long as $m^2_T(\phi)\ge 0$. However, when one does not resort to the high-$T$ expansion, there is no exact cancellation of the sort, and one must take care to isolate from each factor the real part of their contribution. Unless explicitly stated otherwise, in our analysis we consider  the Arnold-Espinosa scheme.

Using the potential as input, 
\texttt{BSMPTv3} performs a mapping of the different phases appearing as the temperature is evolved from a large initial value (chosen to be $T=1$ TeV in our analysis) towards $T = 0$ through the class \texttt{MinimaTracer}. When coexisting phases are found in a given range of temperature, the code is instructed to determine the critical temperature $T_c$ at which the two become degenerate. 
As the temperature is further decreased, the class \texttt{BounceSolution} is used to evaluate the transition probability from the higher to the lower minimum. The appearance of true-vacuum bubbles starts becoming relevant when there is, on average, around one bubble per Hubble volume. By convention, we define the nucleation temperature $T_n$ as the temperature at which the equality 
\begin{equation}
\frac{\Gamma(T_n)}{H^4(T_n)}=1
\end{equation}
holds, where $\Gamma$ is the nucleation rate.
This is typically considered as the starting temperature (time) of the transition. 
Further comparison of the tunneling and Hubble rates allows one to define the percolation temperature $T_p$, at which the probability of finding a point in the false vacuum drops below $71\%$, and the completion temperature $T_f$, where, as the name suggests, the probability of finding a point still in the false vacuum vanishes.

If a sufficiently strong phase transition is found, defined hereafter\footnote{The condition $\alpha_n>10^{-4}$ is a conservative choice given tests of the  numerical stability of the code. As shown later, this choice has no impact on the study of potentially detectable signals, which require much larger values of $\alpha$.} as a transition with $\alpha_n \equiv  \Delta \left[\rm Tr(T^{\mu\nu})\right]_n > 10^{-4}$ (the parameter $\alpha_n$ coincides with $\alpha_+$ when the two asymptotic temperatures $T_+$ and $T_-$ are set to $T_n$; it corresponds to the strength parameter before the temperature picks up a non-trivial spatial profile),
the program proceeds to the determination of the wall velocity and of the scalar and plasma profiles characterising the dynamics. Here, the new numerical routines, developed in this work, are employed to solve the coupled hydrodynamic, scalar and Boltzmann equations described in Section \ref{sec: dynamics}. The procedure allows for a consistent determination of the bubble wall velocity $v_w$, of the
scalar profiles $\phi_j(z)$ in Eq.~\eqref{eq: tanh ansatz}, and of the plasma profiles $T(z)$ and $v_p(z)$ in Eq.~\eqref{eq: hydro eq 1} and Eq.~\eqref{eq: hydro eq 2}, respectively, together with their values far from the wall, i.e.~$T_\pm$, $v_\pm$ in Eq.~\eqref{eq: matching eq alpha-r} - \eqref{eq: alpha and r} and their plasma-frame self-similar profiles $T(\xi)$, $v_p(\xi)$ in Eq.~\eqref{eq: diff eq plasma 1} and Eq.~\eqref{eq: diff eq plasma 2}, respectively. In the remainder of this section, we give a general overview of the various numerical routines for the determination of the dynamics. They will be presented in greater details in the follow-up paper for \texttt{BSMPTv5}.

\subsection{General Overview on New Routines for the Wall Dynamics}

The procedure for the determination of the wall dynamics begins by initialising the class \texttt{ProfilesWrapper} with the nucleation temperature and the corresponding minima $\phi_{n,\pm}$ obtained from the \texttt{BounceSolution} module, where we keep the $\pm$ notation for values of the fields across the wall with the obvious addition that the subscript $n$ stands for a homogeneous ($z$-independent) temperature $T(z)=T_n$. Depending on the model, within the numerical routine for bubble dynamics one has the option of evaluating the effective potential  either using the model-independent and fully numerical \texttt{BSMPT} routine, which requires a numerical diagonalisation of the scalar mass matrix $\mathcal M_\phi$ each time the potential is called, or using a dedicated file with analytic expressions for the eigenvalues of $\mathcal M_\phi$, when available. In the models of interest for us here, analytic diagonalisation is easily achieved for the singlet extension. On the other hand, for the R2HDM, analytic expressions can only be obtained when at most three fields are participating in the transition\footnote{In this case, the $8\times8$ scalar mass matrix takes a block diagonal form and two $4\times4$ blocks can be extracted.}. A detailed comparison has shown a huge gain (two orders of magnitude at least) in computational time when using analytic expressions, with the additional benefit of a slight improvement in the precision of the evaluated terms. 

Following the discussion in Section~\ref{sec: general overview}, the
speed of sound $c_s^-$ and the Jouguet velocity $v_{_J}$ are calculated and fixed for the remainder of the calculation. The speed of sound is found first by implementing a root-finding method on a function that takes as input tentative values of $(c_{s}^-)_{t}$, determines the corresponding wall state ($T_\pm$, $v_+$ and $\phi_\pm$) for a sonic deflagration, and compares $(c_{s}^-)_{t}$ with the value obtained from the definition  $c_s^- = \left[\partial_{_T}V/(T\partial_{_T}^2V)\right]_-$\,. Using the speed of sound thus found, the primary method used to determine $v_{_J}$ is a bracketed root-finding algorithm that searches for zeroes of the function 
$f(v_-) \equiv v_-^2-(c_s^-)^2$, with $v_-^2$ determined from \eqref{eq: matching eq alpha-r}. A fall-back algorithm is implemented to swap the root-bracketing for an iterative method that refines $T_-$ to find the root of $f$, subsequently adjusting $\phi_-$, until convergence. A further approximate\footnote{This approximation is frequently adopted in the literature to find $v_{_J}$ while avoiding the complication of finding the state behind the wall.} fall-back option is included, where the temperature profile is ignored and $v_{_J}$ is fixed by taking $T_-=T_n$.

\subsubsection{The Profile Solver}

Once the \texttt{ProfilesWrapper} class is  
initialised, the computation can start. Independently of whether one wants to evaluate the wall velocity in local equilibrium or including out-of-equilibrium contributions, the first step of our numerical algorithm consists in an attempt to find the bubble wall velocity within the LTE approximation. In fact, we find that when the LTE solution exists it provides an optimal initial configuration for the Boltzmann solver. On the contrary, when no equilibrium solution can be found, the initialisation of the Boltzmann solver is performed using a specific ansatz, that was found to be efficient and reliable, as we discuss later. The LTE computation starts from the determination of the wall velocity through a purely hydrodynamic method. This is achieved by solving the two matching conditions \eqref{eq: matching eq alpha-r} together with the additional constraint $\gamma_+T_+ = \gamma_-T_-$ arising from the conservation of entropy in LTE\footnote{Entropy is conserved only in local equilibrium. As such, the purely hydrodynamic method cannot be used beyond the LTE approximation. }, which allows to close the system of three equations for the three variables $v_+$, $v_-$, and $T_-$, with $T_+$  known from $T_n$. Computationally, the solution is found by varying a tentative wall velocity, from which $T_-$ and $v_+$ or $v_-$ are determined depending on the combustion regime, and root-bracketing the function $\gamma_+T_+-\gamma_-T_-$\,. 

If the previous step was successful and the LTE approximate velocity $v_w^{\rm LTE}$ is found, the class \texttt{Profiles} is initiated with $v_w = v_w^{\rm LTE}$ and a fixed initial guess for each displacement $z_j,\, j~=~2,\dots,n$, and width $L_j,\, j=1,\dots,n$, entering the $\tanh$ ansatz defined in Eq.~\eqref{eq: tanh ansatz}. Working in the appropriate combustion regime, which is selected by comparison of the wall velocity with the Jouguet velocity, the displacements and widths are then varied in an attempt to minimise the vector of $2n$ constraints given in Eq.~\eqref{eq: constraints}, consisting of $P_{tot}$, $\Delta_j$ and $G_j$, with $F^{\rm OOE}_j = 0$ in LTE.  The minimisation is performed using a generic Levenberg–Marquardt  algorithm, with the derivatives of the constraints with respect to the varying parameters evaluated numerically by approximating the derivatives by finite differences in the numerical minimisation.

At each evaluation of the constraints for a given set of wall-profile parameters, the plasma profiles must be determined consistently with the corresponding wall configuration, so that Eqs.~\eqref{eq: hydro eq 1} and~\eqref{eq: hydro eq 2} are solved with $T^{\mu\nu}_{\rm OOE}=0$ at this stage. This is the calculation at equilibrium, where $\delta f=0$. Through the iterative steps, we will determine $\delta f$, so that starting from step one the $T^{\mu\nu}_{\rm OOE}$ contributions will be non-zero. The equations themselves are algebraic and easily solved. A slight complication for deflagration and hybrid profiles is that $T_+$ must be determined by integrating Eqs.~\eqref{eq: diff eq plasma 1} and \eqref{eq: diff eq plasma 2} from the shock to the wall, in order to realise the boundary condition $T_{sh,+}=T_n$. To do so, a specific function is introduced, which takes the current value of $v_w$ as input. For tentative values of $T_+$, $T_-$ and $v_\pm$ are determined, and the differential equations are integrated\footnote{To work with single-valued functions, $\xi$ and $v_p$ are inverted and the equations are solved for $\xi(v_p)$ and $T(v_p)$ in the plasma frame. The integration is performed from $v_p = 0$ to $v_p = \mu(v_w, v_+)$, and the shock position is found later from the solution.} up to $\xi_{sh}$ to find $T_{sh,-}$, and then $T_{sh,+}$. Since $T_+>T_n$ for deflagrations/hybrids, the algorithm starts at $T_+ = T_n(1+\epsilon)$, where $\epsilon = 10^{-3}$ by default, which can be modulated, however, evolves to larger $T_+$ until the function $f(T_+)\equiv T_{sh,+}(T_+)-T_n$ changes sign, and then uses root-bracketing on $f$ to fix $T_+$.    

In cases where no solution is found at step 0 of the iterative procedure, corresponding to the LTE approximation, and at successive steps as well,  we set $v_w=0.99\, v_{_J}$ and apply the same procedure to determine the set of parameters that minimises the constraints. We use this value of the wall velocity just below $v_{_J}$ as initial configuration for the subsequent iterations in which the non-equilibrium friction is included in order to explore whether a solution exists.
The found field and plasma profiles obtained in this \texttt{Profiles} class are used in the next step. 

\subsubsection{The Boltzmann Solver}

After the LTE solution, or its substitute in case no solution exists, is found, the class \texttt{Boltzmann} is initiated with a chosen maximum number $N_{\rm max}$ of iterations (by default $N_{\rm max}=20$). A Boltzmann solver is initiated for each one of the species $i$ whose out-of-equilibrium contributions are included in the computation by specifying their couplings $\lambda_{i,j}$ to the scalar fields $\phi_j$, as well as their thermal mass, if one wishes to include them. As argued above, for the models considered in this work a single solver for the top quark with vanishing thermal mass is sufficient. The solver also takes as input from the \texttt{Profiles} class the field and plasma profiles, with the latter conveniently stored in tables.  

The generalities of the procedure followed within a single step are described at the end of  Section~\ref{sec: Boltzmann general}.
In particular, we begin by computing $\mathcal W_\pm$ tables through a suitable discretisation of the phase space $\mathcal P_{\vec p,z}$. To maximise the validity of the reconstruction of the various functions involved, different mappings for the three variables 
$\{p_\perp,p_z,z\}$ defining the phase space are used for the different computations that are performed within the Boltzmann solver. These mappings are chosen to provide a faithful representation of non-trivial features of the functions involved, such as the peaks that characterise the scattering collision kernel $\mathcal K^{s}_{pq}$ in the forward limit \cite{DeCurtis:2024hvh,Branchina:2026nql}. In general, low-momentum regions (as they are more populated), forward scattering regions (for the kernels peaks), and near-wall regions (where the largest gradients form) need to be more thoroughly accounted for in the discretisation of $\mathcal P_{\vec p,z}$.
This is a crucial point, that needs to be duly taken into account when discretising the phase space. 

Another subtlety that is worth mentioning about the evaluation of $\mathcal W_\pm$ tables concerns the actual integration which is adapted to the choice of the  trajectories (i) to (iii) introduced in Sec.~\ref{sec: Boltzmann general}. On the trajectories (i) and (iii), the function $p_z(y)$ is single-valued, and we use the coordinate $y$ to perform the integration along the whole path. On the other hand, the function $p_z(z)$ defining trajectory (ii) is not single-valued, and at $\bar z$, $p_z'(\bar z)$ diverges on both branches. To deal with this complication, for all the trajectories in class (ii) we define a coordinate $z_{\rm cut}$ where we perform a change of integration variable from $z$ to $p_z$. We chose to define $z_{\rm cut}$ as the value where $p_z^2(z_{\rm cut}) = (E_z^2 - m^2_{\rm min})/4$, where $m^2_{\rm min}$ is the minimum of $m^2(z)$, that in our setup coincides with its value outside the bubble $m^2_{\rm min} = m^2(z\to-\infty)$. 
This is such that, on both branches of paths (ii), starting from large negative values of $z$, where $p_z^2$ has its maximal value $p_z^2(z\to-\infty) = \widetilde c^2\equiv  E_z^2-m^2_{\rm min}$, one increases $z$ until $p_z^2$ drops below $\widetilde c^2/4$. The remaining integration is performed in $p_z$, from $\pm \widetilde c/2$ to $0$. 

The evaluation of tables for $\delta f$ follows quite automatically from Eqs.~\eqref{eq: Boltzmann solution 1}\,--\,\eqref{eq: Boltzmann solution 3}, without major issues. The interpolated functions resulting from these tables are then used to compute tables for the brackets (see Eqs.~\eqref{eq:bracket1} and \eqref{eq:bracket2}) in the $\{|\vec p\,|,z\}$ space after having extracted the angular dependence in the Legendre basis, and the one-dimensional table for the out-of-equilibrium contributions to the plasma and scalar profiles for the three functions $T^{30}_{\rm OOE}(z)$, $T^{33}_{\rm OOE}(z)$ and $F_j^{\rm OOE}(z)$. 

\subsubsection{Iterations and Convergence}

Together with the out-of-equilibrium distribution, the brackets and the profile corrections tables  represent the outcome of the Boltzmann solver. In particular, the latter are used to start a new iteration. The \texttt{Profiles} module is called again, this time with the parameters $v_w,\,L_j$ and $z_j$ obtained at the previous step. A boolean variable is switched to \texttt{True} for the algorithm to load the profile correction tables, and determine interpolated functions from them. The solver is then restarted, and the switch is also used to inform the program to skip the $v_w$ determination through entropy matching. The constraints are now re-evaluated with out-of-equilibrium contributions, and the parameters varied again to minimise the $2n$ constraints. If a solution was found at the previous step, the addition (or refinement, at later steps) of the non-equilibrium friction source typically has the effect of decreasing it. On the other hand, when no solution was found at the previous step, it can either happen that the increased friction allows to find one, or that none is found at this next step either. In the latter case, $v_w$ is kept at $v_w=0.99\,v_{_J}$. At the end of the re-evaluation, the field and plasma profiles are used to call again the \texttt{Boltzmann} solver, whose output will be again used to re-evaluate the profiles, and so on. 

After each iteration, the result obtained from the \texttt{Profile} solver is confronted with a pre-defined threshold to determine whether convergence has been reached, or other steps are necessary. A configuration is accepted as a final valid solution if the root-mean-square of the $2n$ constraint vector (appropriately made dimensionless) falls below the specified tolerance of $10^{-4}$, and the change in the wall velocity relative to the previous iteration is below a chosen threshold of $0.15\%$. If these conditions are met, the program exits the iterative procedure and stores the results. If the maximum number of steps has been reached and the conditions are still not respected, provided the wall velocity variation meets the convergence criterion, the root-mean-square is confronted with an enhanced threshold which is one order of magnitude larger than the one within the steps. If it is below it, the point is accepted while throwing a warning. Otherwise, the point is definitely rejected. When $N_{\rm max}$ is set to zero, the program routine finds the LTE solution and then jumps directly to the comparison with the thresholds. If the criteria are met, the point is said to have an LTE solution.   

The resulting wall velocity is finally used to determine the  gravitational wave signal generated by the transition through the \texttt{GravitationalWave} class. The details of
the production mechanism and the calculation follow standard treatments, as implemented in \texttt{BSMPTv3}~\cite{Basler:2024aaf}. Some expressions, which are useful to understand the dependence of the signal on the wall velocity and to interpret the results we will find, are provided in Appendix~A.1 for completeness.

\section{\texorpdfstring{$\mathbb{Z}_2$}{Z2}-Symmetric Real Singlet Scalar Extension\label{sec:rxsm}}
In this section, we consider a minimal  extension of the SM that is capable of exhibiting a strong first-order EWPT. 
We use the real singlet extension of the SM (SSM)  as a test-bed for our numerical strategy by exploring the parameter space and the transition (thermo)dynamics to the largest extent and to test the agreement with the analysis carried out in previous investigations \cite{Branchina:2025adj, Branchina:2025jou}.
We do not take into account the experimental viability of the model in this context, and defer such considerations to the discussion of the 2-Higgs-Doublet Model in Sec.~\ref{sec:2hdm}.

\subsection{Model Description and Parameter Space for EWPT}
The model extends the SM by a real singlet $s$ with a discrete $\mathbb{Z}_2$  symmetry ($s\rightarrow -s$).  The tree-level potential reads
\begin{equation}
V_0(H,s) = \mu_h^2 |H|^2+\lambda_h |H|^4+\frac{\mu_s^2}{2} s^2 +\frac{\lambda_s}{4}s^4 +\lambda_{hs} |H|^2s^2, \label{eq:V_RxSM}
\end{equation}
where $\mu_h,\mu_s,\lambda_h,\lambda_{hs}$ and $\lambda_s$ are real.  
The doublet field $H$ is written as
\begin{equation}
\label{eq:Higgs_param}
    H= \frac{1}{\sqrt 2}\begin{pmatrix}
        G^\pm \\ h + i G_0
    \end{pmatrix},
\end{equation}
where $G^\pm$ and $G^0$ are the charged and neutral Goldstone bosons, respectively, and $h$ is the Higgs field. The Goldstones can be eliminated by a convenient choice of gauge, thus reducing the five-field dynamics to a two-field problem. We will follow the thermal evolution of $V$ in the $h$ and $s$ directions, calculating the effective potential with the background field method in terms of the corresponding $(h,s)$ background. The tree-level potential for the two  fields is given by
\begin{equation}
V_0(h,s) = \frac{\mu_h^2}{2}  h^2 + \frac{\lambda_h}{4}  h^4 + \frac{\mu^2_s}{2} s^2 + \frac{\lambda_s}{4} s^4 + \frac{\lambda_{hs}}{2} h^2 s^2.
\end{equation}
Among the five parameters in the tree-level potential, two are fixed by the SM Higgs mass and VEV, while the other three are free. We choose to parametrise the model in terms of $\lambda_s$, $\lambda_{hs}$, and the mass of the singlet, $m_s$ in the EW vacuum $(h,s)=(v,0)$, given by
\begin{equation}
m_s^2=\mu_s^2+\lambda_{hs}v^2\, .
\end{equation}

For $\mu_s^2<0$, the scalar potential develops a non-zero minimum along the singlet direction. Given the requirement that the electroweak vacuum is the global minimum at $T=0$, a two-step phase transition, with a first-order transition towards the EW vacuum in the second step, can occur if the non-trivial minimum in the $s$ direction appears at higher temperatures than the one in the $h$ direction. We focus on the region of parameter space with this phase transition history\footnote{An analytic estimate of this region can be easily obtained using the Parwani-resummed tree-level potential~\cite{DeCurtis:2019rxl}.}, and with the conditions for nucleation towards the EW vacuum satisfied. Schematically we consider the following 2-step transition history for the two vacuum directions $(h,s)$ when going from high temperatures in the early universe to today's temperature at $T=0$, $(h,s): (0,0) \to (0,s)\to (h,0)$. In the following, we present results for the second transition $(0,s)\to (h,0)$.
 
\subsection{Numerical Results}

\begin{figure}[t]
\centering
\includegraphics[width=0.5\textwidth]{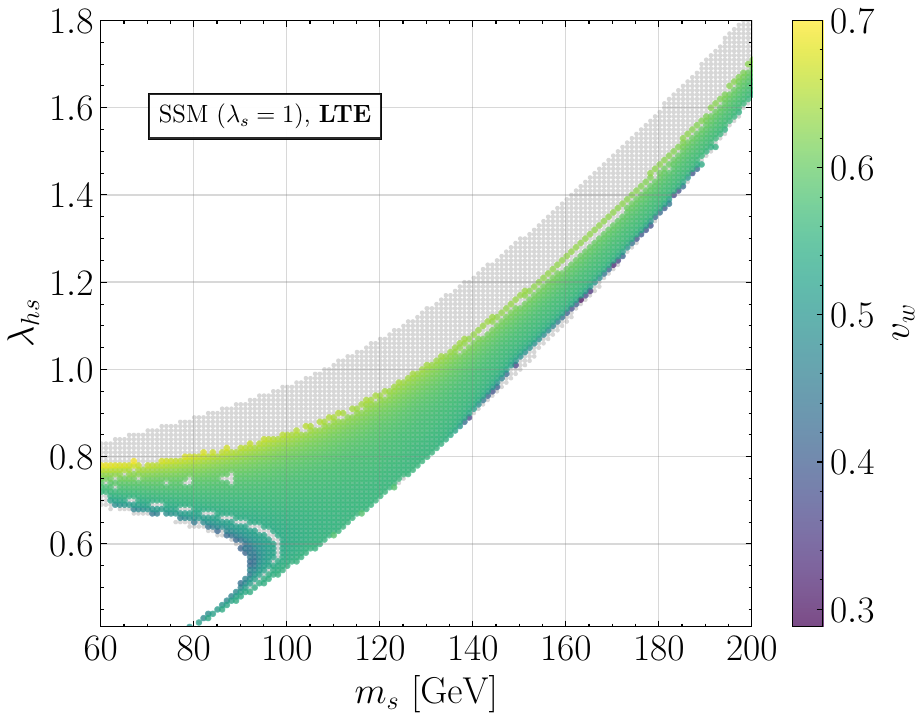}\includegraphics[width=0.49\textwidth]{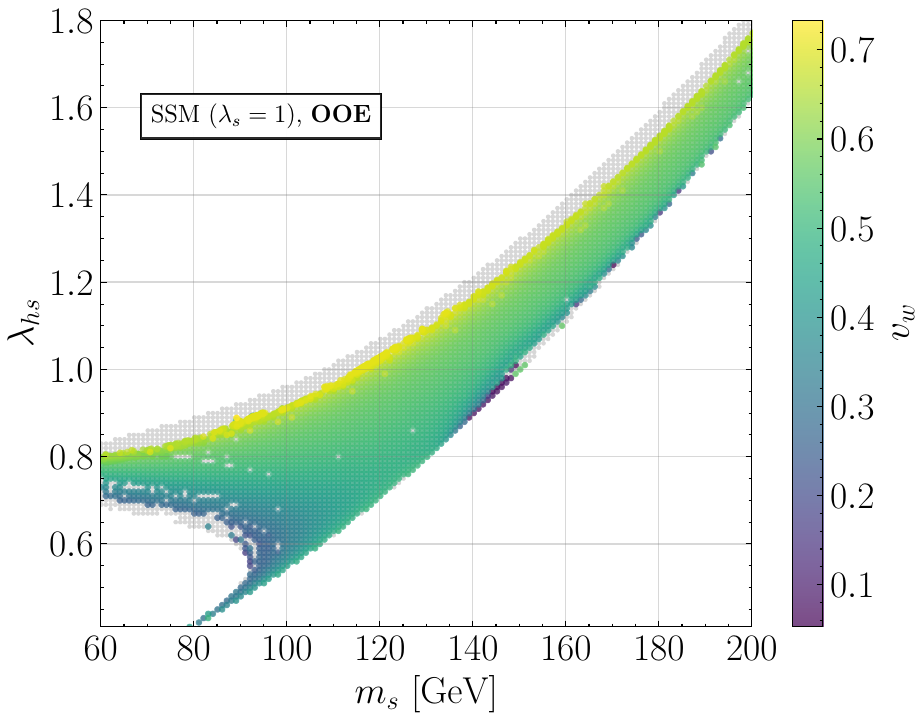}\\
\caption{Wall velocity in the parameter space within the local thermal equilibrium approximation (left) and with out-of-equilibrium contributions (right). All points including the gray ones indicate the region of parameter space with a two-step phase transition. In the colored region  a stationary wall velocity can be reached;  the colour gradient indicates the variation of the wall velocity.}
\label{fig: vw param_space SSM}
\end{figure}

We begin the survey of our numerical analysis by presenting the results for the wall velocity. The behaviour of $v_w$ in the two-dimensional $m_s-\lambda_{hs}$ parameter space, with $\lambda_s=1$, is shown in Fig.~\ref{fig: vw param_space SSM}. In particular, in the left panel we present the results obtained in the LTE approximation, that is fixing the maximum number of iterations to $N_{\rm max}=0$, while the right panel is for the computation with non-equilibrium contributions. Grey points indicate the region of parameter space with a two-step phase transition. The color code shows the variation of the wall velocity. Non-colored points do not exibit a solution. 
Several crucial features emerge from the figure, which are in agreement with those found in previous investigations \cite{Branchina:2025adj, Branchina:2025jou,Branchina:2026nql}, and we discuss them in the following.

As expected, when comparing the two solutions for a given point, the LTE one always has a larger $v_w$. The largest values for the wall velocity are found, in both panels, at the largest $\lambda_{hs}$ coupling values for which solutions for $v_w$ exist. 
In a large fraction of the parameter space, $v_w^{\rm LTE}$ is in the vicinity of the speed of sound, $v_w^{\rm LTE}\sim  0.6$. 
This is due to the absence of the out-of-equilibrium friction $F^{\rm OOE}(z)$. The contributions opposing the wall expansion in  LTE are purely hydrodynamic and generated by the temperature gradient. The resulting friction has been shown to have a peak at the Jouguet velocity, and to give a relevant contribution only  for $v_w\lesssim v_{_J}$ in the majority of the scenarios studied (see for instance Fig.~1 in \cite{Branchina:2025adj} and Fig.~8 in \cite{Ai:2024btx} for a comparison of $P_{\rm tot}(v_w)$ in local equilibrium and with out-of-equilibrium corrections). The right panel of Fig.~\ref{fig: vw param_space SSM} shows that, when out-of-equilibrium corrections are included, the wall velocity experiences larger variations within the parameter space, with significantly lower values than $c_s$ in certain regions.

When comparing the two plots in Fig.~\ref{fig: vw param_space SSM}, another feature that stands out is that the parametric region where a non-equilibrium solution exists is much larger than the one for LTE solutions. For sufficiently strong phase transitions, it happens that the equilibrium friction that can be built from the temperature profile is not enough to match the outward pressure. Within the LTE approximation, the wall appears to be accelerating towards ultrarelativistic velocities. However, when non-equilibrium effects are included, they tend to give the dominant contribution to the friction~\cite{Branchina:2025adj}. A relevant fraction of the points that appear to accelerate indeterminately when adopting the local equilibrium approximation are then found to have a non-relativistic stationary profile. To further elucidate this point, 
it is worth mentioning here that, for points with an LTE solution, the comparison of the plasma profiles in the LTE and OOE solutions shows that the temperature gradient is largely overestimated in LTE.  Within this approximation, such an overestimation is necessary to balance the outward pressure, as explained in Ref.~\cite{Branchina:2025adj}. Points failing the LTE computation are those for which not even an enhanced temperature profile can generate the necessary friction, and a qualitatively different source of friction is strictly necessary. 

In a few words, one can say that the LTE approximation misses the main source of friction, and by construction necessitates an enhanced temperature gradient to sustain a stationary expansion. When comparing LTE and OOE solutions one finds that the internal temperature $T_-$ is approximately  the same for both, while the external temperature $T_+$ is the one affected by the approximation, with\footnote{Since detonations are to the least unstable in  LTE, if not more generally ruled out, the profiles of interest here are deflagrations/hybrids, with $T_+>T_-$.}  $T_+^{\rm LTE}>T_+^{\rm OOE}$. However, a larger jump in temperature determines a more marked difference between the potential energy $V(\phi_\pm,T_\pm)$ inside and outside the bubble, thus making the outward pressure larger. The competition between the two effects is non-trivial, and is such that only a fraction of the parameter space where a non-relativistic stationary wall can set in is captured by the LTE approximation.  

The remaining fraction of gray points in the right panel of Fig.~\ref{fig: vw param_space SSM} forms a little strip at the top of the two-step region. For a given singlet mass $m_s$, the two-step region is given by an interval $\lambda_{hs}\big|_{m_s}\in\left[\lambda_{hs}^{\rm min},\,\lambda_{hs}^{\rm max}\right]$. Starting from $\lambda_{hs}^{\rm min}$ and increasing the coupling, the strength of the phase transition increases, and the wall velocity with it (for low masses, there is first a transient region where $v_w$ decreases, so it is not necessarily monotonic with $\lambda_{hs}$ in the whole interval). Before $\lambda_{hs}^{\rm max}$ is reached, at $\overline\lambda_{hs}$ the strength becomes too large for the system to reach a stationary regime, and in the interval $\left[\overline\lambda_{hs},\lambda_{hs}^{\rm max}\right]$ no solution is found. Within the parameter space, the largest values of $v_w$ for steady walls are found at the boundary $\overline \lambda_{hs}(m_s)$, while in the gray strip, hereby called the ultra-relativistic region, we set $v_w$ to $0.95$, as explained in the previous sections. 

\begin{figure}[t]
\centering
\includegraphics[width=0.48\textwidth]{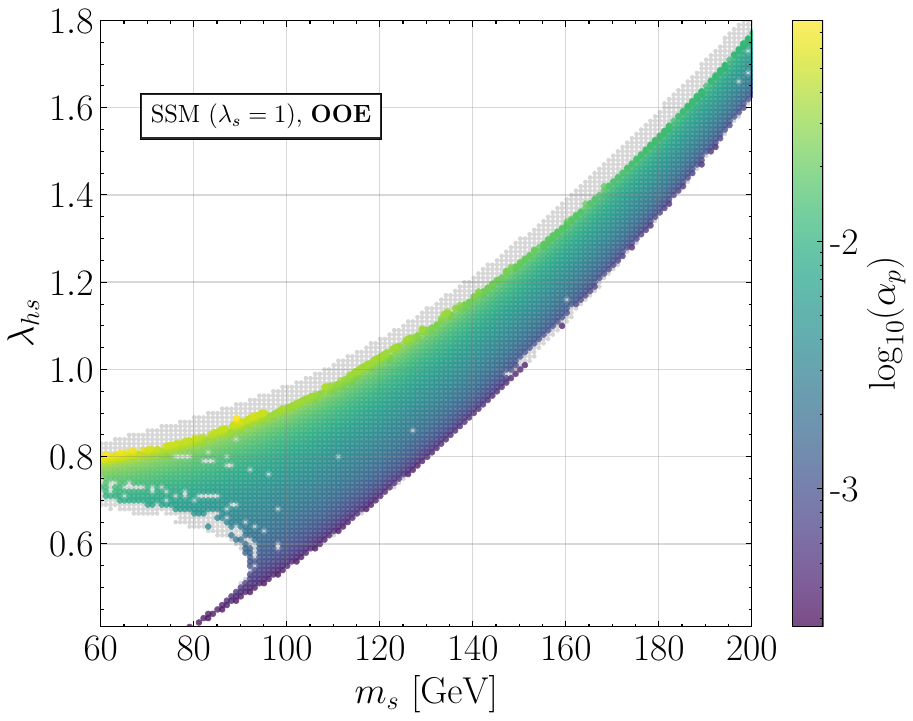}\,\includegraphics[width=0.5\textwidth]{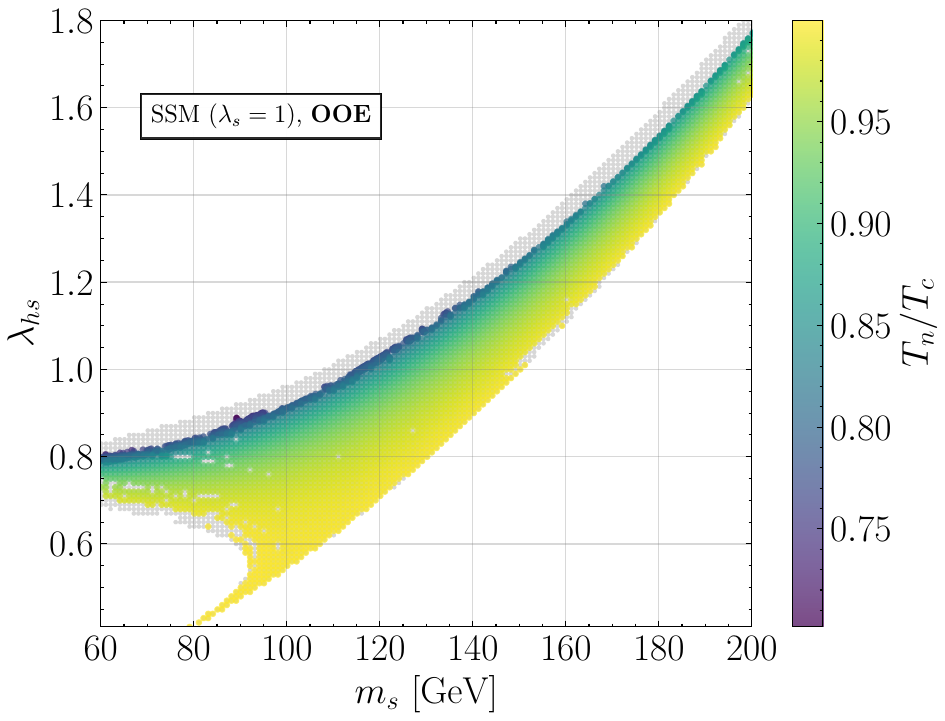}\\
\caption{Phase transition strength $\alpha_p$ (left) and supercooling ratio $T_n/T_c$ (right) in the parameter space for points with an OOE solution. The coloured plot is restricted to the region with a stationary wall. }
\label{fig: strength param space}
\end{figure}

To substantiate this interpretation of the numerical results and of the role of the strength of the phase transition, we show in Fig.~\ref{fig: strength param space} the evolution of $\alpha_p$ and of the amount of supercooling that we parametrise through the ratio $T_n/T_c$, in the relevant parameter space where $\alpha_p$ is the strength calculated with $T_\pm = T_p$.\footnote{The wall velocity is calculated from the nucleation temperature. For consistency, one could therefore also consider presenting the plots in terms of $\alpha$ and $\beta/H$ evaluated at $T_n$. In \texttt{BSMPTv3}, these quantities, that are used for the computation of the gravitational wave spectrum, are calculated by default at $T_p$ and also given out as such. We explicitly verified, however, that the differences between $\alpha$ and $\beta/H$ calculated at $T_n$ and at $T_p$, respectively, are small.} 
The increase of the phase transition strength with $\lambda_{hs}$ at fixed $m_s$ results from an enhanced stabilisation of the $(0,s)$ false vacuum, which in turn delays nucleation with respect to criticality, inducing larger differences in the false and true free vacuum energy.

\begin{figure}[t]
\centering
\includegraphics[width=0.59\textwidth]{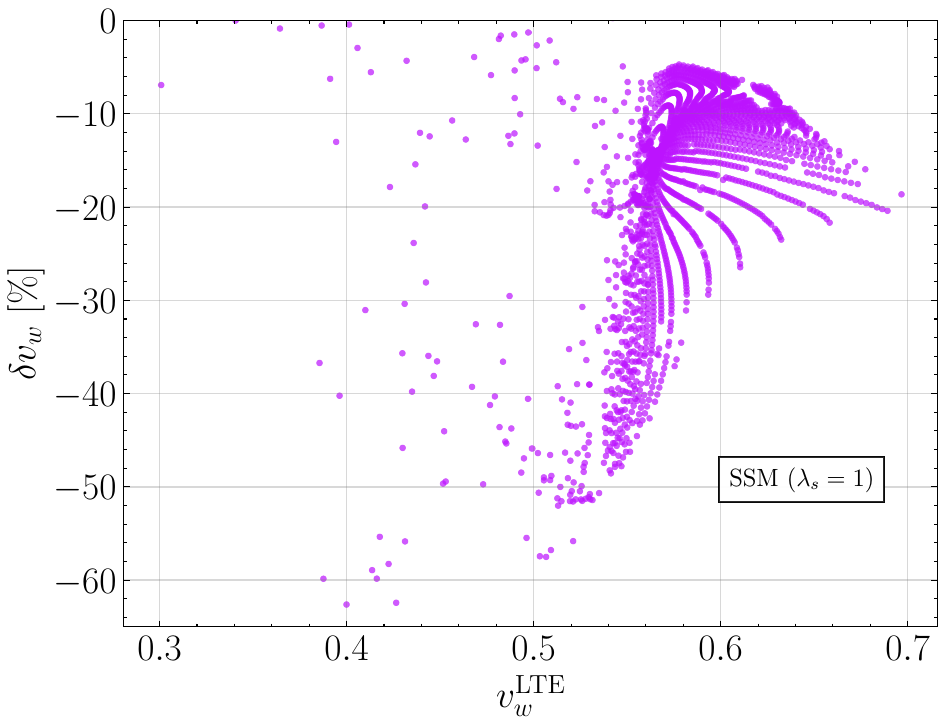}
\caption{Variation of the wall velocity, $\delta v_w=(v_w^{\rm OOE}-v_w^{\rm LTE})/v_w^{\rm LTE}$, expressed in percentage, versus the wall velocity evaluated in local equilibrium, $v_w^{\rm LTE}$. We set $\lambda_s=1$ here while $\lambda_{hs}$ and $m_s$ are varied freely.}
\label{fig: delta vw SSM}
\end{figure}
 
Before moving on, we also note here that, compared to previous work \cite{Branchina:2025adj}, we greatly improved the numerical strategy for points that fail the LTE evaluation. This was crucial  to further penetrate the gray region of Fig.~\ref{fig: vw param_space SSM} (left panel) corresponding to stronger transitions (stronger signals, see below), and more importantly to allow for a model-independent use of the iterative strategy, which requires a robust initialisation of the Boltzmann solver, irrespective of the existence of an LTE solution. Setting $v_w=0.99\,v_{_J}$ within the first $\overline n$ Boltzmann iterations until a consistent solution of the constraints \eqref{eq: constraints} is found for the first time, if any, allows to maximise the friction in the steps which are necessary to build a large enough contribution. In fact, the stronger the transition, the more steps are needed to get to this point. By  forcing $v_w$ to be just below $v_{_J}$ in the iterations where $P_{\rm tot}$ does not have any root, we are in fact generating the maximal possible friction, until at step $\overline n$ the pressure $P_{\rm tot}$ finally develops a zero. The iterations then continue, and from step $\overline n$ on the wall velocity is set by the root-finder. 

The discussion above highlights a qualitative failure of the LTE approximation for strong phase transitions. To show the quantitative discrepancy between the equilibrium and non-equilibrium calculations, in situations where both solutions are available, we present in Fig.~\ref{fig: delta vw SSM} the variation $\delta v_w = (v_w^{\rm OOE}-v_w^{\rm LTE})/v_w^{\rm LTE}$ of the wall velocity (in percentage) as function of $v_w^{\rm LTE}$. As one can see, due to the additional source of friction the OOE solution always has a lower wall velocity. Furthermore, the figure shows how a given value of the wall velocity found within the LTE approximation would be rescaled by the inclusion of non-equilibrium effects. One can appreciate in the figure the quantitative relevance of the non-equilibrium friction. Close to $v_w^{\rm LTE}\sim c_s=1/\sqrt 3$, we see a rapid drop in $\delta v_w$. Points below this threshold can receive corrections down to $\sim -50\%$. The relative decrease of $v_w$ with non-equilibrium terms is milder for larger $v_w^{\rm LTE}$, but does not vanish, and remains for most of the points below $\sim -10\%$. It should be noted that the scan was focused on regions with the strongest phase transitions, hence the scarcity of points with $v_w^{\rm LTE}\lesssim 0.5$. These are points for which the code is less stable, as the potential is almost flat.  

\begin{figure}[t]
\centering
\includegraphics[width=0.59\textwidth]{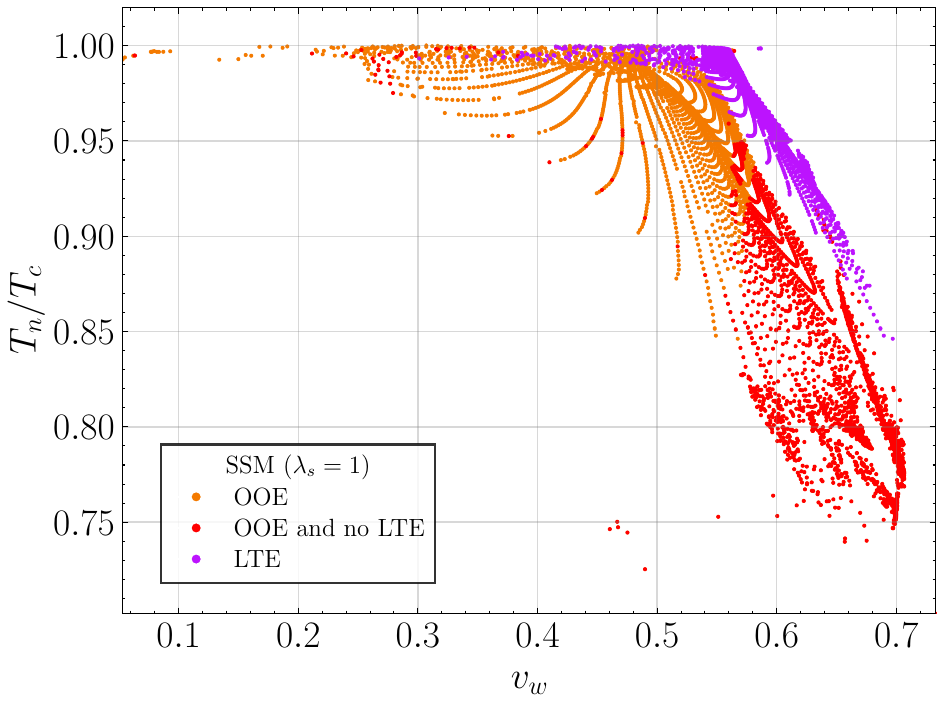} \\
\includegraphics[width=0.49\textwidth]{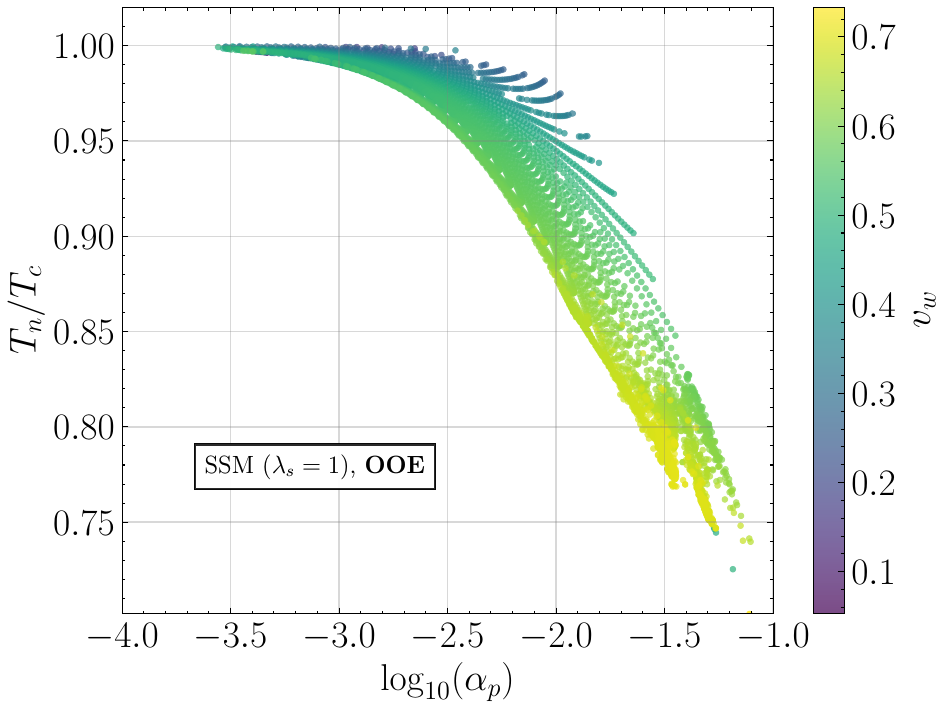}\,\includegraphics[width=0.49\textwidth]{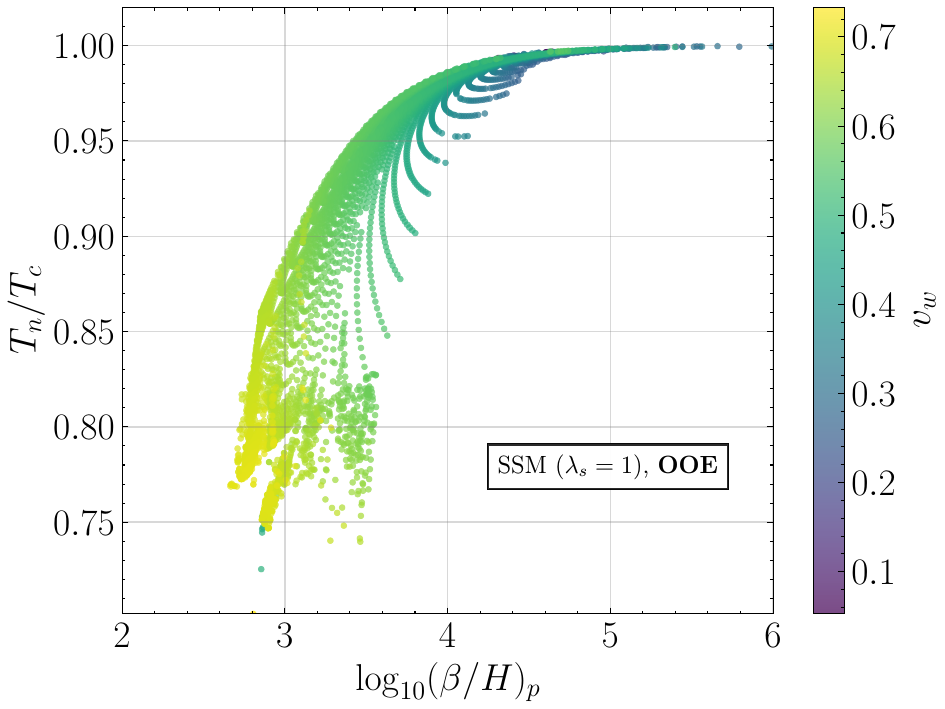}
\caption{Cross-correlation plots of the wall velocity $v_w$ versus the thermodynamic parameters $T_n/T_c$ (upper), $\alpha_p$ (lower left) and $(\beta/H)_p$ (lower right).  In the upper figure both the results obtained in LTE (purple points) and with OOE corrections (orange points) are included. Red points denote configurations with an OOE solution for which no steady-state wall can be found within the LTE approximation. In the  heat-plots on the lower row,  we  show the OOE solutions only. We set $\lambda_s=1$ here while $\lambda_{hs}$ and $m_s$ are varied freely. }
\label{fig: vw supercooling SSM}
\end{figure}

Before we move on to present the results for the gravitational-wave signal, we briefly discuss the dependence of the wall velocity on the thermodynamic parameters of the transition. Figure~\ref{fig: vw supercooling SSM} (upper)  displays the results for both the LTE and OOE solutions in the plane of the wall velocity versus the amount of supercooling $T_n/T_c$. 
The OOE (LTE) solutions for the wall velocity are shown in orange (purple). Points where no solutions exist for the LTE case but can be obtained in the OOE case, are displayed in red. As can be inferred from Fig.~\ref{fig: vw supercooling SSM} (upper), no solutions are found in the LTE approximation for $T_n/T_c\lesssim 0.85$, while the non-equilibrium friction allows to probe transitions with larger supercooling, down to $T_n/T_c\lesssim 0.75$. In the second row of Fig.~\ref{fig: vw supercooling SSM}, heat-plots of the wall velocity are shown in the planes of the released latent heat $\alpha_p$ at the percolation temperature $T_p$ versus $T_n/T_c$ and of $(\beta/H)_p$, calculated at $T_p$, versus $T_n/T_c$. From the distribution of the points one sees that there is a clear correlation between the three thermodynamic parameters. The stronger the phase transition (in terms of $\alpha_p$), the lower the value of $T_n/T_c$ and of $(\beta/H)_p$. To a good approximation, the three quantities can be used interchangeably to express the strength of the transition. Similar to what was observed for Fig.~\ref{fig: delta vw SSM}, it is important to stress here that, while the overall shapes are determined by the physical limits of the computational framework, the internal coverage in the various figures, which appears incomplete, depends on the scanning procedure.   

Coming back to the content of the figures, crossed comparison between them shows that, similar to what happens with the supercooling ratio, non-equilibrium contributions are crucial to reach larger values of $\alpha_p$, with LTE solutions bounded to $\log_{10}\alpha_p\lesssim -1.5$. The correlation between the wall velocity $v_w$ and the (variously expressed) transition strength also clearly emerges from the figures, confirming the overall picture discussed in the previous paragraphs. As can be already guessed at this stage, pushing the numerical scan to find the strongest and slowest phase transitions is not merely an exercise of theoretical interest, but it is crucial to determine whether an observable GW background will be produced or not, and the details of it.

\begin{figure}[t]
\centering
\includegraphics[width=0.49\textwidth]{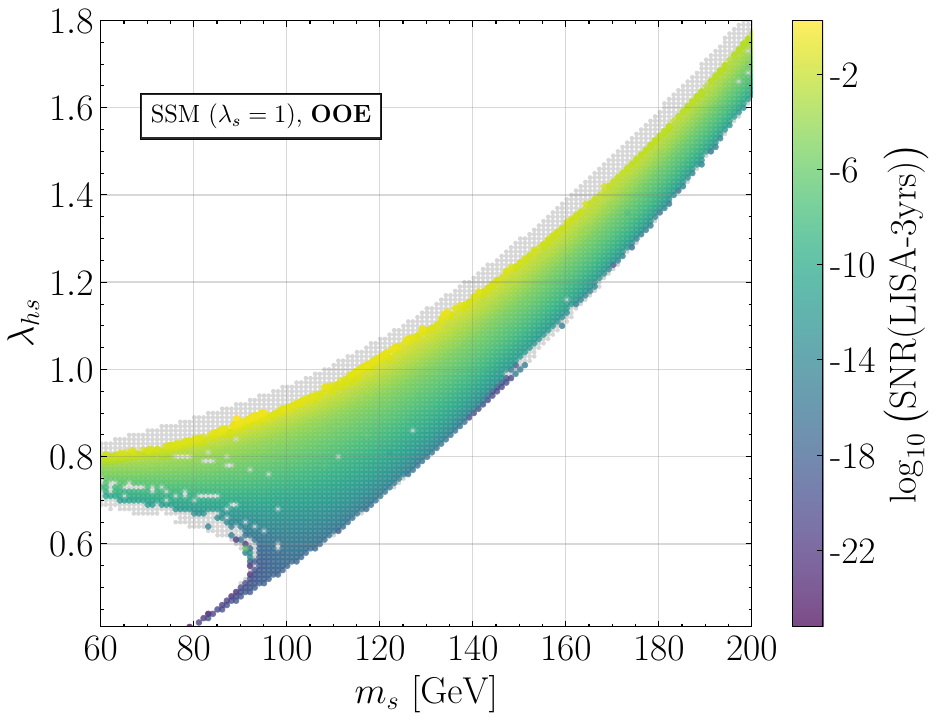}\,\includegraphics[width=0.49\textwidth]{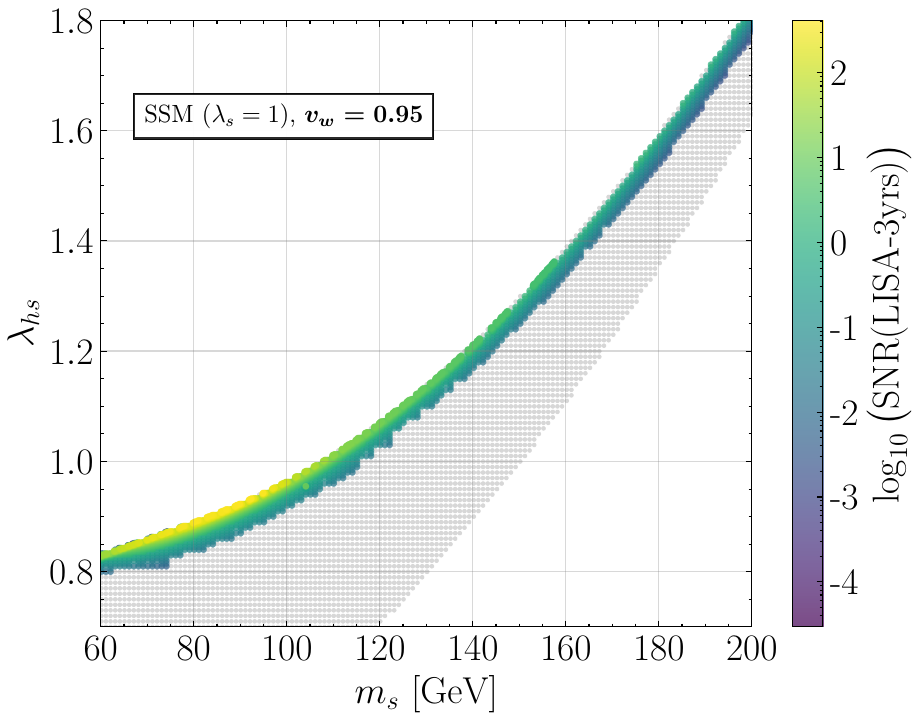}\\
\caption{Left: Signal-to-noise ratio in the SSM parameter space with respect to the LISA detector, for $3$ years of data taking. The results in the figure are obtained with the wall velocity computed with out-of-equilibrium corrections.  The transition temperature is set to the percolation temperature $T_*=T_p$. Right: Signal-to-noise ratio in the no-solution   portion of the parameter space (namely where no solution for the wall dynamics is found within the Boltzmann approach), where we fix $v_w=0.95$.}
\label{fig: SNR param_space SSM}
\end{figure}

We now turn our attention to the results for the gravitational wave signature. In Fig.~\ref{fig: SNR param_space SSM}, left panel, we show the values of the signal-to-noise ratio (SNR) in the parameter space for 3 years of data taking by the LISA interferometer. For the determination of the GW spectrum we use the template of Ref.~\cite{Caprini:2024hue}, and choose as transition temperature the \texttt{BSMPTv3} default setting, namely  $T_* = T_p$. Among the three main sources of gravitational waves (sound waves, collisions and turbulence) our analysis finds the sound waves to  provide the largely dominant contribution, in agreement with standard results~\cite{Hindmarsh:2013xza, Hindmarsh:2015qta}. In the right panel of Fig.~\ref{fig: SNR param_space SSM} we show the results obtained for the SNR by fixing $v_w = 0.95$ in the region where no solution is obtained within the Boltzmann approach.

The results in the parameter space  suggest that the SNR follows a  behaviour similar to that of the strength and the wall velocity. For a given mass $m_s$, the SNR increases with $\lambda_{hs}$ and reaches its largest value at the boundary of the solution region. Sweeping the $m_s$ axis along the boundary, there seems to be a preferred mass interval $m_s\sim (80,100)$ GeV maximising the signal. This arises from the fact that, besides the approximate monotonicity with $\lambda_{hs}$ for fixed $m_s$, the SNR also appears to be monotonically decreasing with $m_s$ at fixed $\lambda_{hs}$, with a large variation in the values it can assume. The combination of the double dependence on the parameters produces the behaviour in Fig.~\ref{fig: SNR param_space SSM}, and can be understood as the result of the balance between the stabilisation (destabilisation) of the vacua in the $s$ ($h$) directions. 

Clearly, the most relevant outcome of Fig.~\ref{fig: SNR param_space SSM} (left) is that no solution with a signal-to-noise ratio larger than one was found for non-relativistic steady walls. Although the scanning procedure was strongly biassed to populate regions around the points with the highest SNR with finer and finer grids, our investigation was unable to find points with ${\rm SNR}>1$ (let alone ${\rm SNR}>10$, as it is typically required for a clear signal). To assess the dependence on the choice of the singlet self-coupling, we performed an additional scan with 
$\lambda_s=2$, which gave the same outcome.  
Our results show that the SNR is correlated with the wall velocity and the thermodynamic parameters, which in turn enter into the template expressions for the power spectrum $h^2\Omega(f)$. To find observable signals with non-relativistic walls, it seems unavoidable that one first needs to access regions with larger $\alpha_p$ (lower $T_n/T_c$). We will further elaborate on this point in a moment.

\begin{figure}[t]
\centering
\includegraphics[width=0.49\textwidth]{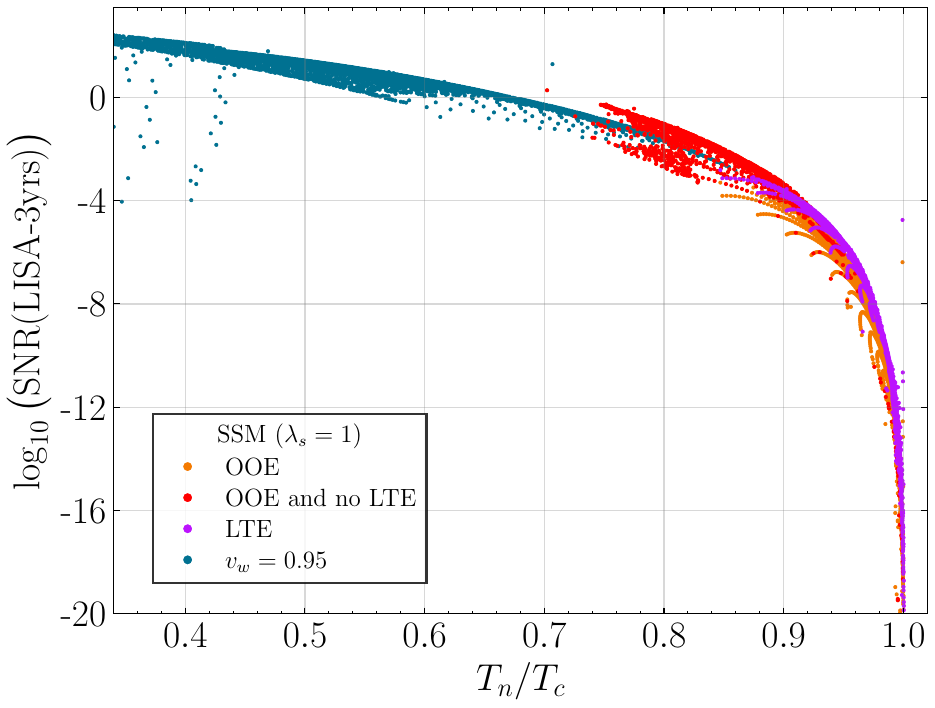}\,\,
\includegraphics[width=0.49\textwidth]{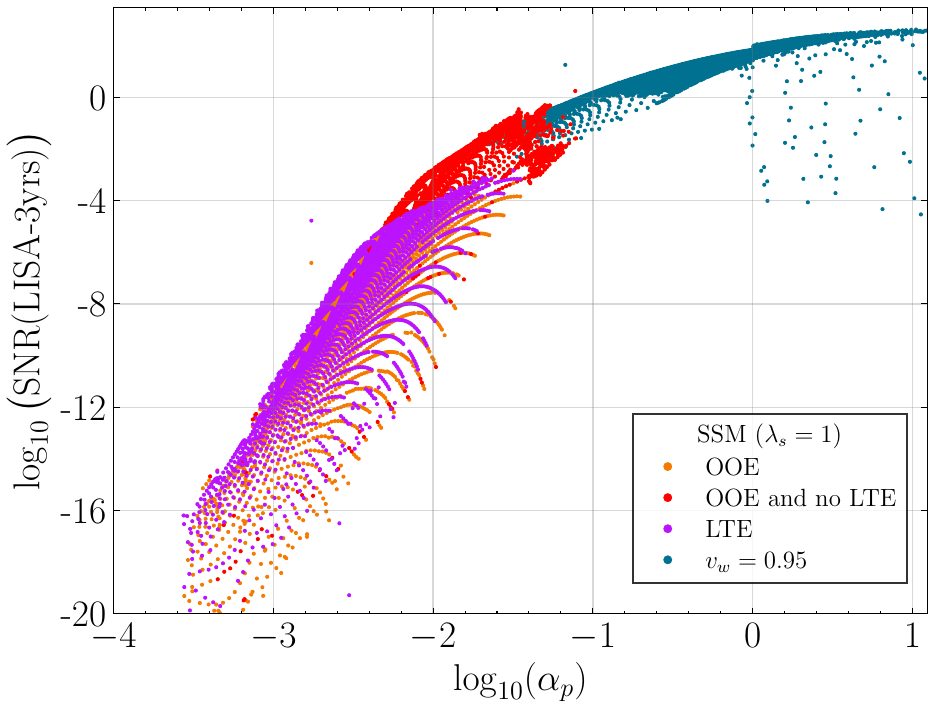}
\caption{Signal-to-noise ratio at LISA after 3 years of data taking as a function of the supercooling ratio (left) and of the phase transition strength $\alpha_p$ (right). 
We set $\lambda_s=1$ here while $\lambda_{hs}$ and $m_s$ are varied freely. Shown are the solutions with out-of-equilibrium corrections (orange), those in the local thermal equilibrium approximation (purple), and the cases where only solutions with out-of-equilibrium corrections exist (red). For the blue points no stationary wall velocity is found and  $v_w=0.95$ is used.}
\label{fig: SNR vs thermo param}
\end{figure}

As already noted, when no solution for the wall dynamics is found within the Boltzmann approach, we expect the transition to be an ultra-relativistic detonation, and set $v_w=0.95$.
In Fig.~\ref{fig: SNR param_space SSM}, right panel, we present the results for the SNR within the no-solution region obtained by fixing $v_w=0.95$. For fixed mass, the SNR increases with $\lambda_{hs}$, and points leading to an observable GW signal are found across the no-solution region. In particular, the ratio is maximised in the upper left corner, for $m_s\sim (60,100)$ GeV. Combined with the left panel of the same figure, this gives a complete account of the GW signal in the model parameter space, with the caveat that we fix the wall velocity to $v_w=0.95$ by hand in the no-solution region. 

\begin{figure}[t]
\centering
\includegraphics[width=0.59\textwidth]{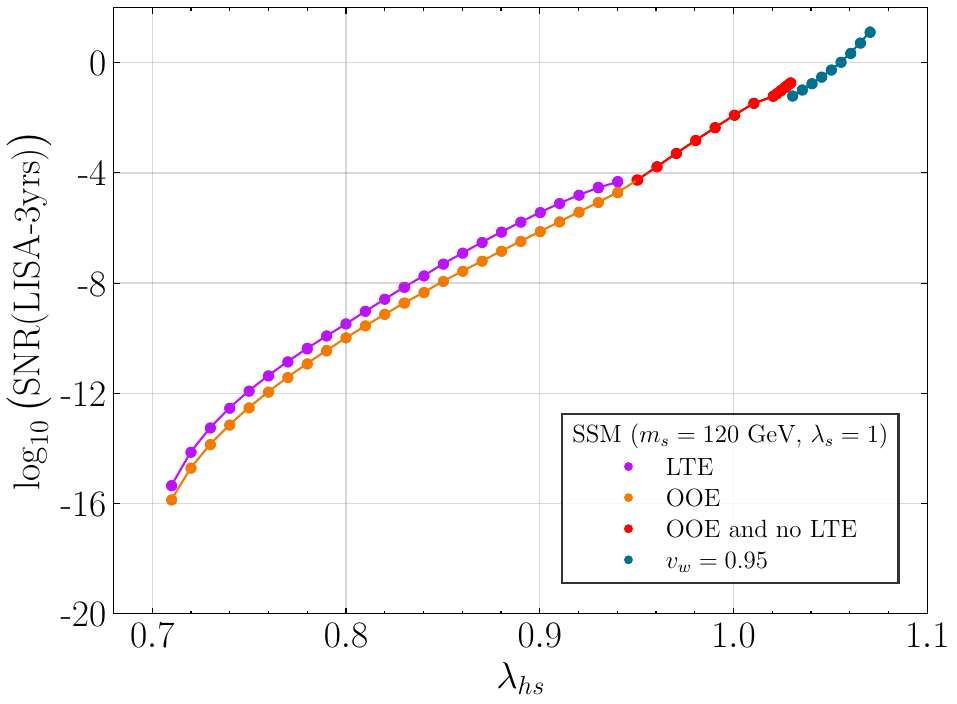}\caption{Evolution of the signal-to-noise ratio with the portal coupling $\lambda_{hs}$ for $m_s=120$ GeV and $\lambda_s=1$. The colour code is as in Fig.~\ref{fig: SNR vs thermo param}.}
\label{fig: SNR vs vw}
\end{figure}

To give a quantitative assessment of the correlation between the SNR, the thermodynamic parameters, and the wall velocity, we show in Fig.~\ref{fig: SNR vs thermo param} the results for the signal-to-noise ratio at LISA after 3 years of data taking as a function of $T_n/T_c$ and $\alpha_p$ for both the set of points within the solution region and those in the ultra-relativistic strip. One can see that, with $v_w=0.95$, a SNR larger than one requires $T_n/T_c\lesssim 0.65$ and $\alpha_p\gtrsim 10^{-1}$, somewhat away from the values we can access in the region with a Boltzmann solution. This provides a first indication of the thermodynamic conditions necessary to produce a detectable gravitational-wave signal with the planned LISA configuration. In this respect, given the initial configuration at nucleation, the dependence of the SNR on $v_w$ also needs to be taken into account. As shown in the Appendix, this dependence is non-trivial. Sweeping the $v_w\in(0,1)$ interval while keeping the input thermodynamic parameters $T_n,\,\alpha_n$ and $(\beta/H)_n$ fixed\footnote{We keep the input thermodynamic parameters fixed, but let the quantities determined by $v_w$, such as the percolation temperature, vary with it.}, the SNR first increases with $v_w$, reaches a maximum, and then decreases (see Fig.~\ref{fig: varying vw SNR} in the Appendix). This non-trivial dependence is such that the SNR is decreased by $1$-$2$ orders of magnitude at the boundary of the solution versus the no-solution region ($v_w$ jumps from $v_w\sim 0.7$ to $v_w=0.95$), and only moving to larger values of $\lambda_{hs}$ points with observable signals can be found.
This can be nicely seen
in Fig.~\ref{fig: SNR vs vw}, where we exemplary show the evolution of the ${\rm SNR}$ with the portal coupling $\lambda_{hs}$ for a given choice of singlet mass, $m_s=120$ GeV. 

These observations require us to pay some attention on how we treat the ultra-relativistic region. In fact, the choice $v_w=0.95$ is arbitrary, and is used to model the fact that in the $v_w\to 1$ limit other sources of friction will intervene to stop the wall. The behaviour of the SNR with $v_w$ highlighted above calls for a little caution.  To check whether the results found in the strip depend on the precise value chosen for $v_w$, we performed another scan of the ultra-relativistic strip by setting $v_w=0.99$. The outcome of this further scan is that the shift of $v_w$ has a mild effect on the ${\rm SNR}$, and the overall conclusions are unchanged.  

Returning to Fig~\ref{fig: SNR vs vw}, one sees that in the region where the LTE solution exists, the SNR evaluated with equilibrium velocity is larger than the one obtained with out-of-equilibrium contributions.
This follows from $v_w^{\rm LTE}>v_w^{\rm OOE}$ and the increase of the SNR with $v_w$ before the peak (see Fig.~\ref{fig: varying vw SNR} in the Appendix). However, points in the LTE region are far from leading to observable signals, with ${\rm SNR}\lesssim 10^{-4}$. The largest signals from non-relativistic walls, ${\rm SNR}\sim 0.5$, are actually obtained from the region where the LTE approximation cannot be applied. 

\begin{figure}[t]
\centering
\includegraphics[width=0.55\textwidth]{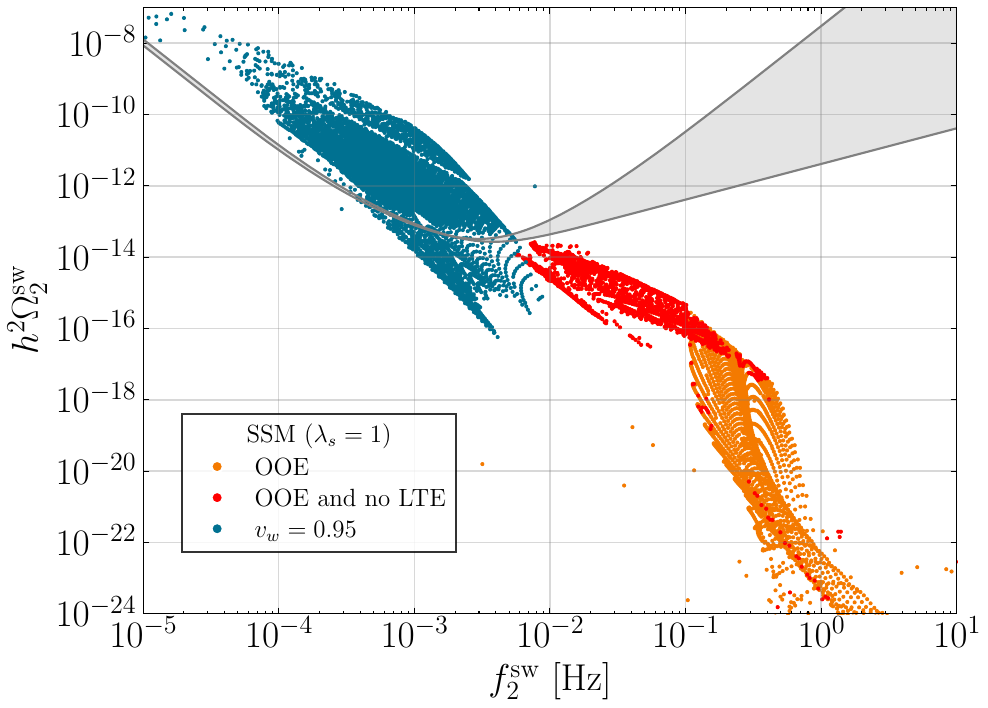} 
 \caption{Gravitational wave amplitude $h^2 \Omega_2^{\rm sw}$ for the sound-wave power spectrum versus the second frequency break $f_2^{\rm sw}$. The grey band denotes the sensitivity of the LISA experiment after 3 years of data taking, as explained in the text. Shown are the solutions with out-of-equilibrium corrections  in the cases where only solutions with out-of-equilibrium corrections exist (red) and cases where an LTE approximation is feasible (orange). For the blue points no stationary wall velocity is found and  $v_w=0.95$ is used.
 }
\label{fig: SNR f2 O2}
\end{figure}

To illustrate this point further, we show in Fig.~\ref{fig: SNR f2 O2} the 
projection of the results on the plane 
of the gravitational wave amplitude $h^2 \Omega_2^{\rm sw}$ for the dominant sound-wave power spectrum versus the second frequency break $f_2^{\rm sw}$. The grey band denotes the sensitivity of the LISA experiment after 3 years of data taking. The points above (below) the band have a SNR $>1$ ($< 1$), while points lying within the grey area can have a SNR $> 1$ or $< 1$ depending on the value of the first frequency break $f_1^{\rm sw}$.
The results shown in Fig.~\ref{fig: SNR f2 O2} represent the main outcome of our investigation of the SSM. Comparing results obtained in the region where an LTE solution exists with the full set of out-of-equilibrium results highlights the importance of accounting for non-equilibrium contributions when identifying potentially observable signals. For instance, increasing the observation time would rescale the ${\rm SNR}$ by a factor $\sqrt{\mathcal T_{\rm new}/\mathcal T_{\rm old}}$. Consequently, the gray band in Fig.~\ref{fig: SNR f2 O2} would shift downwards, and red points (i.e.~those that cannot be described, not even approximately, within the LTE framework) would cross it well before the orange ones (i.e.~those for which at least an approximate solution can be obtained within the LTE approach). 
Our results indicate that observation times $\gtrsim 10^8$ years would be required for even the most promising points in the LTE region to reach a ${\rm SNR}\sim 1$, whereas $\sim 10$ years of observation appear to be sufficient for the most promising among the red points. This suggests that, if GW signals from steady, non-relativistic walls are to be detected, dealing with the Boltzmann equation is unavoidable.

\section{The CP-Conserving 2-Higgs Doublet Model \label{sec:2hdm}}

In this section, we consider the CP-conserving or real  2HDM~\cite{Lee:1973iz,Branco:2011iw}, denoted as R2HDM in the following. The field content of the R2HDM Higgs sector is given by two complex SU(2) doublets
\begin{eqnarray}
\Phi_a \equiv \left( \begin{array}{c} \Phi^+_a \\ \Phi^0_a \end{array}\right) \;, \quad a=1,2 
\end{eqnarray}
of hypercharge one.
In order to avoid Higgs-mediated flavor changing neutral currents (FCNCs) at tree-level, a discrete $\boldsymbol{\mathbb{Z}_2}$ symmetry is imposed on the Higgs Lagrangian, chosen in a basis where it acts on the doublets as $\Phi_1\rightarrow \Phi_1,\ \Phi_2
\rightarrow -\Phi_2$ . The symmetry is then extended to the fermionic sector, such that in this basis all the
fermions of a given electric charge couple to only one Higgs doublet~\cite{Glashow:1976nt,Paschos:1976ay}. We consider in this work the R2HDM type I, with the doublet $\Phi_2$ coupling to all quarks and leptons~\cite{Ferreira:2010xe}. 
The analysis  can be extended to the other three possible types of $\mathbb{Z}_2$ charge assignments. While the corresponding experimental constraints, including those from the flavour sector, can modify the region of the parameter space available for phase transitions, the treatment of the Boltzmann equations remains unchanged.\footnote{Additionally, the top quark  couples only to $\Phi_2$ for all four types, so variations of the Yukawa type have no influence on the top-quark mass and its functional form.} Retaining only the top-quark non-equilibrium contribution to the wall dynamics is  a reasonable approximation for the phenomenologically viable scenarios considered, as discussed in Section~\ref{sec: scalar EoMs}. 
In scenarios where a Yukawa coupling beyond the top-quark one becomes sufficiently enhanced to be comparable to $y_t$, the out-of-equilibrium contribution of the corresponding species must be included in the computation.

\subsection{Model Description and Constraints}

Considering the symmetries imposed, the renormalisable tree-level  scalar potential is given
by
\begin{align}
\begin{split}
V_{\text{tree}} &= m_{11}^2 \Phi_1^\dagger \Phi_1 + m_{22}^2
\Phi_2^\dagger \Phi_2 - \left[m_{12}^2 \Phi_1^\dagger \Phi_2 +
  \mathrm{h.c.} \right] + \frac{1}{2} \lambda_1 ( \Phi_1^\dagger
\Phi_1)^2 +\frac{1}{2} \lambda_2 (\Phi_2^\dagger \Phi_2)^2 \\
&\quad + \lambda_3 (\Phi_1^\dagger \Phi_1)(\Phi_2^\dagger\Phi_2) +
\lambda_4 (\Phi_1^\dagger \Phi_2)(\Phi_2^\dagger \Phi_1)
+ \left[ \frac{1}{2} \lambda_5 (\Phi_1^\dagger\Phi_2)^2  + \mathrm{h.c.} \right] \ ,
\end{split}\label{eq:model_r2hdm}
\end{align}
where a soft $\boldsymbol{\mathbb{Z}_2}$-breaking term, $m_{12}^2\neq 0$, is introduced. Additionally, CP conservation is imposed, rendering all parameters in Eq.~\eqref{eq:model_r2hdm} real. The field content of the model consists of eight real scalar components
\begin{equation}\label{eq: doublets general}
\Phi_1 = \frac{1}{\sqrt2}
\begin{pmatrix}\phi_1+i\phi_2\\
\phi_3 + i \phi_4
\end{pmatrix}\,,
\quad
\Phi_2 = \frac{1}{\sqrt2}
\begin{pmatrix}
\phi_5+i\phi_6\\
\phi_7+i\phi_8
\end{pmatrix}\,,
\end{equation}
and in principle all of them could participate in phase transitions and acquire non-flat bounce profiles. However, the $\mathrm{SU}(2)_L \times \mathrm{U}(1)_Y$ gauge structure allows us to reduce the number of background field directions that can develop a non-zero field value from eight to four. Invariance under $SU(2)_L$
can be used, as in the Standard Model, to remove three components from one of the doublets, say $\phi_1,\,\phi_2$ and $\phi_4$ in $\Phi_1$. The residual $U(1)_{\rm EM}$ acts trivially on $\Phi_1$, but not on $\Phi_2$, and can be used to rotate the complex charged field $\phi_c=\phi_5+i\phi_6$ to make it real. Altogether, this reduces the number of independent scalar background variables to four, greatly simplifying the evaluation of the bounce solution and of the dynamical solution.

The four directions in which the two doublets can develop a non-zero field value, i.e.~the four background fields, can be written as
\begin{align}\label{eq:2hdmminimum}
\langle \Phi_1 \rangle_{T \ne 0}= \frac{1}{\sqrt{2}}\begin{pmatrix}0\\\omega_1\end{pmatrix}\,,\quad
\langle \Phi_2 \rangle_{T \ne 0} = \frac{1}{\sqrt{2}}\begin{pmatrix}\omega_\text{CB}\\\omega_2+i\omega_\text{CP}\end{pmatrix}\,,
\end{align}
where all fields  are real. While at $T\ne 0$, non-trivial minima can appear in any of the directions, and all four fields can acquire non-trivial profiles and participate in phase transitions, at $T=0$ the vacuum expectation values (VEVs) must be of the form,
\begin{align}
\label{potmin}
\langle \Phi_1 \rangle_{T=0}={\frac{1}{\sqrt{2}}} \left(
\begin{array}{c} 0\\ v_1\end{array}\right), \qquad \langle
\Phi_2\rangle_{T=0}=
{\frac{1}{\sqrt{2}}}\left(\begin{array}{c}0\\ v_2
\end{array}\right)\,,
\end{align}
where $v_1$ and $v_2$ are real and non-negative such that 
\begin{equation}
    v\equiv (v_1^2+v_2^2)^{1/2}={\frac{2 m_W}{g}}= (\sqrt{2}\,G_F)^{-1/2}=246~{\rm GeV}\,.
\end{equation}
As a consistency condition, a valid parameter point is then required to satisfy
\begin{equation}
    \left.\{\omega_{\text{CB}},\,\omega_1,\,\omega_2,\,\omega_\text{CP}\}\right|_{T=0}
    = \{0,v_1,v_2,0 \}\,.
\end{equation}
As additional consistency condition, we require the calculated next-to-leading-order (NLO) global minimum to coincide with the EW vacuum at zero temperature. Moreover, in the high-temperature limit the effective potential is required to be bounded from below, with its global minimum corresponding to the origin, cf.~e.g.~Ref.~\cite{Aoki:2023lbz} for further details.  

\renewcommand{\arraystretch}{1.4}
\begin{table}[H]
\centering
\begin{tabular}{@{\hspace{1.0mm}}c|c@{\hspace{3.0mm}}c@{\hspace{3.0mm}}c@{\hspace{3.0mm}}c@{\hspace{3.0mm}}c@{\hspace{3.0mm}}c@{\hspace{3.0mm}}c@{\hspace{1.0mm}}}
\toprule
& $m_{H_1}$ [GeV] & $m_{H_2}$ [GeV] & $m_A$ [GeV] & $m_{H^\pm}$ [GeV] & $\tan\beta$ &
$c_{H_\text{non-SM} VV}$ & $m_{12}^2$ [GeV$^2$] \\ \midrule
\textbf{NH} & $125.09$ & $[130, 1500]$ & $[30, 1500]$ & $[30, 1500]$ & $[0.8, 250]$ & $[-0.5, 0.5]$ & $[10^{-3}, 10^6]$ \\
\textbf{IH} & $[30, 120]$ & $125.09$ & $[30, 1500]$ & $[30, 1500]$ & $[0.8, 120]$ & $[-0.5, 0.5]$ & $[10^{-3}, 10^6]$ \\ \bottomrule
\end{tabular}
\caption{Scan ranges of the R2HDM  input parameters, cf.~Eq.~\eqref{eq:2hdminput}, where NH (IH) refers to the mass ordering where the lighter (heavier) of the two neutral scalar Higgs bosons is the SM-like Higgs $H_\text{SM}$, \text{\textit{i.e.}}~$H_1 (H_2) \equiv H_\text{SM}$.}
\label{tab:r2hdmranges}
\end{table}

\renewcommand{\arraystretch}{1}

Before closing this section, we discuss the set of independent parameters we use to sample the model. In order to study the zero-temperature phenomenology, the ratio of the two VEVs is replaced by
\begin{equation}
\tan\beta = \frac{v_2}{v_1} \;,
\end{equation}
where $\beta$  at tree level coincides with the rotation angle that diagonalizes the charged Higgs and neutral CP-odd mass-squared matrices. The neutral CP-even mass-squared matrix is diagonalized by  the mixing angle $\alpha$. The Higgs spectrum consists of two CP-even scalar Higgs bosons, $H_1$ and $H_2$, one pseudoscalar Higgs boson, $A$, and a charged Higgs pair, $H^\pm$. We take $H_1$ to be the lighter of the two CP-even Higgs bosons, i.e.~$m_{H_1}<m_{H_2}$, and consider the cases of \emph{normal hierarchy} (NH), where the SM-like Higgs, denoted by $H_{\text{SM}}$ from now on, is the lighter CP-even Higgs state, $m_{H_1} =  m_{H_{\text{SM}}}$, and \emph{inverted hierarchy} (IH), where the SM-like Higgs is the heavier CP-even state, $m_{H_2}=m_{H_{\text{SM}}}$.
The chosen eight independent input parameters follow  Ref.~\cite{Biermann:2026wzh} and are given by
\begin{equation}
    v\,,\; \tan\beta\,, \; c_{H_{\text{non-SM}} VV} \,, \; m_{H_1} \,,\; m_{H_2} \,,\; m_{A} \,,\; m_{H^\pm} \,, \; m_{12}^2 \;,
\label{eq:2hdminput}
\end{equation}
where $\alpha$ is replaced by the coupling factor $c_{H_{\text{non-SM}}VV}$ of the non-SM-like CP-even Higgs boson $H_{\text{non-SM}}$ coupling to the massive gauge bosons $(V \equiv Z,W^\pm)$ with respect to the corresponding Higgs coupling in the SM. We have imposed a minimum mass splitting of $5$ GeV between the two CP-even scalars to avoid near-degenerate Higgs states, for which a dedicated treatment of collider constraints would be required.

The numerical programs used for validation of the parameter points are \texttt{ScannerS}~\cite{Coimbra:2013qq,Muhlleitner:2020wwk} and \texttt{BSMPT} version 3.3.1~\cite{Basler:2024aaf}. In addition to the previously mentioned consistency constraints, we consider a list of theoretical and experimental constraints: boundedness from below~\cite{Kanemura:1999xf,Ivanov:2006yq,Maniatis:2006fs,Branco:2011iw}; the requirement that the electroweak vacuum be the global minimum\footnote{This is a conservative choice that greatly simplifies the analysis. Viable points could also be metastable, with large decay time compared to the age of the Universe \cite{Branchina:2018qlf}.} at $T=0$, determined through the discriminant introduced in Ref.~\cite{Barroso:2013awa}; perturbative unitarity~\cite{Kanemura:1993hm,Akeroyd:2000wc,Horejsi:2005da,Ginzburg:2005dt}; and electroweak precision data~\cite{Baak:2014ora}, implemented through the oblique parameters $S$, $T$, and $U$~\cite{Grimus:2007if}. We use \texttt{HiggsTools-1.2}~\cite{Bechtle:2008jh,Bechtle:2013xfa,Bahl:2022igd,Bahl:2026yal} to test compatibility with LHC Higgs data through the \texttt{HiggsSignals} module and to constrain direct searches for new particles through the \texttt{HiggsBounds} module. Finally, flavour constraints are imposed following the global fit of Ref.~\cite{Haller:2018nnx}, taking into consideration the exclusion regions derived from Refs.~\cite{Haber:1999zh,Deschamps:2009rh,Mahmoudi:2009zx,Hermann:2012fc,Misiak:2015xwa,Misiak:2017bgg,Misiak:2020vlo,HFLAV:2016hnz,CMS:2014xfa,LHCb:2017rmj}.

The sampling follows the parameter ranges given in Table~\ref{tab:r2hdmranges}. We consider all datasets produced for the results presented in Ref.~\cite{Biermann:2026wzh}, supplemented by additional samples targeting regions of interest. The scan strategy combines an extensive random scan, multiple consecutive targeted Gaussian scans, that is, scans with Gaussian distributions centered around points of interest, and a machine learning black-box optimization using the Covariance Matrix Adaptation Evolution Strategy (CMA-ES)~\cite{10.1162/106365601750190398,hansen2023cmaevolutionstrategytutorial}. The latter is augmented by the Histogram-Based Outlier Score (HBOS) method~\cite{HBOS} for outlier detection, which is used to improve the exploration of the mass parameter space with respect to the strength of the phase transition. Details of the implementation in extended scalar sectors can be found in Refs.~\cite{deSouza:2022uhk,Romao:2024gjx,deSouza:2025bpl,Boto:2025ovp,Boto:2026gzj,deSouza:2026sta}.

\subsection{Results for One-Step Phase Transitions - Normal Hierarchy}

In this section we consider the set of phenomenologically viable R2HDM points with a single phase transition, which starts from the symmetric phase at $T=1$~TeV, $\omega_1=\omega_2=\omega_\text{CB}=\omega_\text{CP}=0$, transitions in the neutral  electroweak broken phase $\omega_{\text{EW}} = \sqrt{\omega_1^2 + \omega_2^2} \ne 0$ and evolves, as the universe cools down, into the  EW vacuum with $v=246\,\text{GeV}$ at $T=0$. 

\begin{figure}[t]
\centering
\subfloat{\includegraphics[width = 5in]{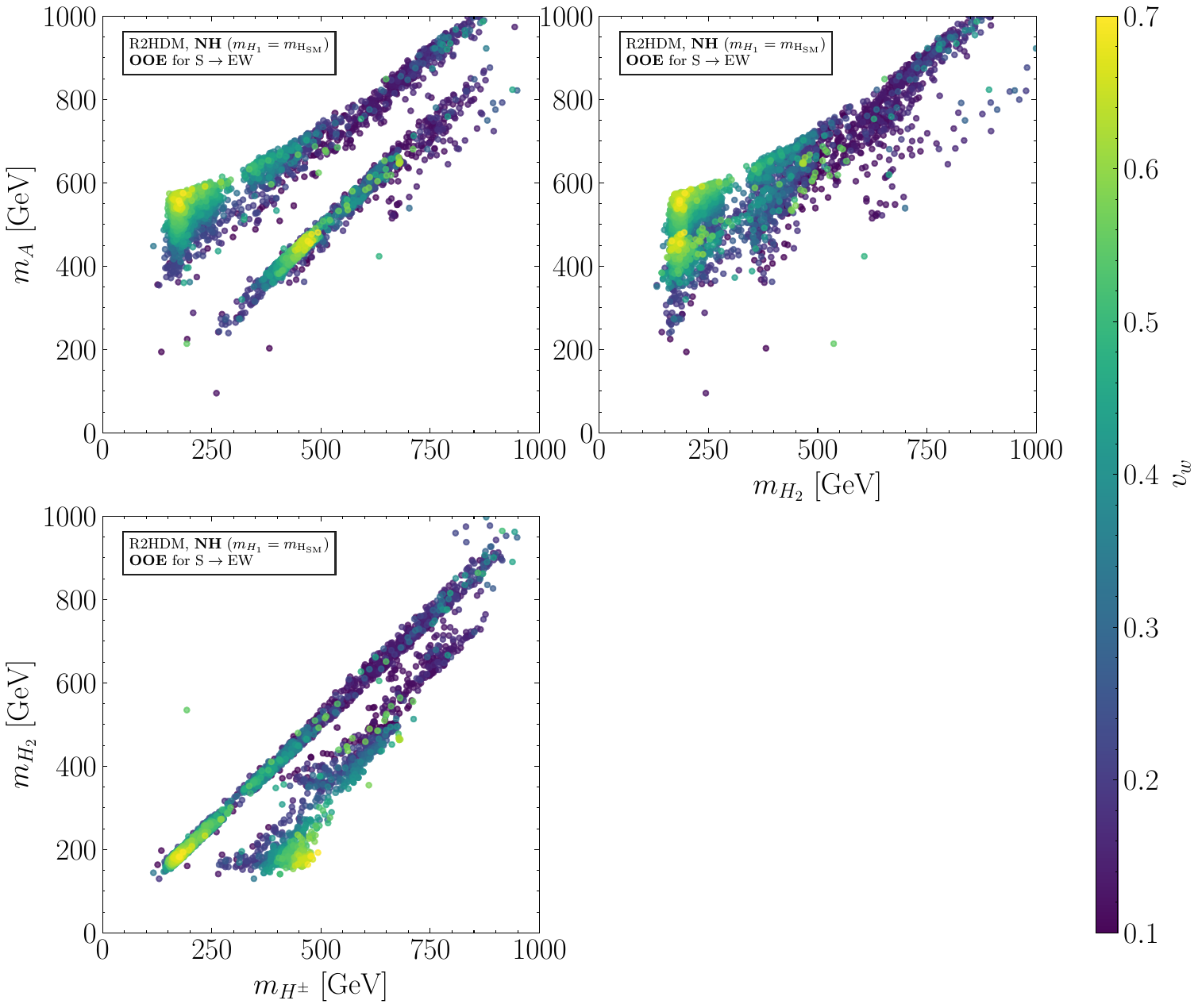}} \\
\caption{ Mass spectra of points with one-step phase transitions in the R2HDM with normal hierarchy. Upper left: $m_{A}$ versus $m_{H^\pm}$; upper right: $m_{A}$ versus $m_{H_2}$; lower left: $m_{H_2}$ versus $m_{H^\pm}$. The color bar shows the results for the wall velocity including OOE effects.}
\label{fig:S_grid}
\end{figure}

In Fig.~\ref{fig:S_grid}, we show for the 
normal hierarchy the mass spectrum in the parameter planes
$m_A$ versus $m_{H^\pm}$ (upper left), $m_A$ versus $m_{H_2}$ (upper right), and $m_{H_2}$ versus $m_{H^\pm}$ (lower left) for the points with a first-order one-step phase transition. All points shown satisfy the applied experimental and theoretical constraints. 
The colour bar denotes the wall velocities obtained from the calculation including  out-of-equilibrium  effects. The highest wall velocities are found for lighter scalar masses, which correspond to stronger phase transitions for which a terminal wall velocity can be determined. The impact of the electroweak precision observables, incorporated through the $S, T,$ and $U$ constraints, is reflected in the approximate alignment of the charged Higgs mass $m_{H^\pm}$ with either $m_{H_2}$ or $m_A$~\cite{Haber:2010bw}.  The two mass regions with the highest wall velocities are centered around $m_{H_2} \approx m_{H^\pm} \approx 190$ GeV and $m_A \approx m_{H^\pm} \approx 420$ GeV.  These regions were found in Ref.~\cite{Biermann:2026wzh} to provide the strongest phase transitions.

\begin{figure}[h]
\centering
\includegraphics[width=0.49\textwidth]{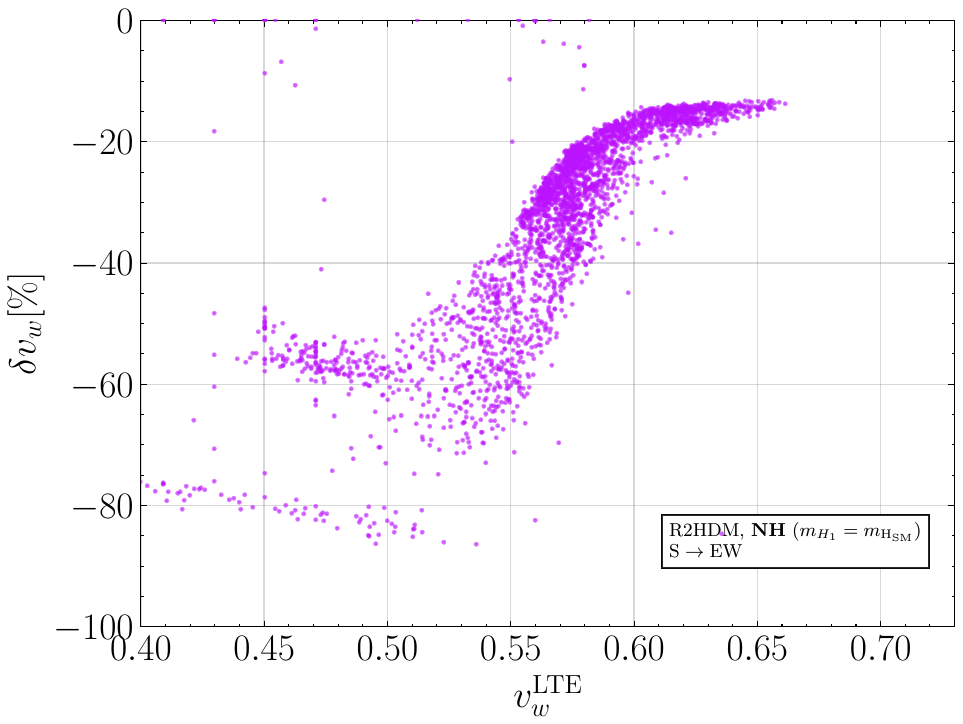}
\,
\includegraphics[width=0.49\textwidth]{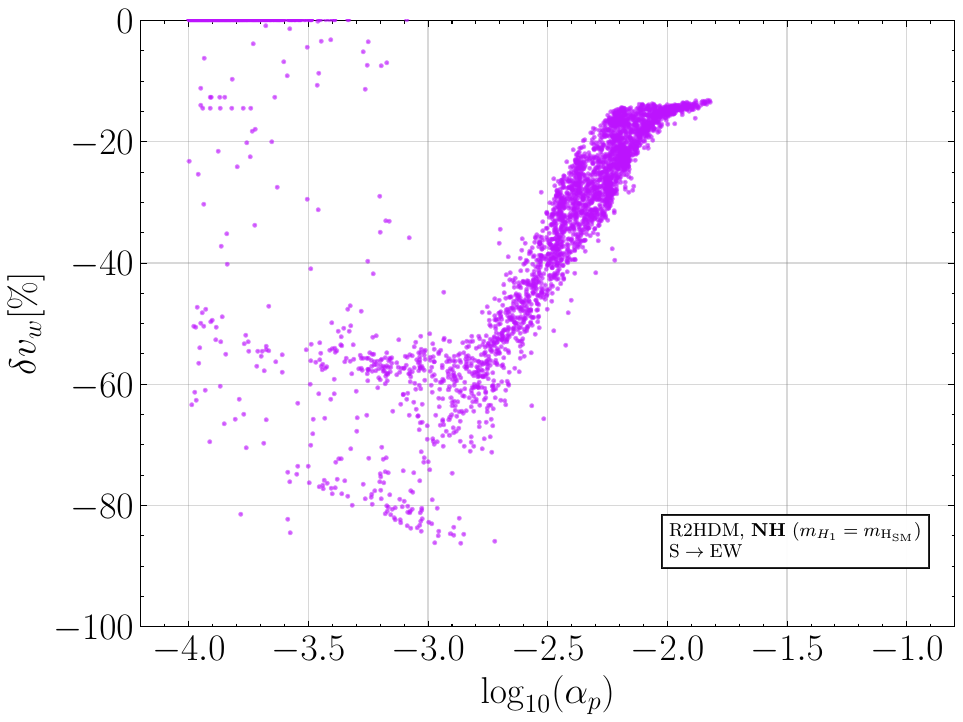}
\caption{ Relative deviation in the the wall velocity $\delta v_w = (v_w^{\rm OOE}-v_w^{\rm LTE})/v_w^{\rm LTE}$ with respect to the LTE wall velocity $v_w$ (left) and the latent heat $\alpha_p$ (right). }
\label{fig:S_changev}
\end{figure}

A notable feature of the results is the substantial difference between the full OOE calculation and the LTE approximation. This difference is quantified in Fig.~\ref{fig:S_changev}, left panel, which shows the relative deviation in the wall velocity,
$\delta v_w = (v_w^{\rm OOE}-v_w^{\rm LTE})/v_w^{\rm LTE}$, as a function of $v_w^{\rm LTE}$. The figure shows that, even for transitions for which an LTE solution exists, the inclusion of out-of-equilibrium effects can lead to substantial quantitative differences. We show the wall velocity deviation $\delta v_w$ in terms of  the transition strength expressed through the released latent heat $\alpha_p$ in the right panel of Fig.~\ref{fig:S_changev}. For the dataset considered, the two calculations differ by at least $15\%$ for the strongest transitions. For weaker transitions with $v_w^{\rm LTE}\lesssim 0.52$ and $\alpha_p\lesssim 10^{-3}$, the difference becomes increasingly irregular. We attribute this behaviour to the inherent numerical instability of the calculation when the transition is too weak to induce a significant plasma response, and the potential barrier becomes flat. There is also an element of sampling artifact in the weakest and strongest transition regions, resulting from the strategy used to select seed points for the algorithm to then identify neighbouring viable solutions, reflected in the varying point density across the plots.

\begin{figure}[t]
\centering
\includegraphics[width=0.45\textwidth]{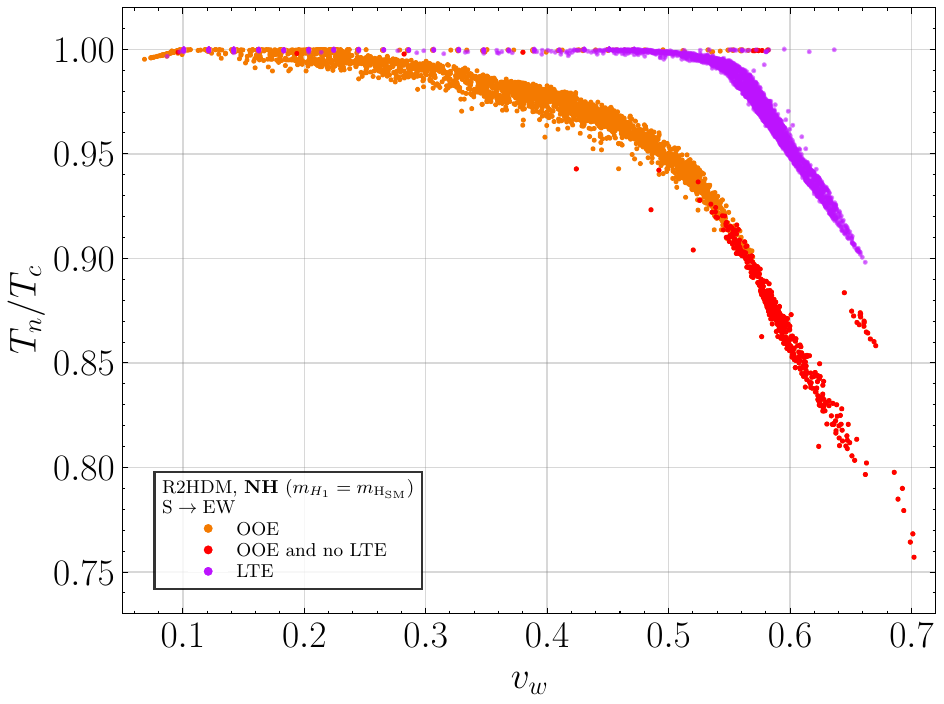}\qquad
\includegraphics[width=0.465\textwidth]{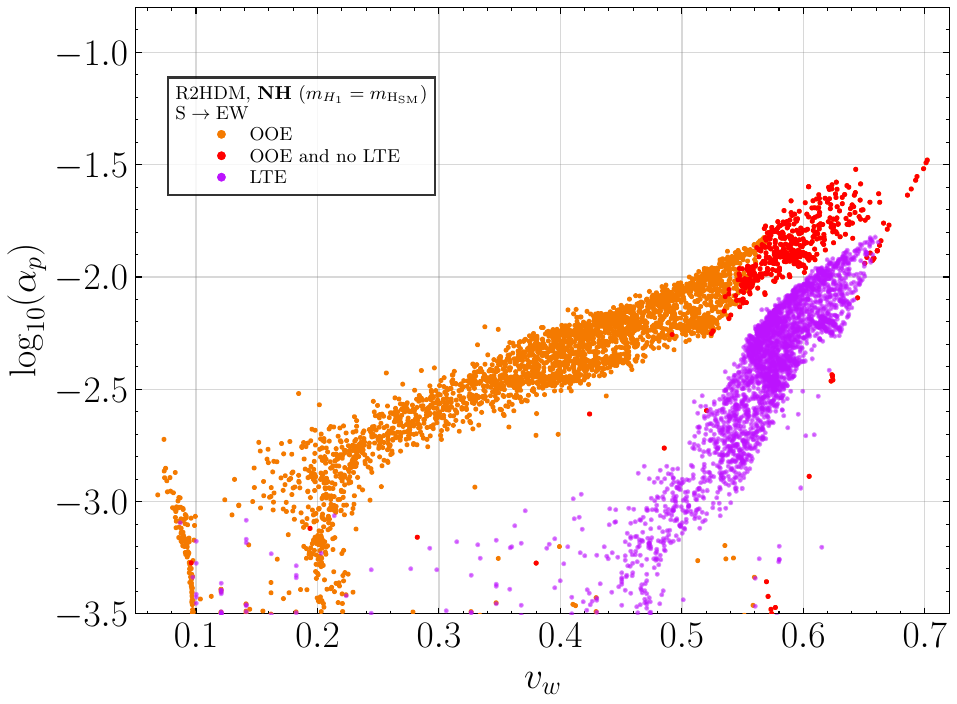} 
\includegraphics[width=0.49\textwidth]{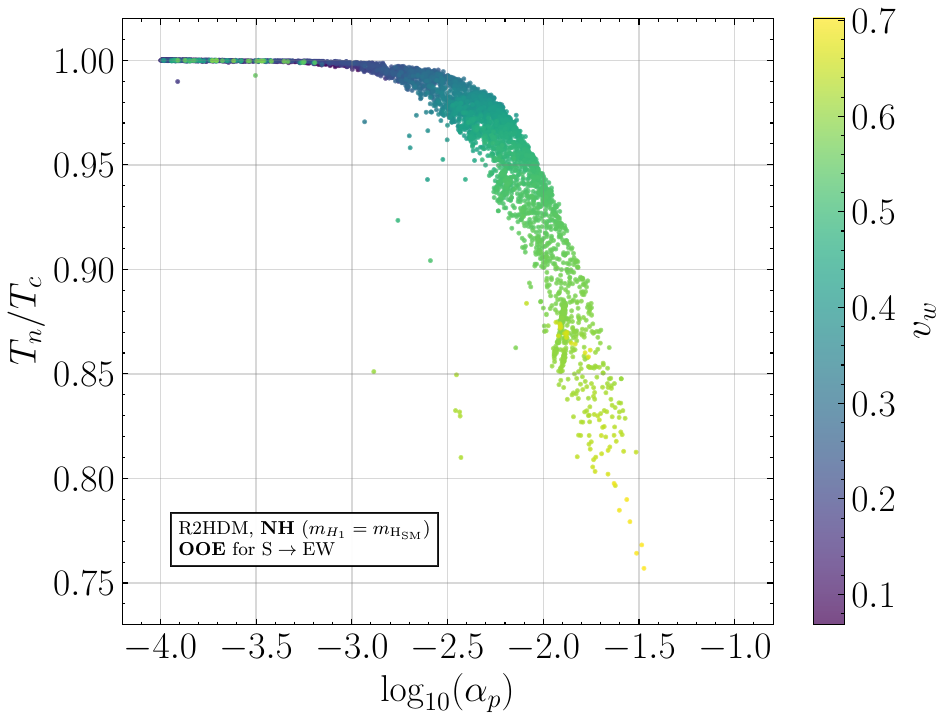}\,
\includegraphics[width=0.49\textwidth]{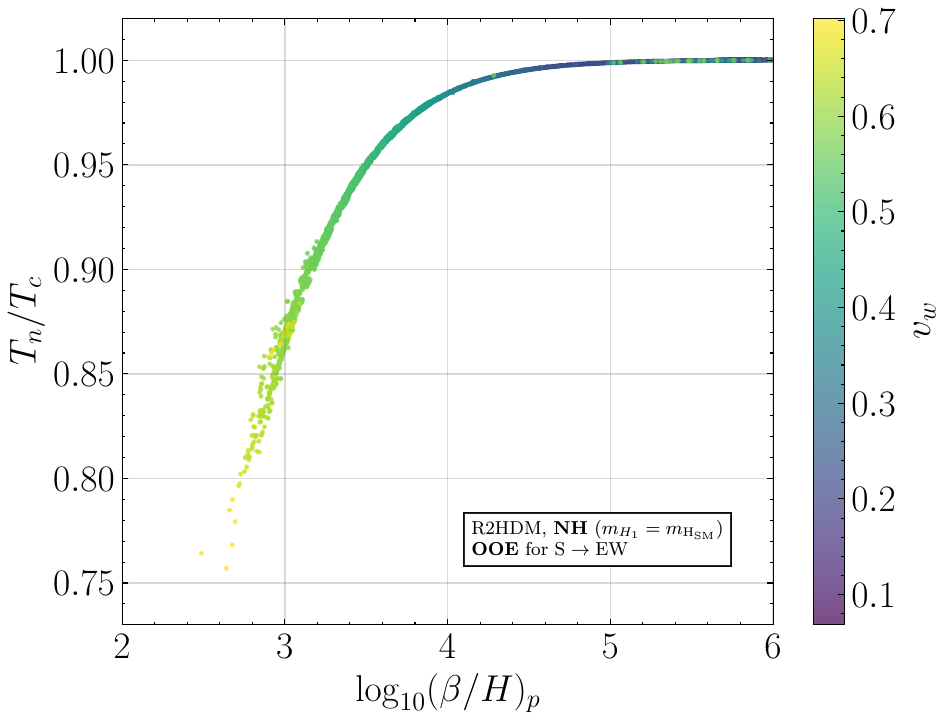}
\caption{Upper row: thermodynamic parameters $T_n/T_c$ (left) and $\alpha_p$ (right) versus the wall velocity $v_w$. Purple points correspond to the LTE result, while orange (red) points correspond to the full calculation including out-of-equilibrium friction terms when an LTE solution exists (does not exist). 
Lower row: supercooling ratio $T_n/T_c$ versus latent heat $\alpha_p$ (left) and inverse duration $(\beta/H)_p$ (right). The colour scale shows the obtained value for the wall velocity, including OOE effects.}
\label{fig:S_vwall_OOE}
\end{figure}

Having identified the regions of the scalar mass spectrum that yield the highest wall velocities, we now examine the dependence of $v_w$ on  the thermodynamic parameters.
In the first row of  Fig.~\ref{fig:S_vwall_OOE}, we show the supercooling ratio $T_n/T_c$ (upper left) and the latent heat $\alpha_p$ (upper right) versus the calculated wall velocity. Following the colour coding adopted for the two-dimensional projections in Sec.~\ref{sec:rxsm} and used throughout the remainder of this section, the results obtained in the LTE approximation are shown in purple, while the orange (red) points correspond to the full calculation including out-of-equilibrium friction terms for transitions where an LTE solution does (does not) exist. Note that there are some orange points hidden behind the red points. Similar to the singlet model discussed previously, we find that the LTE approximation provides solutions only down to approximately $T_n/T_c\gtrsim 0.9$. Including the out-of-equilibrium effects extends the range of viable solutions to significantly stronger supercooling, with the red points reaching $T_n/T_c \gtrsim 0.75$.  This extension is also reflected in the latent heat, with the full out-of-equilibrium calculation allowing transitions with significantly larger values of $\alpha_p$. 

In contrast to the case studied in Sec.~\ref{sec:rxsm}, in the scenario shown here, the transition involves two neutral CP-even fields both acquiring non-trivial minimum values in the transition. The comparison of Fig.~\ref{fig:S_vwall_OOE} (upper left) with Fig.~\ref{fig: vw supercooling SSM} (upper) shows that the behaviour of the wall velocity with respect to the supercooling ratio is similar for both models, and hence to a good extent qualitatively model-independent. The different coverage of the parameter space is (apart from the different scanning procedure) due to the here applied experimental and theoretical constraints, which remove first-order phase transitions incompatible with these constraints.

In the second row of Fig.~\ref{fig:S_vwall_OOE}, we show in two plots the  thermodynamic parameters, $T_n/T_c$ versus $\alpha_p$ (lower left) and versus $(\beta/H)_p$ (lower right). The colour code denotes the wall velocity. The relation between these quantities and the wall velocity is the same as the one shown in Fig.~\ref{fig: vw supercooling SSM} (lower) for the SSM, underlining  the model-independence of the results. 

\begin{figure}[tp]
\centering
\includegraphics[width=0.49\textwidth]{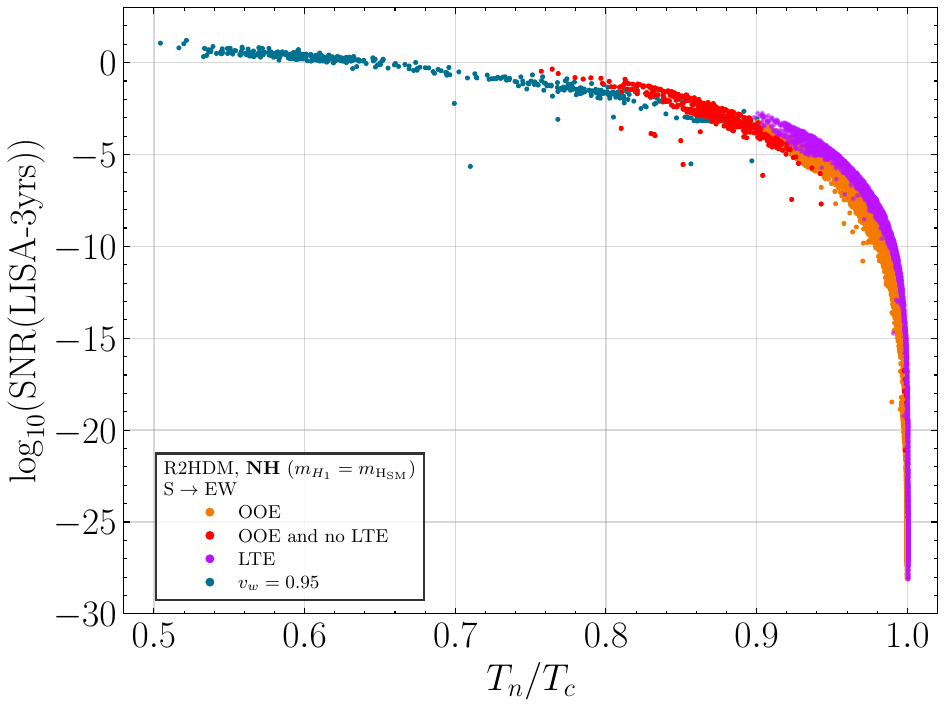}\,\,
\includegraphics[width=0.49\textwidth]{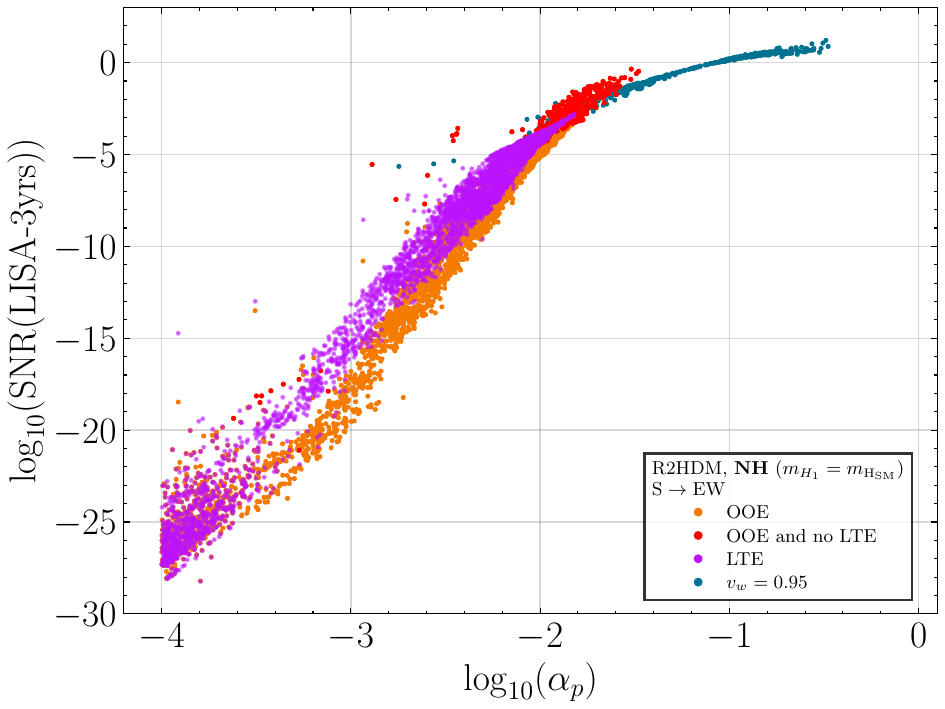}\\
\caption{Signal-to-noise ratio (SNR) for the LISA experiment after three years of data taking versus the supercooling ratio (left) and the released latent heat (right). The colour code is as in  Fig.~\ref{fig: SNR vs thermo param}. }
\label{fig:S_alpha_SNR}
\end{figure}

We now move on to the analysis of the GW signatures. In Fig.~\ref{fig:S_alpha_SNR}, we present the signal-to-noise ratio for the generated stochastic GW background as a function of the supercooling ratio $T_n/T_c$ (left) and the latent heat $\alpha_p$ (right), showing a clear correlation between the quantities. Importantly, the parameter points identified as having no solution in the LTE approximation (red points)  correspond directly to those exhibiting the highest amplitude among the points for which a wall velocity is obtained.  A second notable feature of Fig.~\ref{fig:S_alpha_SNR} is that no solution with a signal-to-noise ratio larger than one was found for non-relativistic transitions. These findings are consistent with those obtained for the singlet model, shown in Fig.~\ref{fig: SNR vs thermo param}. Additionally, we see from the figure that observable signals are reached only for $T_n/T_c\lesssim 0.65$ and $\alpha_p\gtrsim 10^{-1}$. This is again in agreement with the findings of the previous section for the SSM (see Fig.~\ref{fig: SNR vs thermo param}).

\begin{figure}[tp]
\centering
\includegraphics[width=0.6\textwidth]{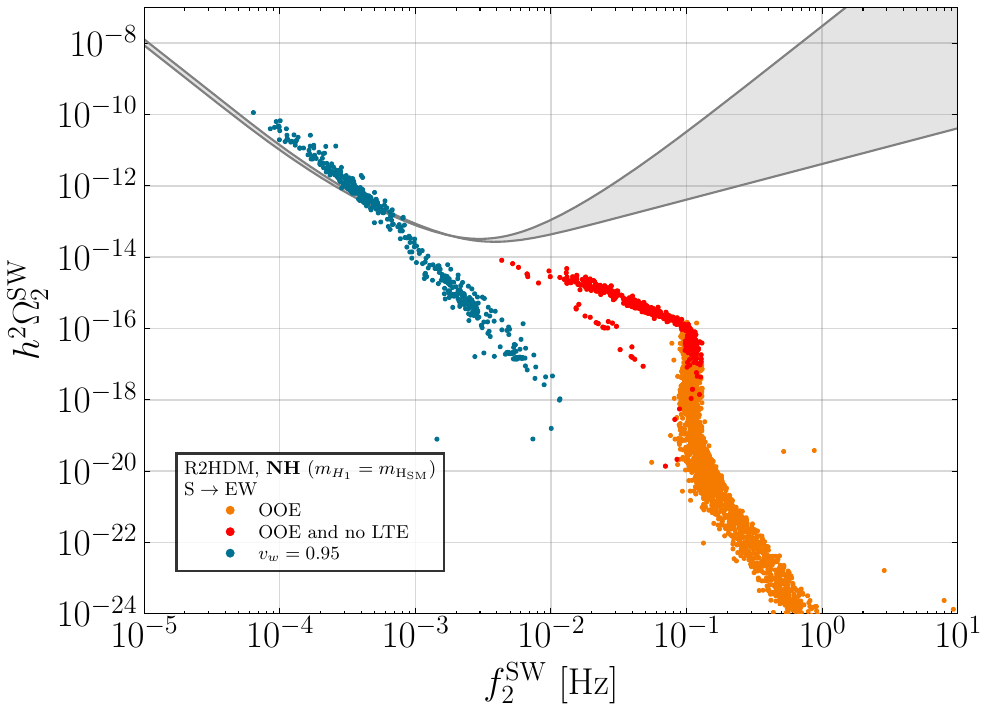}
\caption{Gravitational wave amplitude $h^2\Omega_2^\text{sw}$ for the sound-wave power spectrum versus the characteristic frequency $f_2^\text{sw}$.
The grey band denotes the sensitivity of the LISA experiment after 3 years of data taking: points above (below) the band have a SNR $>1$ ($< 1$), while points lying within the grey area can have a SNR $> 1$ or $< 1$ depending on their value of $f_1^{\text{sw}}$. The points shown correspond to solutions for which out-of-equilibrium (OOE) corrections are included but an LTE solution is not possible (red), and those for which an LTE approximation is also feasible (orange). For the blue points, no stationary wall velocity is found, and the value  $v_w$=0.95 is adopted.}
\label{fig:S_SNR}
\end{figure}

In Fig.~\ref{fig:S_SNR}, we show the gravitational wave amplitude $h^2\Omega_2^\text{sw}$ for the sound-wave power spectrum versus the characteristic frequency $f_2^\text{sw}$. We show the results for the points where a terminal wall velocity is reached applying the OOE approach, where for orange (red) points an LTE solution exists as well (does not exist). The blue points correspond to scenarios where no terminal wall velocity is reached, and we set the wall velocity to $v_w=0.95$. The result is consistent with Fig.~16 of Ref.~\cite{Biermann:2026wzh} in the region of the  strongest phase transitions, having included the same dataset supplemented by additional scans performed for this paper.  Here, we find the largest signal-to-noise ratio, leading also to detectable signals for lower frequencies, whereas for the points where a terminal wall velocity is found the GW signals are at least about one order of magnitude below sensitivity. The largest signals are obtained in the OOE approach where no LTE solution exists. The behaviour is similar to the one in the SSM, cf.~Fig.~\ref{fig: SNR f2 O2}.

\begin{figure}[tp]
\centering
\includegraphics[width=0.6\textwidth]{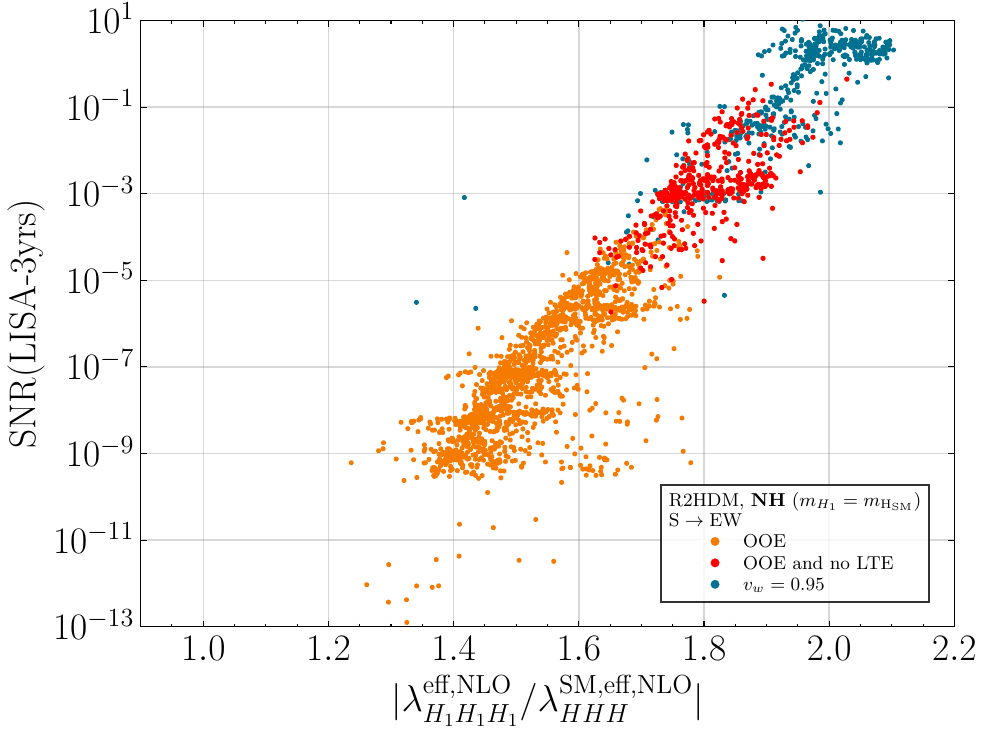} \\
\caption{Effective trilinear Higgs self-coupling of the SM-like
Higgs at NLO normalised to the corresponding SM value versus the signal-to-noise ratio for the LISA experiment after three years of data taking. The color code is the same as in Fig.~\ref{fig:S_SNR}. }
\label{fig:NW_S_EW_kl}
\end{figure}

In Fig.~\ref{fig:NW_S_EW_kl} we show the SNR at LISA after three years of data taking as a function of the absolute value of the trilinear Higgs self-coupling between three SM-like Higgs bosons $H_1$ at NLO normalised to the corresponding SM value. The trilinear couplings are obtained from  \texttt{BSMPTv3}, with $\lambda^{\text{SM,eff,NLO}}_{HHH}= 174.80$ GeV. Assuming SM fermion couplings, the current limits on deviations of the trilinear Higgs self-coupling from its SM value are $-0.71 < \kappa_\lambda < 6.1$ at 95$\%$ C.L.~\cite{CMS:2026nuu}. The vertical axis shows the predicted GW signal-to-noise ratio evaluated using the calculated wall velocity whenever a solution is found (orange and red points), and otherwise fixing $v_w=0.95$ (blue points) to account for ultra-relativistic detonations. The plot exhibits a clear correlation between the strength of the GW signal and the size of the trilinear Higgs self-coupling, in agreement with the results of Refs.~\cite{Biekotter:2022kgf,Bittar:2025lcr}.

\subsection{Results for One-Step Phase Transitions - Inverted Hierarchy}

\begin{figure}[t]
\centering
\subfloat{\includegraphics[width = 5in]{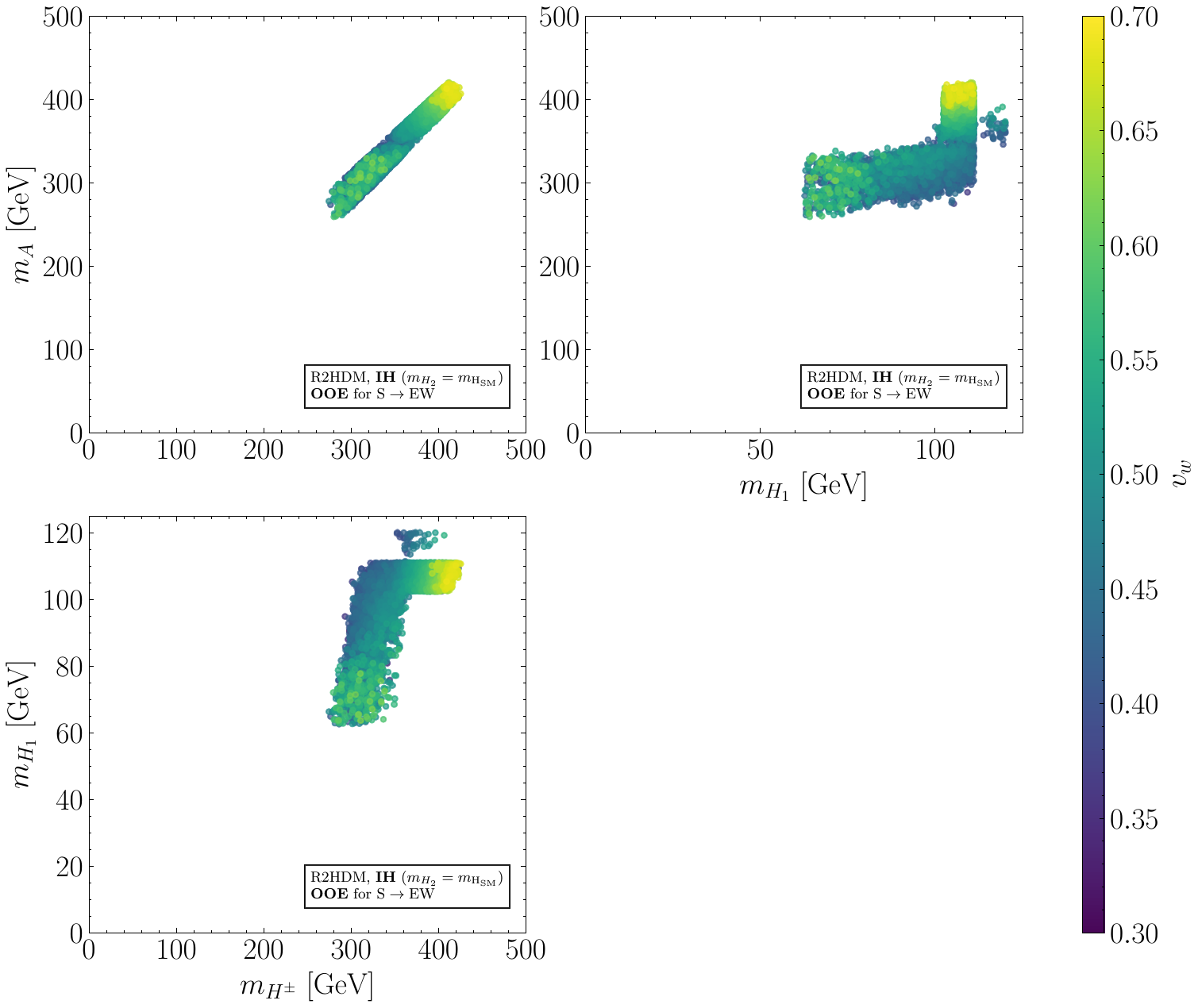}} \\
\caption{ Mass spectra of points with one-step phase transitions in the R2HDM with inverted hierarchy. Upper left: $m_A$ versus $m_{H^\pm}$; upper right: $m_A$ versus $m_{H_1}$; lower left: $m_{H_1}$ versus $m_{H^\pm}$. The color bar shows the results for the wall velocity including OOE effects. }
\label{fig:IH_S_OOE}
\end{figure}

We now consider the inverted hierarchy, where the heavier neutral scalar $H_2$ corresponds to the SM-like Higgs boson. 
Figure~\ref{fig:IH_S_OOE} shows the mass spectrum in this scenario with one-step phase transitions, starting from a symmetric phase at $T=1$~TeV and ending in the EW vacuum. Since the additional CP-even scalar is lighter than the SM-like Higgs boson, compatibility with the electroweak precision observables, through the oblique parameters $S,  T, U$~\cite{Grimus:2007if}, approximately aligns the charged Higgs mass $m_{H^\pm}$ with the pseudoscalar mass $m_A$. Furthermore, overall the mass spectrum is lighter than in the normal hierarchy. The colour bar indicates the wall velocity $v_w$ obtained when including the OOE friction terms. The largest wall velocities are found for $m_{H_1}$ masses between about 100 and 110~GeV and the pseudoscalar and charged Higgs masses approaching their maximum values of around 400~GeV. But also at the lower mass spectrum of all three masses we find larger wall velocities.

\begin{figure}[H]
\centering
\includegraphics[width=0.49\textwidth]{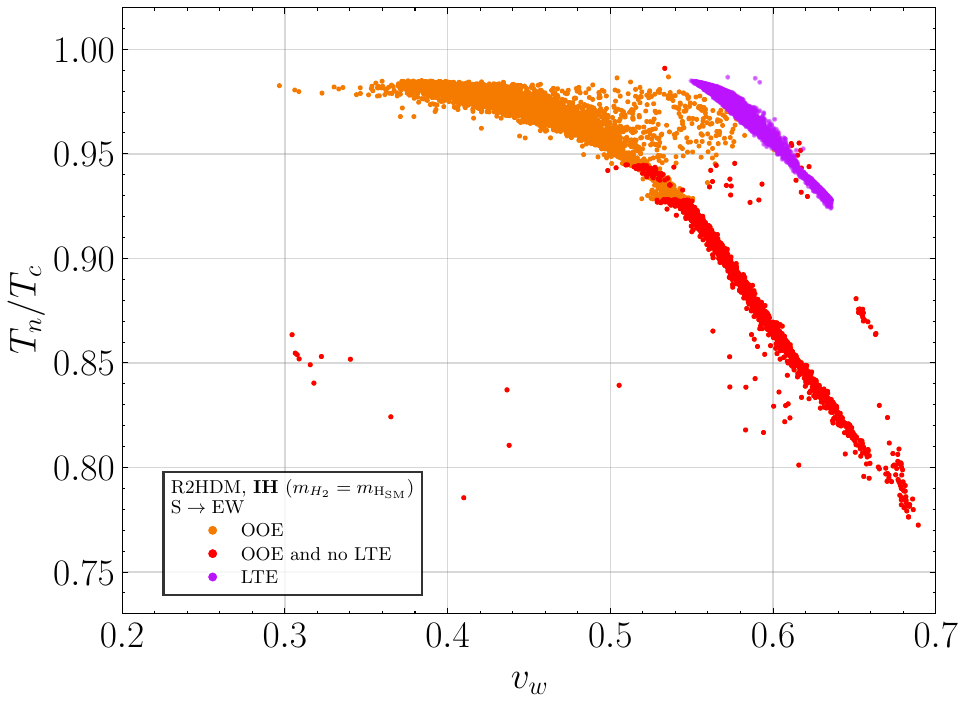} \,
\includegraphics[width=0.49\textwidth]{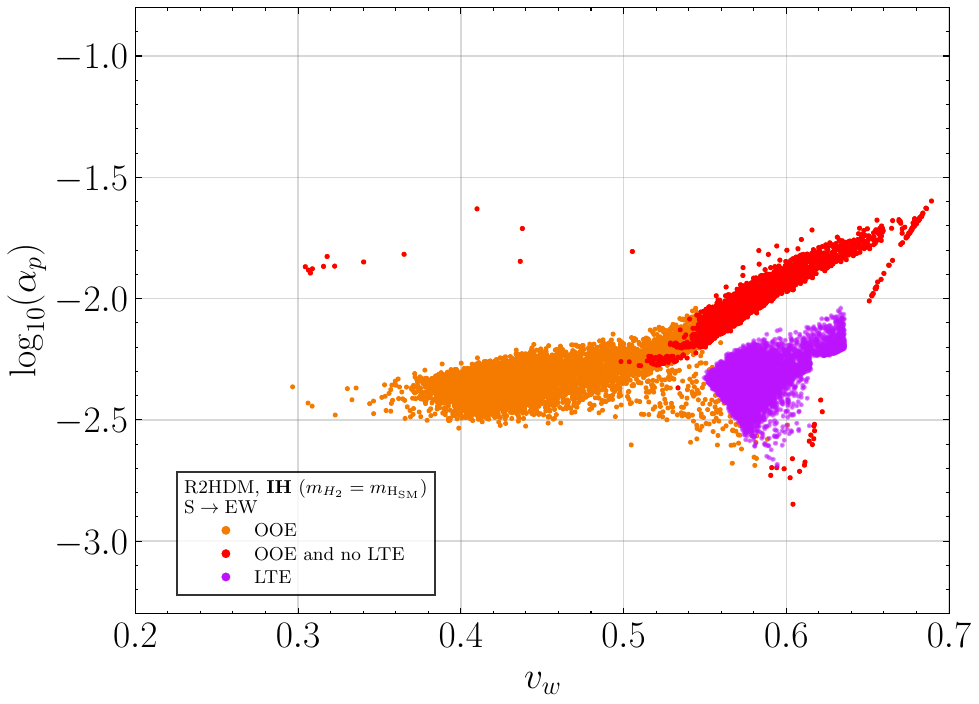}
\\
\caption{Thermodynamic parameters $T_n/T_c$ (left) and $\alpha_p$ (right) versus the wall velocity $v_w$. Purple points correspond to the LTE result, while orange (red) points correspond to the full calculation including out-of-equilibrium friction terms when an LTE solution is found (is not found). }
\label{fig:IH_S_vwall_OOE}
\end{figure}

In Fig.~\ref{fig:IH_S_vwall_OOE} we display the dependence of the wall velocity on the thermodynamic parameters. It the left panel, the supercooling ratio $T_n/T_c$ and in the right panel the latent heat $\alpha_p$ is plotted against the wall velocity. The color code is the same as in Fig.\ref{fig:S_vwall_OOE} (upper) for the normal hierarchy. The overall features are similar in both scenarios.  

\begin{figure}[H]
\centering
\includegraphics[width=0.6\textwidth]{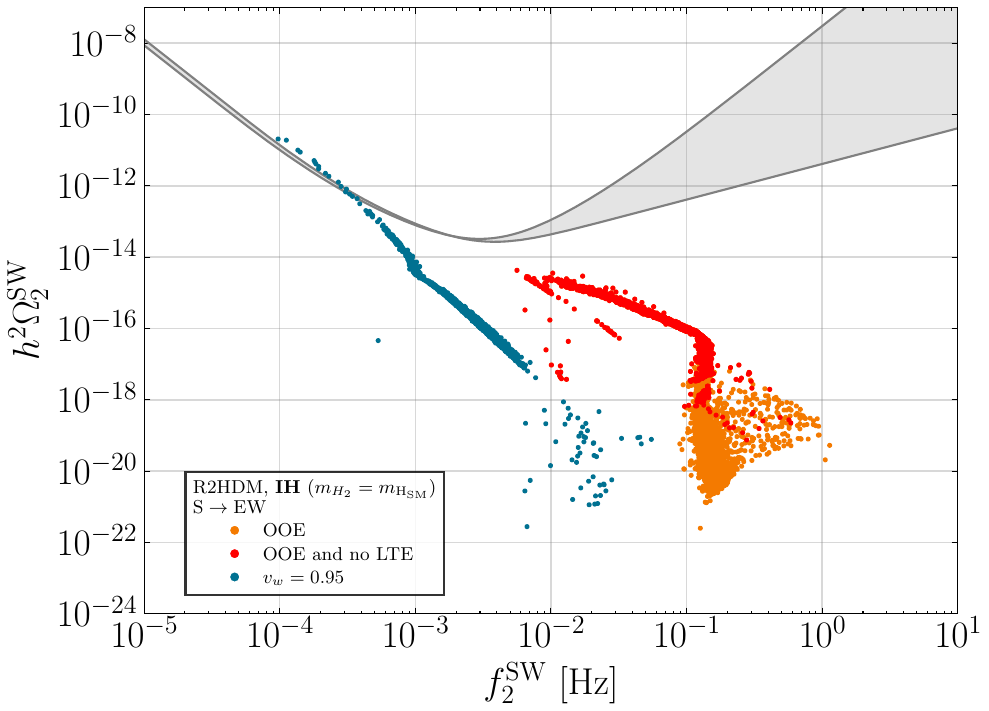}\\
\caption{Gravitational wave amplitude $h^2\Omega_2^\text{sw}$ for the sound-wave power spectrum versus the characteristic frequency $f_2^\text{sw}$.
The grey band denotes the sensitivity of the LISA experiment after 3 years of data taking: points above (below) the band have a SNR $>1$ ($< 1$), while points lying within the grey area can have a SNR $> 1$ or $< 1$ depending on their value of $f_1^{\text{sw}}$. The color code is the same as in Fig.~\ref{fig:S_SNR}. }
\label{fig:IH_SNR_OOE}
\end{figure}

For the inverted hierarchy scenario, we focused on stronger phase transitions that could generate potentially detectable GW signatures. In Fig.~\ref{fig:IH_SNR_OOE}, we show the GW amplitude $h^2 \Omega_2 ^\text{sw}$ for the sound-wave power spectrum as a function of the characteristic frequency $f_2^{\text{sw}}$. The color codes is the same as in Fig.~\ref{fig:S_SNR}. The GW signals are slightly below those for the normal hierarchy, which can, however, also be a scan artifact. Nevertheless, some points identified as ultra-relativistic detonations where no terminal velocity is reached (blue), lie within the detectable region. The points corresponding to non-relativistic walls for which no LTE approximate solution was found (red) lie below the LISA sensitivity band, but exhibit significantly higher GW amplitudes than those for which an LTE solution is possible (orange points).

\subsection{Results for Two-Step Phase Transitions  - Inverted Hierarchy}

The R2HDM also allows for  phenomenologically viable scenarios with multi-step phase transitions, each possibly leading to distinct cosmological signatures. In this section we investigate the interplay between the predicted gravitational wave signals from distinct steps. In particular, we focus on two-step PTs in the inverted hierarchy. Starting from the symmetric phase at high temperature, they transition through a first-order phase transition first into a neutral electroweak broken vacuum and then, in the second step, into a neutral electroweak broken phase that evolves into the zero-temperature EW vacuum of today with $v=246$~GeV.  
 
\begin{figure}[t]
\centering
\includegraphics[width=0.49\textwidth]{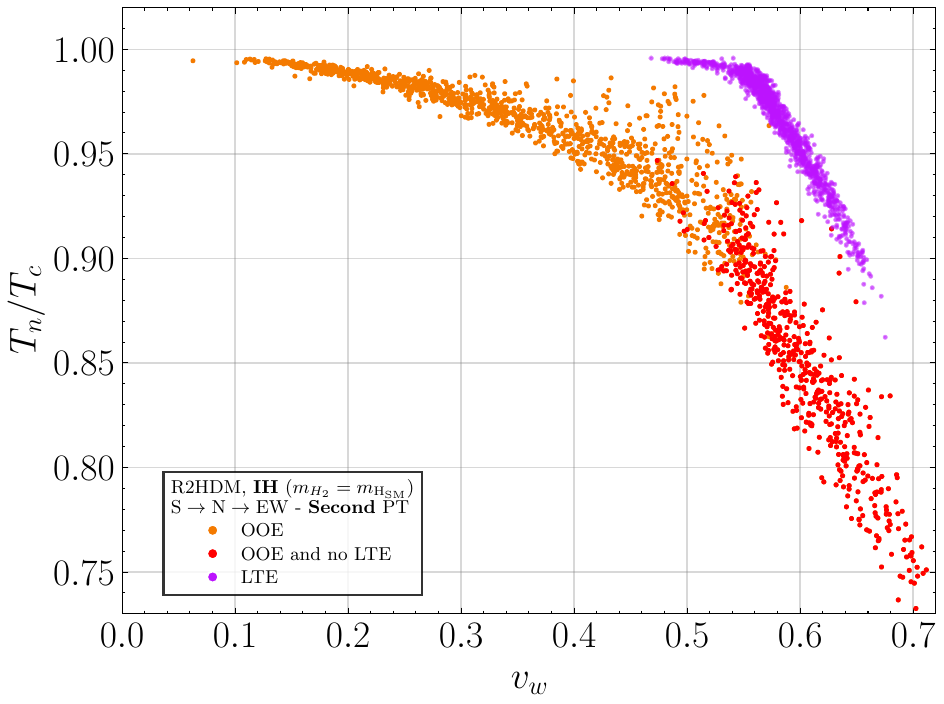} \,
\includegraphics[width=0.49\textwidth]{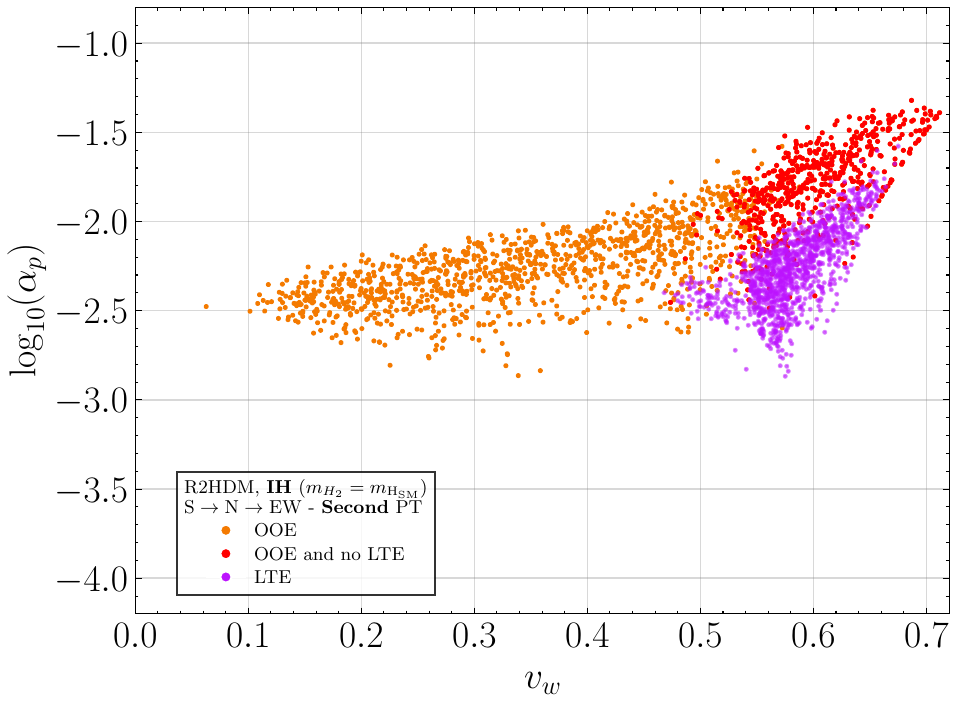}
 \\
\caption{
Thermodynamic parameters $T_n/T_c$ (left) and $\alpha_p$ (right) versus the wall velocity $v_w$ for the second PT in the inverted hierarchy. Purple points correspond to the LTE result, while orange (red) points correspond to the full calculation including out-of-equilibrium friction terms when an LTE solution is found (is not found). }
\label{fig:S_N_vwall_termo}
\end{figure}

For each of the two PTs, we independently perform a full calculation of the bubble-wall dynamics. Since the properties of the two PTs can differ substantially, a non-relativistic wall solution may be obtained for one transition but not for the other in the same parameter point. Figure~\ref{fig:S_N_vwall_termo} shows for the second PT, which is found to be the stronger of the two PTs (cf.~Ref.~\cite{Biermann:2026wzh}), the supercooling ratio $T_n/T_c$ (left) and the released laten heat $\alpha_p$ (right) as a function of the wall velocity. The results are consistent with those obtained for scenarios with a single phase transition, showing faster wall velocities at larger values of $\alpha_p$, corresponding to lower supercooling. The range of parameter space in which a solution is found within the LTE approximation (purple) is similar to that of the previously studied cases, while including the additional friction terms again largely extends this range, as shown in red.

\begin{figure}[H]
\centering
\includegraphics[width=0.49\textwidth]{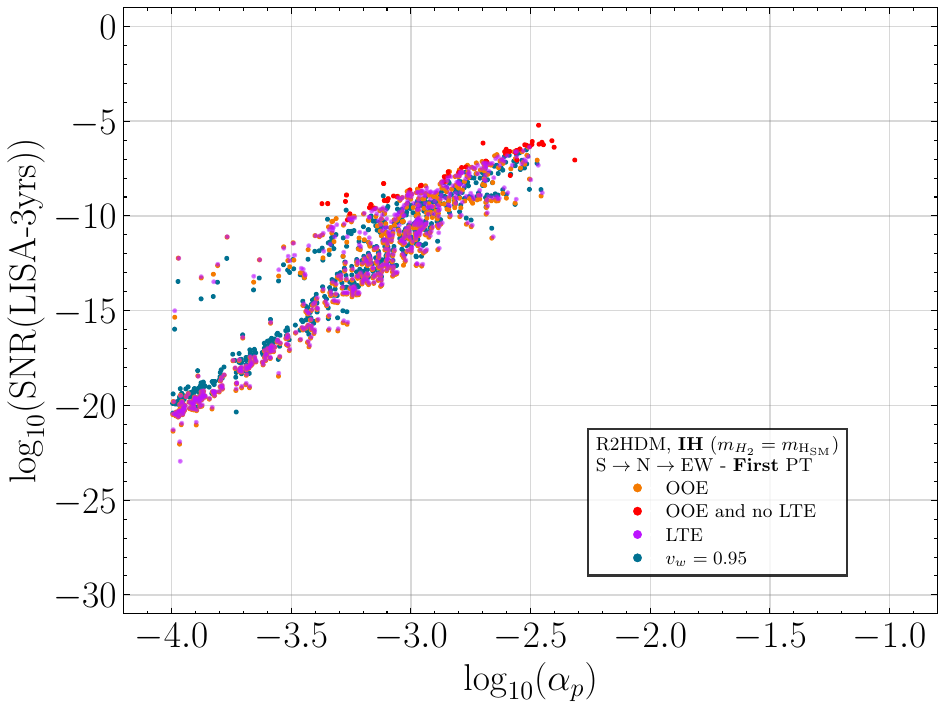}
\includegraphics[width=0.49\textwidth]{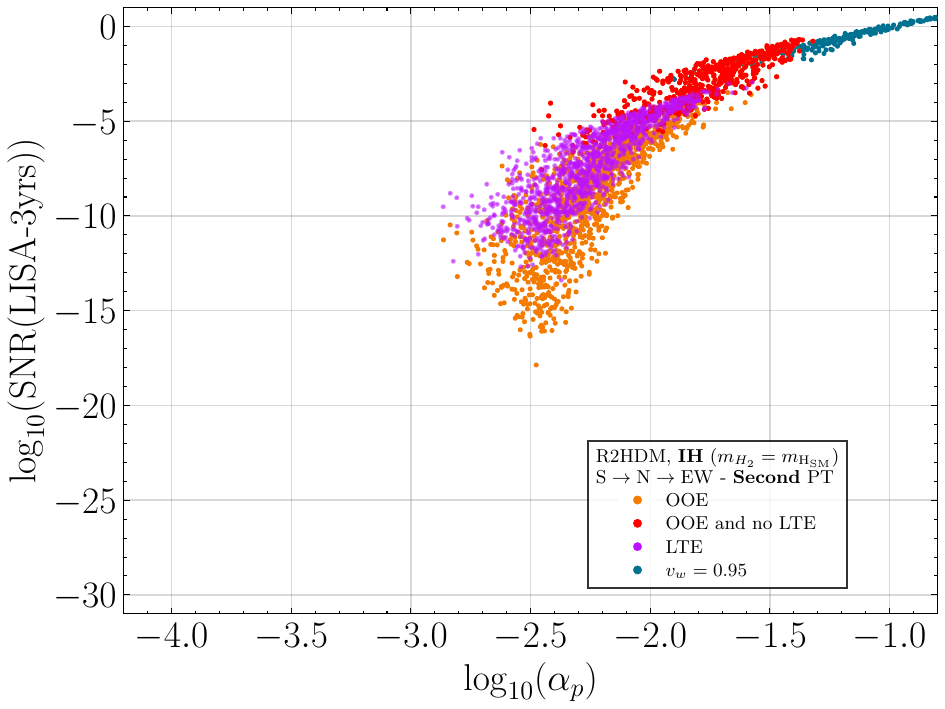}\\
\caption{Signal-to-noise ratio (SNR) for the LISA experiment after three years of data taking versus the latent heat $\alpha_p$, for the first PT (left) and the second PT (right). The color code is as in  Fig.~\ref{fig:S_alpha_SNR}.}
\label{fig:S_N_alpha_SNR}
\end{figure}

The results for the signal-to-noise ratio as a function of the released latent heat are shown for the first of the 2-step PTs in Fig.~\ref{fig:S_N_alpha_SNR} (left) and for the second PT in Fig.~\ref{fig:S_N_alpha_SNR} (right). As noted above the first PTs are overall weaker, resulting in smaller $\alpha_p$ and signal-to-noise ratios. Many of the points fall below our imposed cut of $\alpha_p>10^{-4}$. In these weak PTs, the wall velocities calculated with the different approximations according to the given color code, are distributed randomly across the shown region. In the right panel, with the stronger PTs of the second step, the points show the separation as observed before: to treat strong PTs with large wall velocities, we need to include the OOE effects in the calculation, hitting finally the region, where no terminal velocity is found any more in our approach and we set the wall velocity to $v_w=0.95$.
The solutions obtained using the LTE approximation lie approximately four orders of magnitude below the region identified as potentially detectable. For the solutions for which no LTE solution is found,  the signal-to-noise ratios lie about one order of magnitude below the detectable threshold. Ultra-relativistic detonations, calculated with a fixed $v_w=0.95$, predict a detectable signal. 

\begin{figure}[H]
\centering
\includegraphics[width=0.45\textwidth]{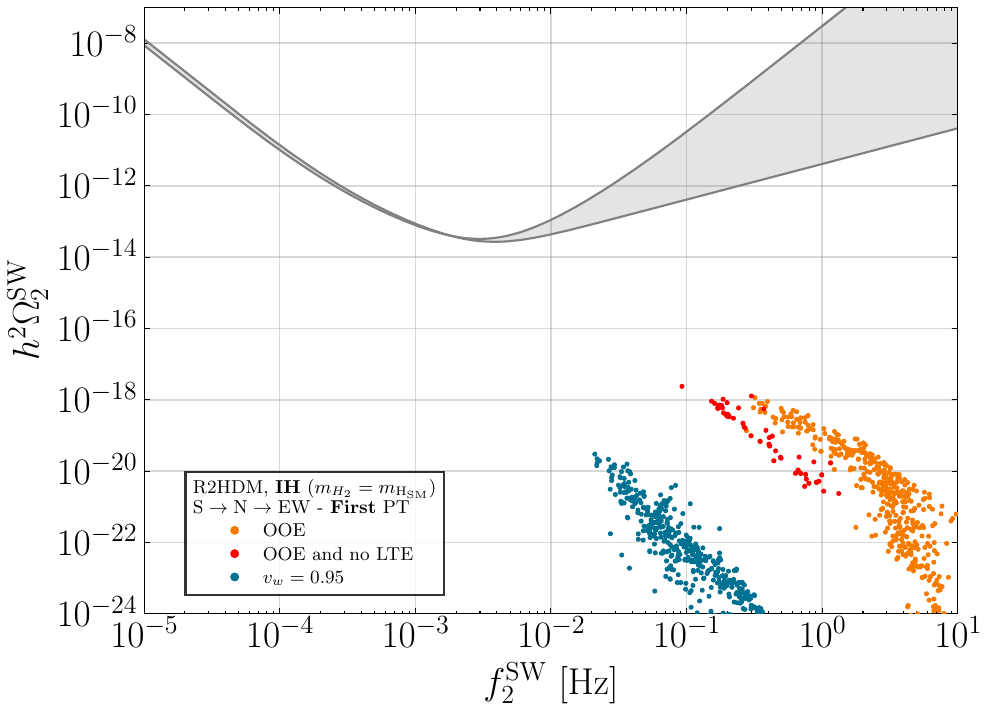} \,
\includegraphics[width=0.45\textwidth]{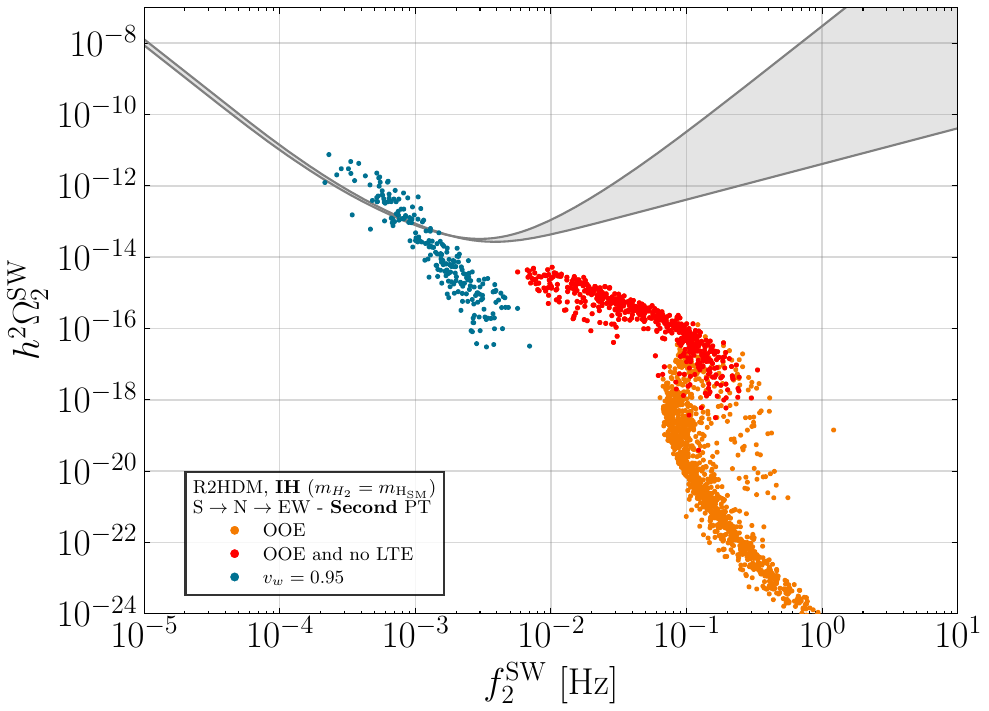}\\
\caption{Gravitational wave amplitude $h^2\Omega_2^\text{sw}$ for the sound-wave power spectrum versus the characteristic frequency $f_2^\text{sw}$.
The grey band denotes the sensitivity of the LISA experiment after 3 years of data taking: points above (below) the band have a SNR $>1$ ($< 1$), while points lying within the grey area can have a SNR $> 1$ or $< 1$ depending on their value of $f_1^{\text{sw}}$. The color code is the same as in Fig.~\ref{fig:S_SNR}. Left: First PT; right: second PT.}
\label{fig:S_N_SNR_first}
\end{figure}

We complement the discussion of the GW signal by showing the amplitude $h^2\Omega_2^\text{sw}$ versus the characteristic frequency $f_2^{\text{sw}}$, for the first transition in Fig.~\ref{fig:S_N_SNR_first} (left) and for the second one in Fig.~\ref{fig:S_N_SNR_first} (right). For the first PT for all applied approximations, the points lie far below the sensitivity region, as expected for these weak transitions. For the second PT, again no terminal wall velocity is found for points with detectable signals at LISA, and  $v_w=0.95$ is applied. 

\section{Conclusions\label{sec:conclusions}}

We presented a unified and broadly applicable framework for the description of the electroweak phase transition, combining first-principles calculations with physically motivated approximations at the different stages of the computation. This results from the integration of state-of-the-art numerical routines for the bubble wall dynamics developed in Refs.~\cite{DeCurtis:2022hlx,DeCurtis:2023hil,DeCurtis:2024hvh,Branchina:2025jou,Branchina:2025adj,Branchina:2026nql} into the public code \texttt{BSMPT}~\cite{Basler:2018cwe,Basler:2020nrq,Basler:2024aaf}, therefore providing the complete sequence from a particle physics model to the gravitational wave spectrum. Extending on previous works, the methodology is presented here for a phase transition involving a generic number of scalar fields. The numerical routines for the dynamics are described in detail, with particular emphasis on the implementation of the iterative approach for   the Boltzmann equation solution of Refs.~\cite{DeCurtis:2022hlx,DeCurtis:2023hil,DeCurtis:2024hvh,Branchina:2025jou,Branchina:2025adj,Branchina:2026nql}, which allows to evaluate out-of-equilibrium contributions to the bubble wall friction. 

Starting from an ansatz for the plasma-wall system, which is given (when the corresponding solution is available) by the commonly adopted local thermal equilibrium approximation, the density perturbations of particle species are found through successive approximations. Compared to previous works, in this paper we greatly improve the numerical strategy, especially for scenarios where the local equilibrium approximation fails to produce the friction necessary to prevent the wall from accelerating indefinitely. This was a crucial advancement, both to access strong transitions, that necessarily require the full Boltzmann approach, and more importantly to allow for a model-independent extension of the iterative strategy.

We illustrate the complete toolchain through the application to two representative scalar extensions of the Standard Model, namely the real $\mathbb{Z}_2$-symmetric singlet and doublet extensions. In the former we do not consider any constraints, and use it   as a template to test and improve on previous results \cite{Branchina:2025adj, Branchina:2025jou,Branchina:2026nql}. For the latter, we impose all existing theoretical and experimental constraints. For both models, we study the available parameter space for first-order phase transitions, determining the stationary wall configuration and gravitational wave spectrum therein. For those cases where a local thermal equilibrium solution is found, we perform a quantitative comparison of the obtained wall velocity $v_w$, showing that the deviation from the complete result can be as large as $\sim 50\%$ for the singlet model, and $\sim 70\%$ for the doublet extension. Our results can be used as a template for the correction to the wall velocity arising from out-of-equilibrium effects. Additionally, our analysis finds that stronger first-order phase transitions do not admit a local equilibrium solution, highlighting the limitations of the approximation and the importance of accounting for the full non-equilibrium dynamics. This feature is especially evident in the 
$\mathbb{Z}_2$-symmetric singlet extension, where the two-dimensional parameter space that we studied is easily visualised, and shows a large region where only the inclusion of particle perturbations allows for a solution.

We discussed the dependence of the wall velocity on the relevant thermodynamic parameters of the transition. We find substantial agreement between the models, showing a direct correlation with both the wall velocity and the gravitational wave signal. Additionally, our analysis finds that the LTE approximation can only provide a stationary solution for $T_n/T_c\gtrsim 0.85$ (singlet) and $T_n/T_c\gtrsim 0.90$ (doublet), while the inclusion of non-equilibrium effects allows to probe transitions with larger supercooling, down to $T_n/T_c\sim 0.75$ for both models. The corresponding projection in terms of the latent heat clearly shows that the inclusion of particle density perturbations allows the description of stronger transitions, corresponding to larger values of $\alpha_p$. 

The complete analysis of the real two-Higgs doublet model from phase tracing to the wall dynamics and the corresponding GW signal was performed systematically for the first time, taking into account all existing 
theoretical and experimental constraints. The results describe phenomenologically viable scenarios in the model predicting first-order phase transitions that involve CP-even electroweak vacua ($\omega_{1,2}\neq 0$) in both the normal and inverted hierarchy cases. We find a clear correlation between the strength of the GW signal and the size of the trilinear Higgs self-coupling.

The prediction for the gravitational wave signature is given consistently with the calculated wall velocity. Notably, for both the models considered, our analysis does not find non-relativistic solutions with a signal-to-noise ratio larger than the one at the LISA interferometer after three years of data taking. However, we find that scenarios with only an out-of-equilibrium solution are on the verge of detectability by this metric, whereas cases where an approximate estimate within the local thermal equilibrium approximation can be obtained are further away from detectability, with at least three orders of magnitude suppression with respect to the maximal SNR that can be obtained. This highlights again the importance of accounting for out-of-equilibrium
contributions when identifying potentially observable signals.  If GW signals from stationary and non-relativistic walls are to be detected, dealing
with the Boltzmann equation appears to be unavoidable.

For even stronger transitions where no solution is found within the Boltzmann approach, we expect the transition to be an ultra-relativistic detonation, and set the wall velocity to the value of $v_w=0.95$. Without a strong dependence on this choice, in this regime we find points leading to an observable gravitational wave spectrum for both models. 

Interpreting a potential GW signal in terms of the underlying particle physics will require combining cosmological observations with information from current and future collider experiments. In particular, establishing a connection between potential deviations in the Higgs sector and a cosmological GW signal requires a quantitative understanding of all stages of the phase transition. The self-consistent treatment applied here is an essential ingredient in this endeavour, contributing to the reliability of GW predictions and ultimately to their interpretation in terms of the underlying particle physics.

\section*{Acknowledgements}
 The research of R.B., C.B. and M.M. is supported by the Deutsche Forschungsgemeinschaft (DFG,
German Research Foundation) under grant 396021762 - TRR 257. R.B., C.B. and M.M. would like to thank the Galileo Galilei Institute for Theoretical Physics, INFN National Center for Advanced Studies, Largo E. Fermi, 2, 50125 Firenze, Italy, for the hospitality and the SIMONS Foundation for the support during the completion of this work. The work of S.D.C. and L.D.R has been supported by the research grant number 20227S3M3B “Bubble Dynamics in Cosmological Phase Transitions” under the program PRIN 2022 of the Italian Ministero dell’Universit\`{a} e Ricerca (MUR). R.S. acknowledges financial support from the Portuguese Foundation for Science and Technology (FCT)  under contracts UID/PRR2/00618/2025  (https://doi.org/10.54499/UID/PRR2/00618/2025), UID/PRR/00618/2025, (https://doi.org/10.54499/UID/PRR/00618/2025), and UID/00618/ 2025         (https://doi.org/10.54499/UID/00618/2025).

\appendix

\section{Gravitational Wave Signature and its Dependence on $v_w$}
\label{sec: GW appendix}

In this Appendix we study the dependence of the SNR and of the various quantities that contribute to its determination, on the wall velocity $v_w$. We first introduce in Sec.~\ref{sec: appendix analysis} the necessary notation and then move on to the actual analysis. As discussed in the main text, the wall velocity is highly correlated with the thermodynamic parameters of the phase transition, in particular with its strength. By disentangling the explicit dependences of the GW spectrum  on $v_w$ and on the thermodynamics of the transition, the results of this Appendix allow to better appreciate the impact of the precise determination of the wall velocity on the SNRs of PTs for given $T_n$, $\alpha_n$ and $(\beta/H)_n$, representing the initial conditions for the post-nucleation wall dynamics.

\subsection{Source Modelling and Template Expressions}
\label{sec: appendix modelling}

Strong first order PTs generate anisotropic perturbations in the plasma, which provide an ideal source for a stochastic background of GWs. 
The specifics of the spectrum depend on several key features of the transition. Three main mechanisms have been found to be  responsible for the generation of the GWs, which are collisions between expanding bubble walls, sound waves arising from bulk fluid motion, and magnetohydrodynamic turbulence, which develop at later times after fluid motion decay into turbulences.

The GW templates for these three sources, motivated by analytical considerations and calibrated against numerical simulations, have been recently updated in  Ref.~\cite{Caprini:2024hue}. 
The power spectrum $h^2\Omega(f)$ for GWs generated by bubble collisions can be fitted by a single broken power
law, while the background from sound waves and turbulent motion can be modelled by a double broken power law.   
For further details and their implementation in \texttt{BSMPTv3}, cf.~Refs.~\cite{Caprini:2024hue} and \cite{Basler:2024aaf}, respectively. In this Appendix, our goal is to clarify the dependence of the SNR on the wall velocity, especially for sound waves, which  will help to better understand the results presented in the text.  

The single broken power law for bubble collisions is given by 
\begin{equation}
\label{eq: GW template collisions}
h^2\Omega_{\rm SB}(f)=\Omega_b\left(\frac{f}{f_b}\right)^{n_1}\left[\frac12 +\frac12 \left(\frac{f}{f_b}\right)^{a_1}\right]^{\frac{n_2-n_1}{a_1}}.
\end{equation}
The coefficients $n_1,\,n_2$ and $a_1$ are determined from fits to numerical simulations. For ultra-relativistic bubble walls in scenarios with strong supercooling, which is the regime where collisions are expected to give relevant contributions to the spectral shape, the three parameters were fixed to the values $n_1\simeq-n_2\simeq 2.4$ and $a_1\simeq 1.2$ in Ref.~\cite{Lewicki:2022pdb}. The $\Omega_b$ and $f_b$ are cosmological parameters related to the peak amplitude and frequency, which have been shown to be mainly determined by the transition temperature $T_*$, the inverse duration $(\beta/H)_*$, and the latent heat $\alpha_*$, both determined at $T_*$, through the factor 
\begin{eqnarray}
K_{\rm coll}(\alpha_*)=\kappa_{\rm coll}\,\alpha_*/(1+\alpha_*)
\label{eq:kcoll}
\end{eqnarray}
that measures the energy available for the GW source from the relative amount of  energy $\kappa_{\rm coll}$ stored in the wall. 
The transition temperature corresponds to the value of the temperature at which the source was active. In our analysis, we fixed $T_*$ to the percolation temperature $T_p$, at which connected networks of bubbles can form. All the other quantities are evaluated at the chosen temperature, as indicated by the subscript. The percolation temperature is determined from the wall velocity by solving
\begin{eqnarray}
I (T_p) &=& 0.34 \quad \mbox{with} \\
I(T)&=& \frac{4\pi v_w^3}{3} \int_T^{T_c} \frac{\Gamma(T') \,dT'}{T^{'4} H(T')} \left( \int_T^{T'} \frac{d\tilde T}{H(\tilde T)} \right)^3 \,
\end{eqnarray}
where $\Gamma(T)$ denotes the Hubble rate and $H(T)$ the Hubble constant at the temperature $T$, respectively. This entails
a first induced dependence of the GW signal on the post-nucleation dynamics. 
 
The efficiency factor $\kappa_{\rm coll}$ in Eq.~(\ref{eq:kcoll}) is defined as the fraction of the vacuum energy stored in the bubble walls \cite{Lewicki:2022pdb,Ellis:2020nnr}. 
Its value is mainly fixed by the strength $\alpha_*$ and the wall velocity $v_w$ (see Ref.~\cite{Basler:2024aaf} and the references therein for details). 
The efficiency of the various processes for gravitational wave production and the relevance of one over the other is determined by the redistribution of the energy released during the transition. For bubble collisions to become more efficient, the release of energy to the plasma must be minimised, so that it is mainly kept in the scalar field gradients. Intuitively, this allows to understand why this source becomes relevant for strong phase transitions and ultra-relativistic bubbles, where the friction generated by the interaction with the plasma is insufficient to stop the wall before it enters the regime where $v_w$ approaches 1.

The double broken power-law describing the spectral shape of gravitational waves induced by plasma motion, through sound waves as well as turbulence, is given by 
\begin{align}
\label{eq: double power law GW}
h^2\Omega_{\rm DB}(f) &= \Omega_{\rm int}\times S_{\rm int}(f) = \Omega_2\times S_2(f) \\
S_{\rm int} (f)&= N\left(\frac{f}{f_1}\right)^{n_1}\left[1+\left(\frac{f}{f_1}\right)^{a_1}\right]^{\frac{n_2-n_1}{a_1}}\left[1+\left(\frac{f}{f_2}\right)^{a_2}\right]^{\frac{n_3-n_2}{a_2}}\,, \nonumber
\end{align}
where the normalisation constant $N$ is fixed by\footnote{The separation of the terms in \eqref{eq: double power law GW} is such that $\Omega_{\rm int}$ is the logarithmically integrated friction and $S_{\rm int}(f)$ is the shape function providing the resolution over frequencies.}
\begin{equation}
\int_{-\infty}^{+\infty} d(\ln f) \,S(f) = 1\,,     
\end{equation} 
the $\{a_1,a_2,n_1,n_2,n_3\}$ is a set of source-modelling parameters determined from fits to numerical simulations, and $f_1,f_2$ and $\Omega_{\rm int}$ (or equivalently $\Omega_2$) are cosmological parameters depending on both static and dynamical properties of the transition. In practice, it is simpler to switch to the parametrisation in terms of $\Omega_2$, the amplitude at the second frequency break $f_2$, and $S_2(f) = S(f)/S(f_2)$, which is automatically normalised to $S_2(f_2)=1$, and no further prior needs to be imposed on the shape function. 
The two frequency breaks $f_{1/2}$ determine three distinct frequency regimes where the spectrum follows different behaviours, namely $\Omega_{\rm DB} \sim f^{n_1}$ for $f<f_1$, $\Omega_{\rm DB} \sim f^{n_2}$ for $f_1<f<f_2$, and $\Omega_{\rm DB}\sim f^{n_3}$ for $f>f_2$, with $a_{1/2}$ controlling the width of the transition interval from one such regime to the other. 

For sound waves, Ref.~\cite{Jinno:2022mie} fixed the source-modelling constants to $n_1 = -n_3 =3$, $n_2=1$ and $a_1=a_2/2 = 2$. The cosmological parameters have a highly non-trivial dependence on the wall dynamics that we briefly review below, for the purpose of our discussion. To a good approximation, the frequency breaks were found to satisfy the relations 
\begin{equation}
    f_{1,\rm sw} \simeq 0.2 H_{*,0}\left(H_* R_*\right)^{-1} \,, \qquad f_{2,\rm sw} \simeq 0.5 H_{*,0}\Delta_w^{-1}\left(H_* R_*\right)^{-1} \,,
\end{equation}
where $H_{*,0}$ is the Hubble rate at the time of GW production, $H_*=H(T=T_*)$, redshifted to today, $H_{*,0}=(a_*/a_0) H_*$ with $a$ the co-moving factor, $R_*$ is the mean bubble separation at the time of production, and 
\begin{equation}
\Delta_w \equiv \frac{\xi_{\rm shell}}{\max(c_s^-,v_w)}\,.
\end{equation}
In the definition of $\Delta_w$, $\xi_{\rm shell}$ is the width of the sound shell in terms of the self-similar dimensionless coordinate $\xi$, which corresponds to the region where the fluid is disturbed and has non-vanishing velocity $v_p(\xi)$ in the plasma reference frame. The extent of the shell, $\xi_{\rm shell}= \xi_{\rm front} - \xi_{\rm rear}$, depends on the combustion regime. As described in Sec.~\ref{sec: general overview}, the front end is located at the wall velocity $\xi_w$ for detonations and at the shock front $\xi_{\rm sh}$ for both deflagrations and hybrids, while the rear end is either at the speed of sound $c_s^-$, for detonations and hybrids, or at the wall velocity $\xi_w$ for deflagrations. In equations, 
\begin{equation}
\xi_{\rm front}=\begin{cases}
v_w \quad \,{\rm for} \,\, v_w\ge v_{_J}\\
\xi_{sh}\quad {\rm for} \,\, v_w\le v_{_J}
\end{cases}
\qquad\qquad  \xi_{\rm rear}=\begin{cases}
c_s^-\quad {\rm for}\,\, v_w\ge c_s^-\\
v_w\quad {\rm for}\,\, v_w< c_s^-\, .
\end{cases}
\end{equation}

It is customary to estimate the mean bubble separation $R_*$ from the inverse duration of the transition through the relation \cite{Caprini:2019egz,Caprini:2024hue} 
\begin{equation}
\label{eq: R and beta}
H_*R_* \sim (8\pi)^{1/3} \frac{\max(v_w,c_s)}{(\beta/H)_*}\,.
\end{equation}
\texttt{BSMPT} does not use this approximate formula, but rather keeps $(\beta/H)_*$ and $R_*$ separated, evaluating each one of them from their own definition in terms of the wall velocity $v_w$, the transition temperature $T_*$, and the decay rate 
\begin{equation}
\Gamma(T)=A(T)e^{-S_3(T)/T}\,,
\end{equation}
where $S_3(T)$ is the $\mathcal O(3)$-symmetric finite temperature bounce action and $A(T)\simeq T^4\left(S_3/2\pi T\right)^{3/2}$ the fluctuation pre-factor~\cite{Linde:1981zj}.
The inverse time duration $\beta_*/H_*$ is determined from $\Gamma(t)\simeq\Gamma(t_*)e^{\beta_*(t-t_*)}$ as\footnote{Time and temperature are related through entropy conservation as $dT = -HT dt$.}
\begin{equation}
\frac{\beta_*}{H_*}=\left[T \frac{d}{dT}\frac{S_3(T)}{T}\right]_{T=T_*}\,.
\end{equation}
On the other hand, the mean bubble separation is expressed as 
\begin{equation}
\label{eq: bubble separation}
R_*= \left(n_b(t_*)\right)^{-1/3} = \left(\int_{t_c}^{t_*}
dt'\,\left(\frac{a(t')}{a(t_*)}\right)^3\Gamma(t') P_{\rm false}(t')\right)^{-1/3}\,,
\end{equation}
where $n_b(t)$ is the bubble number density at $t=t_*$, $P_{\rm false}(t) = e^{-I(t)}$ is the probability of finding a point in the false vacuum, and 
\begin{equation}
\label{eq: I(T)}
I(t)=\frac{4\pi}{3}\int_{t_c}^t dt'\, \Gamma(t') R^3_{\rm bubble}(t,t')
\end{equation}
accounts for the converted-volume per attempted nucleation event, with $R_{\rm bubble}(t,t')$ the time-dependent bubble radius, 
\begin{equation}
R_{\rm bubble}(t,t') = \int_{t'}^t dt''\frac{a(t')}{a(t'')}v_{\rm bubble}(t'') \,.
\end{equation}
For a constant bubble velocity $v_{\rm bubble}(t)=v_w$ and a sufficiently fast transition $\beta_*/H_*\gg 1$, scale-factor ratios such as $a(t')/a(t'')$ can be approximated to unity. Using the expression for $\Gamma(t)$ given above, we then get 
\begin{equation}
I(t)\simeq \frac{8\pi v_w^3}{\beta_*^4}\Gamma(t)\, 
\end{equation}
and
\begin{equation}
\label{eq: R approximate}
R_*=\left(n_b(t_*)\right)^{-1/3} \simeq \frac{(8\pi)^{1/3}}{(1-e^{-I_*})^{1/3}}\frac{v_w}{\beta_*}\,.
\end{equation}
In the commonly used approximate formula \eqref{eq: R and beta}, the factor $v_w$ is replaced by $\max(c_s,v_w)$, while the term  $1-e^{-I_*}=1-P_{\rm false}(t_*)$, corresponding to the probability $P_{\rm true}(t_*)$ of finding a point still in the true vacuum, is neglected. This is typically done to account for the reheating of the plasma in front of the wall in the deflagration regime, which suppresses further bubble formation \cite{Caprini:2019egz}.  This effect has been shown to effectively increase the mean bubble separation \cite{Ajmi:2022nmq}, potentially enhancing the gravitational-wave signal. However, the appropriate framework for a first-principle inclusion of reheating and suppressed nucleation in the whole calculation has not yet been established, to the best of our knowledge. We therefore adopted the approach of neglecting this reheating feedback in our work, thus retaining the original expressions \eqref{eq: bubble separation} for homogeneous nucleation and percolation. For the weaker transitions, where this effect is particularly relevant, this is expected to provide a conservative estimate of the GW detectability, since an increase in $H_*R_*$ would both enhance the signal amplitude and shift the characteristic frequencies towards the region of higher LISA sensitivity. 

The integrated amplitude for sound waves is determined from the relation~\cite{Caprini:2024hue}
\begin{equation}
\label{eq: Omega2}
\Omega_{\rm int,sw} \simeq F_0 A_{\rm sw} K^2_{\rm sw} \Psi (H_*R_*) 
\end{equation}
where $A_{\rm sw}=0.11$, $K_{\rm sw}$ measures the energy fraction available for bulk fluid motion, $F_0$ accounts for the red-shift of the energy density 
\begin{equation}
F_0=\left(\frac{a_*}{a_0}\right)^4\left(\frac{H_*}{H_0}\right)^2
\end{equation}
and 
\begin{equation}
\Psi =1-\frac{1}{\sqrt{1+2H_* \tau_{\rm sw}} }
\end{equation}
is a suppression factor arising from the finite lifetime $\tau_{\rm sw}$ of sound waves, which is given by the minimum between the Hubble time $H_*^{-1}$ and the decay time into turbulence $\tau_{\rm sh}$,
\begin{eqnarray}
H_*\tau_{\rm sw} = \min\left[1, H_*\tau_{\rm sh} \right] = \min \left[ 1,\frac{2H_* R_*}{\sqrt{3K_{\rm sw}}}\right] \;.
\end{eqnarray}  
The kinetic energy fraction is estimated from the templates as
\begin{equation}
    K_{\rm sw}\simeq 0.6 \,\kappa_{\rm sw}\,\frac{\alpha_*}{1+\alpha_*}\,,
\end{equation}
with $\kappa_{\rm sw}$ the kinetic energy fraction for a single, isolated bubble, the numerical factor $0.6$ accounting for corrections with respect to this approximate scenario. Following the implementation in  \texttt{BSMPTv3} \cite{Basler:2024aaf}, the efficiency factor $\kappa_{\rm sw}$ is computed as~\cite{Giese:2020rtr,Giese:2020znk}
\begin{equation}
    \kappa_{\rm sw} = \frac{\alpha_{*,\rm eff}}{\alpha_*}\kappa_{\rm sw}^0\,,\qquad\qquad \alpha_{*,\rm eff}= \alpha_* (1-\kappa_{\rm coll})\,, 
\end{equation}
and
\begin{equation}
\kappa_{\rm sw}^{0}=\frac43 \frac{\rho_f}{\alpha_+w_+}\,,\qquad \qquad\rho_f=\frac{3}{v_w^3}\int d\xi\, \xi^2 v_p^2\gamma^2w\,,
\end{equation}
with the rescaling $\alpha_{*,\rm eff}/\alpha_{*}$ included to account for the fraction of energy that goes into collisions. 

Gravitational waves produced by magnetohydrodynamic turbulences follow the same functional form \eqref{eq: double power law GW}. Since their contributions are found to be largely subdominant for our parameter points, we do not give further details here. For further details, we refer to Ref.~\cite{Caprini:2024hue} and references therein, and to \cite{Basler:2024aaf} for details of the implementation in \texttt{BSMPTv3}. 

\subsection{Wall Velocity Dependence for Sound Waves}
\label{sec: appendix analysis}

With sound waves providing the dominant contributions to the GWs for our parameter points, we discuss in the following their  dependence on the wall velocity. As seen in the previous sections, this dependence is highly non-trivial.

\begin{figure}[t]
\centering
\includegraphics[width=\textwidth]{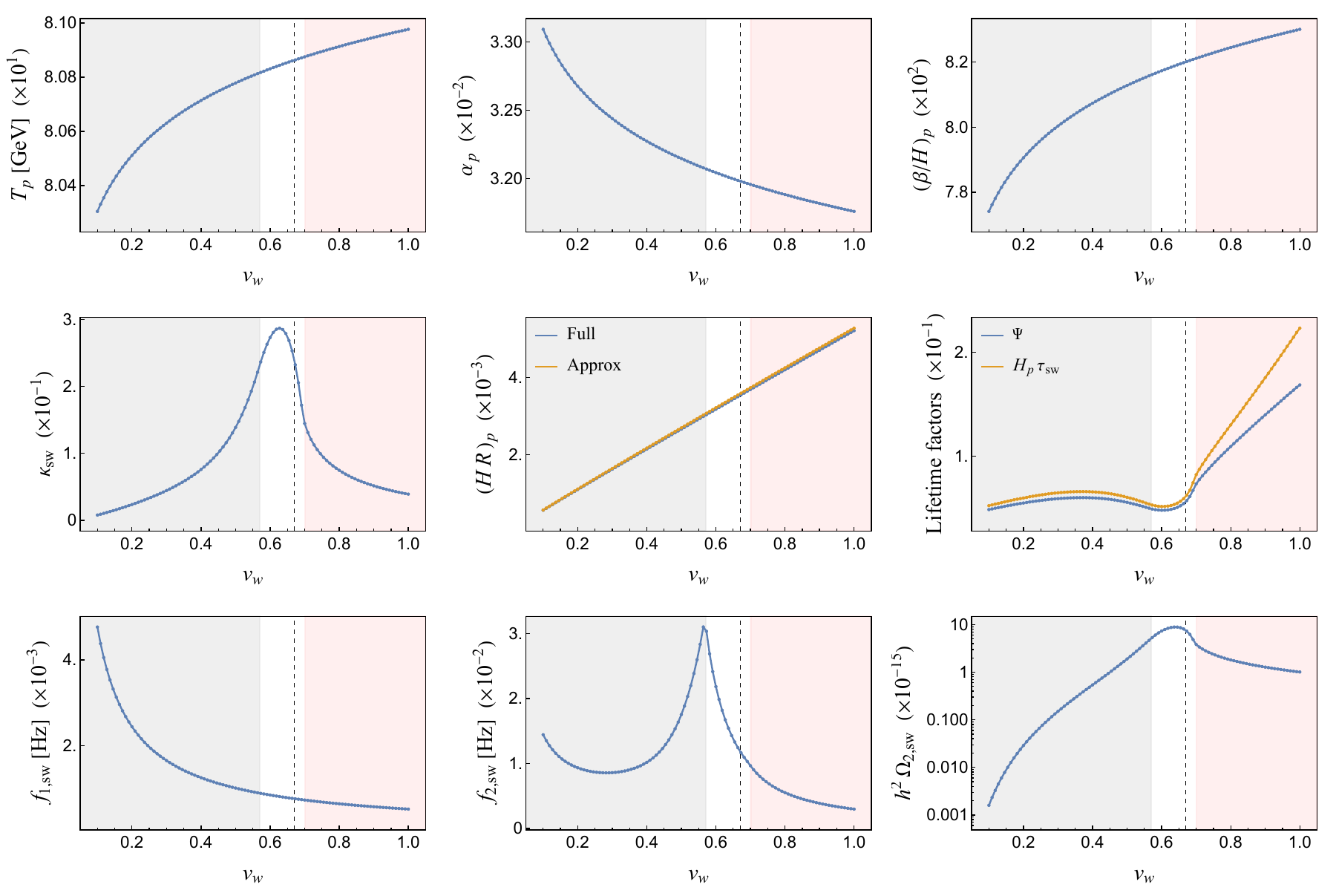}\\
\caption{Evolution of the various parameters entering the sound wave template \eqref{eq: double power law GW}  for the benchmark point \texttt{BP1} defined in Eq.~(\ref{eq:bench}). The gray area indicates the deflagration regime ($v_w\le c_s^-$), the red area the detonation regime ($v_w\ge v_{_J}$), while the white area in between corresponds to hybrid walls. The dashed black line indicates the value of the calculated wall velocity. The various computed points are connected by a line to guide the eye.}
\label{fig: varying vw}
\end{figure}

To understand the dependence on the wall velocity of the various terms entering the expression of the spectral density, and eventually of the SNR, in Fig.~\ref{fig: varying vw} we isolate these terms and show, one at a time, their evolution with $v_w$. We perform the analysis in the framework of the SSM and choose the benchmark point \texttt{BP1} given by the input parameters   
\begin{eqnarray}
\texttt{BP1:} \;
m_s=104\, \mbox{GeV}, \; \lambda_{hs}=0.93 \quad \mbox{and} \quad \lambda_s=1 \;.
\label{eq:bench}
\end{eqnarray}
This point lies in the region with a non-relativistic steady wall velocity in the hydrodynamic hybrid regime, with $v_w\simeq 0.67$, $v_{_J}\simeq 0.70$ and $c_s^-\simeq 0.57$. By isolating the various contributions, we can describe and understand their behaviour on physical grounds. The $v_w$ dependence of the SNR will then naturally emerge from the combination of the various pieces. 

Starting from the first row of Fig.~\ref{fig: varying vw}, the increase of the percolation temperature $T_p$ with $v_w$ is trivially understood from its definition (see Eq.~\eqref{eq: I(T)}). The larger the wall velocity, the faster percolation is reached, so that the cooling window between nucleation and percolation shrinks. The less the evolution time is between nucleation and percolation, the smaller is the difference in the potential, as well as its $T$-derivative, inside and outside the bubble. Therefore the strength $\alpha_p$ slightly decreases with $v_w$, cf.~Fig.~\ref{fig: varying vw} (upper center). A similar reasoning can be applied to explain the small increase in the inverse duration $\beta_p/H_p$ as shown in Fig.~\ref{fig: varying vw} (upper right).

The behaviour of the single-bubble efficiency factor $\kappa_{\rm sw}$\, shown in Fig.~\ref{fig: varying vw} (middle left), is less straightforward.
The peak in the figure results from an increased average fluid motion, with the latter maximised when the wall velocity is approximately at the middle point of the hybrid region $c_s^-\le v_w< v_{_J}$. 
This agrees with standard results, see e.g.~\cite{Espinosa:2010hh, Ellis:2020awk,Giese:2020znk}, where it is also shown that for parametrically larger values of $\alpha_*$ ($\equiv \alpha_p$ here), $\kappa_{\rm sw}(v_w)$ becomes flatter.
The combination of the $\kappa_{\rm sw}$ and $\alpha_p$ evolutions determines the behaviour of the efficiency factor of many bubbles parametrized by $K_{\rm sw}$. Given the minor dependence of $\alpha_p$ on $v_w$, the $v_w$-profile of $K_{\rm sw}$ closely follows that of $\kappa_{\rm sw}$. 

The behaviour of $(HR)_p$ is displayed in Fig.~\ref{fig: varying vw} (middle center), which is seen to increase with $v_w$.  We  note that the growth is approximately linear within the whole sampled range of $v_w\in(0.1,1)$.  This is expected from Eq.~\eqref{eq: R approximate} and the mild dependence of $(\beta/H)_p$ on $v_w$. The approximate expression \eqref{eq: R approximate} is also included in the figure, to show the agreement with the full result obtained using Eq.~\eqref{eq: bubble separation}. 
The suppression factor $\Psi$ arising from the finite lifetime is plotted in Fig.~\ref{fig: varying vw} (upper right). Its evolution can be understood by noting that, for small $H_p \tau_{\rm sw}$, expanding to first order one gets
$\Psi\sim H_p\tau_{\rm sw}= (H R)_p/\sqrt {\Gamma^{-1}K_{\rm sw}}$. For $v_w\lesssim v_{_J}$, the increase in $K_{\rm sw}$ and $(HR)_p$ approximately compensate, and $\Psi$ only shows a small drop corresponding to the $K_{\rm sw}$ peak. In the detonation regime on the other hand, $K_{\rm sw}$ increases, and $\Psi$ shows an increase which is approximately linear. Note that the linear approximation $\Psi\sim H_p \tau_{\rm{sw}}$, which is sometimes adopted in the literature, is less accurate for detonations than for deflagrations and hybrids, as can be inferred from the comparison of the blue with the orange line.

Put together, these ingredients determine the three parameters $f_{1,\rm sw},\,f_{2,\rm sw}$ and $\Omega_{2,\rm sw}$ defining the spectral density \eqref{eq: double power law GW}. The decrease of the first frequency break $f_{1,\rm sw}$ with $v_w$, cf.~Fig.~\ref{fig: varying vw} (lower left), is an effect of the increase of $(HR)_p$ with $v_w$. The second frequency break shows a more complicated evolution with $v_w$, due to the additional $\Delta_w^{-1}$ factor in its definition. For low values of $v_w$, we first observe in Fig.~\ref{fig: varying vw} (lower center) a decrease similar to that of $f_{1,\rm sw}$, $(HR)_p^{-1}$ dependence. The $f_{2,\rm sw}$ curve then deviates from this behaviour, reaches a minimum and subsequently increases towards a peak, located at $v_w=c_s^-$. In the region around and beyond the minimum, the dependence of $f_{2,\text{sw}}$ on $v_w$ is dominated by $\Delta_w^{-1}$. In particular, while $\max(c_s^-,v_w)$ is constant in the deflagration regime $\left(v_w\le c_s^-\right)$, the width of the sound shell $\xi_{\rm shell}$ decreases, with $\xi_{\rm rear}=v_w$ growing faster than $\xi_{\rm front}$, so that $\Delta_w$ decreases and $f_{2,\rm sw}$ increases towards the $v_w=c_s^-$ peak. The situation changes as we enter the hybrid regime. In fact, $\xi_{\rm rear}$ freezes to $c_s^-$, while $\xi_{\rm front}$ keeps growing, though slower than $v_w$. As the factor $\max(c_s^-,v_w)$ is now linearly increasing with $v_w$, this has the net effect that, for $v_w>c_s^-$, $\Delta_w$ keeps decreasing, but slower than in the deflagration regime. The competition with the $(HR)_p^{-1}$ factor determines a change of monotonicity in $f_{2,\rm sw}$, which now mainly follows the $(HR)_p$ dependence. Finally, in the detonation regime the $\Delta_w$ evolution freezes, since both its numerator and denominator increase linearly with $v_w$, and $f_{2,\rm sw}$ is $\propto v_w^{-1}$.

\begin{figure}[t]
\centering
\includegraphics[width=\textwidth]{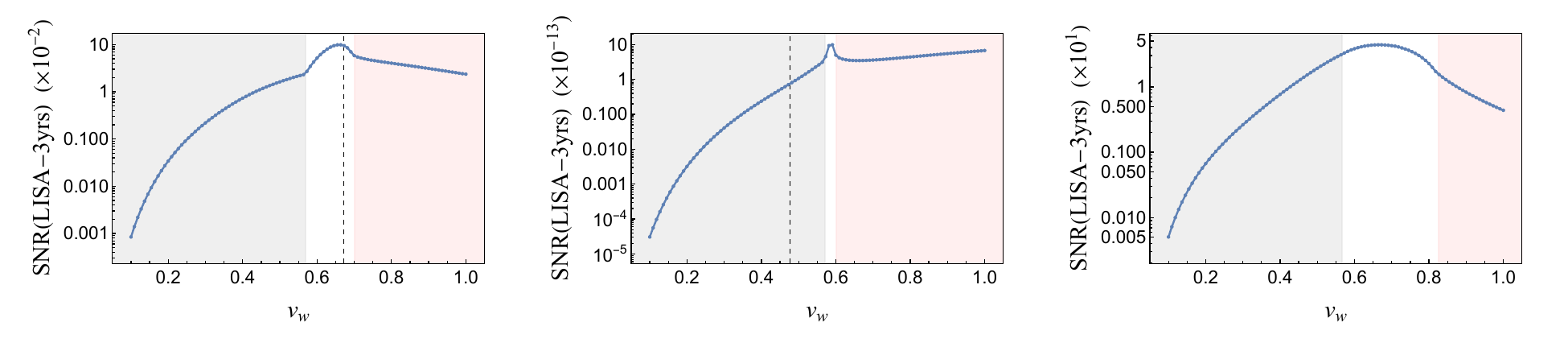}
\caption{Evolution of the SNR with the wall velocity for the benchmark point \texttt{BP1} (left), \texttt{BP2} (centre) and \texttt{BP3} (right). The color code is the same as in Fig.~\ref{fig: varying vw}.}
\label{fig: varying vw SNR}
\end{figure}

The evolution of $h^2\Omega_2$ is the most involved one, since the latter is related to $h^2\Omega_{\rm int}$ as
\begin{align}
h^2\Omega_2 = \frac{1}{\pi}\left(\sqrt 2+ \frac{2 f_2/f_1}{1+f_2^2/f_1^2}\right) h^2\Omega_{\rm int}\,,
\end{align}
and $h^2\Omega_{\rm int}$ itself has an intricate dependence on $v_w$. Before moving to $h^2\Omega_{2}$, we start by analysing the various terms that compose the integrated amplitude.
Besides $a_p$ and $H_p$ that determine the red-shift factor $F_0$, in the expression \eqref{eq: Omega2} for the sound waves amplitude $h^2\Omega_{\rm int, sw}$ the quantities that can vary are $K_{\rm sw}$, $\Psi$ and $(HR)_p$. We have seen that the latter increases linearly with $v_w$, while $K_{\rm sw}$ approximately follows the behaviour of $\kappa_{\rm sw}$ and $\Psi$ is slowly varying for $v_w< v_{_J}$, and  linearly increasing for $v_w\ge v_{_J}$. Overall, $h^2\Omega_{\rm int, sw}$ approximately evolves  as $(K_{\rm sw}\times (HR)_p)^{3/2}$ so we expect a profile monotonically growing up to the $K_{\rm sw}$ peak, and eventually decreasing beyond it. We note here that the competition between $K_{\rm sw}$ and $(HR)_p$ makes the peak structure wider and flatter compared to $K_{\rm sw}$, and the maximum of $h^2\Omega_{\rm int, sw}$ can be somewhat delayed compared to the one of $K_{\rm{sw}}$. 
As $v_w$ approaches the ultra-relativistic limit, $h^2\Omega_{\rm int, sw}$ can either slowly relax  to values larger than the ones found at low $v_w$, or it might even experience again a small increase, in case $(HR)_p$ grows fast enough to overcome the decrease of $K_{\rm sw}$. In Fig.~\ref{fig: varying vw} (lower right), we see that the behaviour described for $h^2\Omega_{\rm int, sw}$ is also followed by $h^2\Omega_{2,\rm sw}$. The largest values are reached around the peak of $K_{\rm{sw}}$, though in the whole range $v_w\gtrsim 0.5$ the differences in the amplitude are at most of order one. 

All this results in a $v_w$-dependence of the SNR ratio, as shown in Fig.~\ref{fig: varying vw SNR} (left). The SNR monotonically increases in the deflagration regime, reaches a maximum around the peak of $K_{\rm{sw}}$ at $v_{w, \rm max}$, and then slightly decreases for larger values of $v_w$. The variation from $v_w= 0.1$  to $v_{w, \rm max}$ is large, approximately four orders of magnitude, while the subsequent evolution is much milder, with the $\rm SNR$ at $v_w\lesssim 1$ smaller than the $\rm SNR$ at $v_{w, \rm max}$ by less than a factor $10$. This  behaviour is qualitatively similar to that of $h^2\Omega_{2,\rm sw}$. Comparing the two, the slightly milder suppression of the SNR at $v_w>v_{_J}$ is understood to arise from the fact that, besides  the amplitude, for $v_w\ge v_{_J}$ the second frequency break $f_{2,\rm sw}$ also  decreases, and allows the spectrum to recentre towards the frequencies to which LISA is more sensitive. 

As can be concluded from Figs.~\ref{fig: varying vw} and Fig.~\ref{fig: varying vw SNR} (left), the signal shows an enhanced dependence on $v_w$ only in the deflagration regime, where changing the value of the wall velocity from $v_w=0.1$ to $v_w=c_s^-$ can lead to variations of several orders of magnitude in $h^2\Omega_{2,\rm sw}$ and in the SNR. For $v_w\ge c_s^-$, the subsequent evolution is much milder, with only a $\mathcal O(10)$ difference between the maximal and minimal values reached therein.
The frequency breaks do not have a too pronounced dependence on $v_w$, with $f_{1,\rm sw}$ decreased from $v_w=0.1$ to $v_w=1$ by a factor $\sim 8.5$ and similarly $f_{2,\rm sw}$ decreased at $v_w=1$ by a factor $\sim 4.5$ compared to the value at $v_w=0.1$, and by a factor $\sim 10$ with respect to its maximal value, as can be inferred from from Figs.~\ref{fig: varying vw} (lower). 

\begin{figure}[t]
\centering
\includegraphics[width=\linewidth]{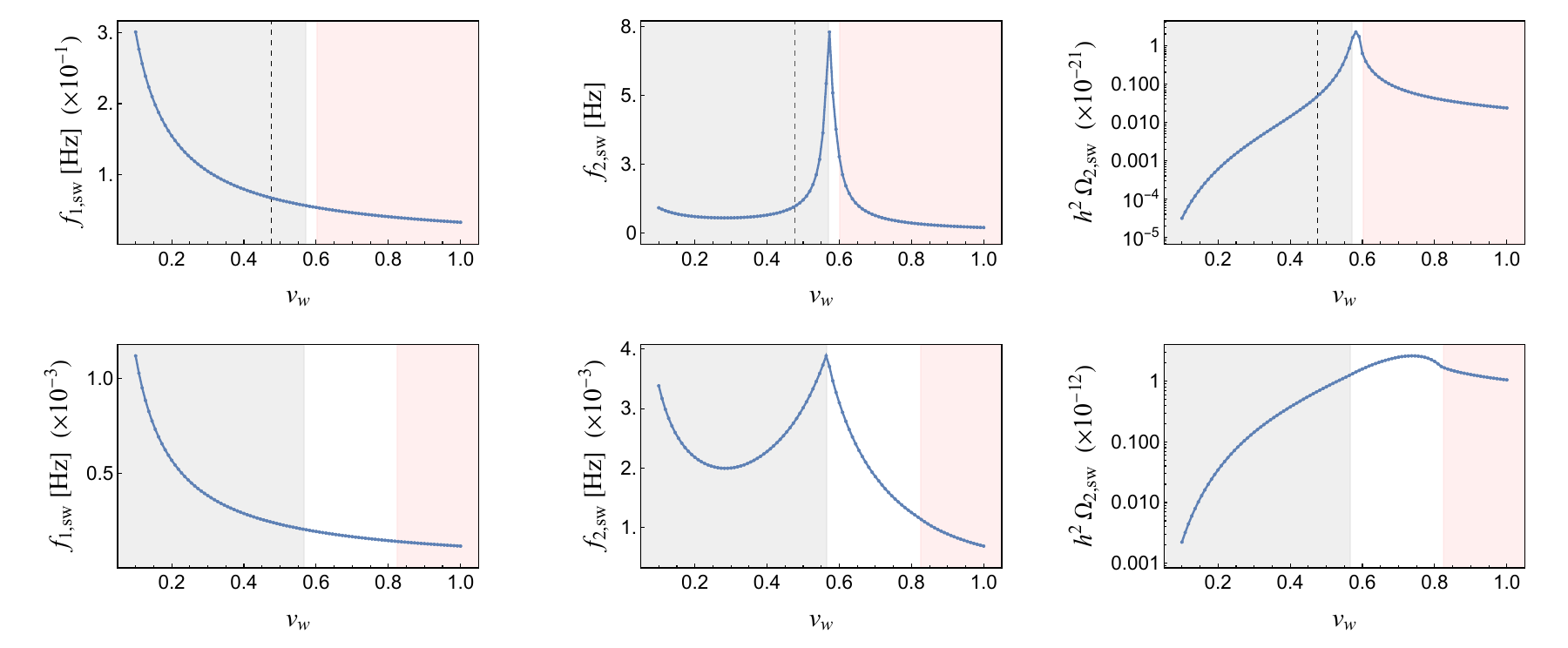}
\caption{Evolution of the cosmological parameters $f_{1,\rm sw}$ (left column), $f_{2,\rm sw}$ (centre column) and $h^2\Omega_{2,\rm sw}$ (right column) with the wall velocity for the deflagration benchmark \texttt{BP2} (upper)  and the ultra-relativistic detonation benchmark \texttt{BP3} (lower). The color code is the same as in Fig.~\ref{fig: varying vw}. The dashed black line is missing in the lower panels due to the absence of a non-relativistic solution to the coupled wall-plasma system of equations.
}
\label{fig: GW_vw_BP2and3}
\end{figure}

To confirm the general trend for the cosmological parameters $f_{1,\rm sw}$, $f_{2,\rm sw}$ and $h^2\Omega_{2,\rm sw}$ and the SNR outlined above, we plot in Fig.~\ref{fig: varying vw SNR} (centre and right) the SNR and in  Fig.~\ref{fig: GW_vw_BP2and3} the cosmological parameters for two other benchmark points, one having a deflagration solution (\texttt{BP2}) and one with an ultra-relativistic wall velocity (\texttt{BP3}). They are given by the input parameters 
\begin{eqnarray}
\texttt{BP2:} && m_s=120 \,\mbox{GeV}, \, \lambda_{hs}=0.74 \quad \mbox{and} \quad \lambda_s=1\\
\texttt{BP3:} && m_s=94 \,\mbox{GeV}, \, \lambda_{hs}=0.925 \quad \mbox{and} \quad \lambda_s=1 \;.
\end{eqnarray}
The qualitative features discussed in the previous paragraphs are found again, with larger variations of the amplitude and of the SNR in the deflagration regime. We note that, as the sound shell gets thinner, the hybrid region gets squeezed, and both the amplitude and the SNR show a more pronounced peak structure for the deflagration benchmark, which originates from the $v_w$-dependence of the efficiency factor. 

\begin{figure}
\centering
\includegraphics[width=0.6\linewidth]{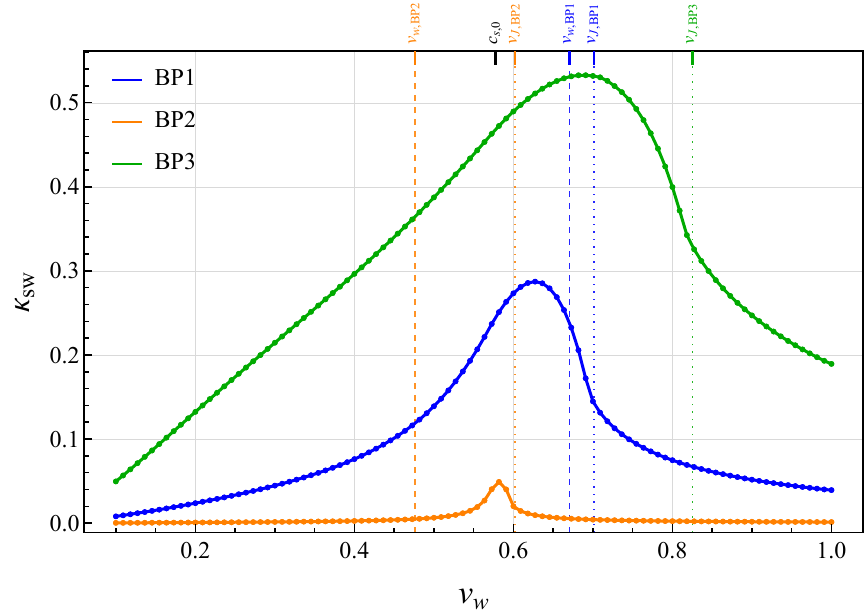}
\caption{Single bubble efficiency factor $\kappa_{\rm sw}$ for the three benchmark points \texttt{BP1} (blue), \texttt{BP2} (orange) and \texttt{BP3} (green). The values of the Jouguet velocity $v_{_J}$ are shown for all three points by the vertical dotted lines. The wall velocity is only shown for \texttt{BP1} and \texttt{BP2} (by the vertical dashed lines), that do have a non-relativistic solution, and the the speed of sound in an ideal relativistic plasma is shown by the black tick. The respective values $c_s^-$ for the three benchmark points  are all close to it.}
    \label{fig: efficiency factors}
\end{figure}

The discussion in this Appendix shows that, given a specific transition pattern, unless the bubble is "sufficiently subsonic" ($v_w\lesssim 0.5$),  depending on the precise value of $v_w$, only variations of up to 1-2 orders of magnitude can be induced in the SNR. The strength of the transition sets the scale for the various coefficients shown in Fig.~\ref{fig: varying vw}. This enters into the GW template \eqref{eq: double power law GW} mainly\footnote{We explicitly checked that the scale for the lifetime factor does not change across the benchmarks considered here.} through the values of $(HR)_p$ and the efficiency factor $K_{\rm sw}$, which govern both the frequency breaks and the amplitude. The efficiency factor $K_{\rm sw}$ follows the behaviour of the efficiency factor $\kappa_{\rm sw}$ of a single bubble, which is shown for the three benchmark points in Fig.~\ref{fig: efficiency factors}. The comparison of the three plots shows the difference in the overall scale, and in the $v_w$-dependence of the three representative cases. It is worth stressing here that, although in this analysis we are treating $v_w$ as an independent parameter to isolate its impact on the SNR once the phase transition pattern is known, the separation between $v_w$ and the strength is clearly fictitious. In the main text, we have seen that the two are actually correlated. 

\begin{figure}
\centering \includegraphics[width=1.05\linewidth]{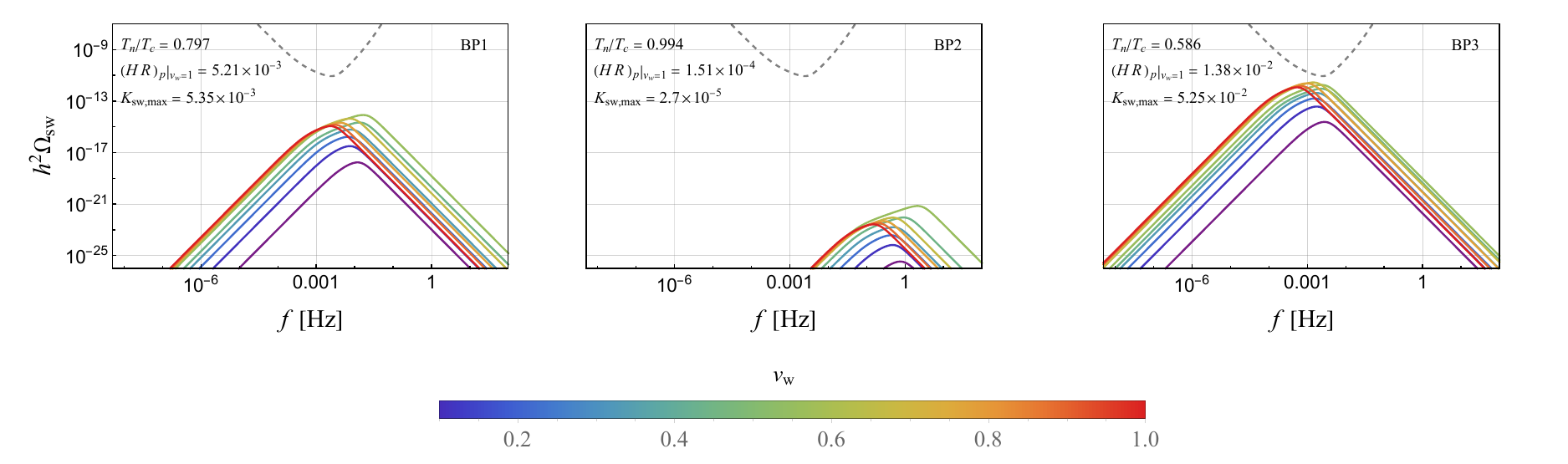}
\caption{Gravitational wave spectrum for \texttt{BP1} (left), \texttt{BP2} (centre), and \texttt{BP3} (right) for several values of the wall velocity $v_w=n\times 10^{-1}$, $n=1,\dots,10$. The values of $(HR)_p$ reported in the panels are calculated for $v_w=1$, while $K_{\rm sw, max}$ stands for the value of $K_{\rm sw}$ at the maximum with respect to $v_w$.
}
\label{fig: spectra}
\end{figure}

To further support the conclusion about the role of the phase transition strength in setting the overall scale of the parameters, we show in Fig.~\ref{fig: spectra} the spectral density $h^2\Omega(f)$ for the three benchmark points and few chosen values of $v_w$. Although we have seen that the impact of the wall velocity on $\alpha_p$ is limited, for each panel we chose to display the value of $T_n/T_c$ to keep track of the transition strength through an a-priori parameter, by which we mean a parameter determined by bubble nucleation that is independent of the successive dynamics. As can be clearly seen in the plots, the efficiency $K_{\rm sw}$ and the product $(HR)_p$ follow the strength of the PT. Once the scales of these two parameters are set, the spectral curves $h^2\Omega_{\rm sw}$ move around as we vary the wall velocity in agreement with the variations of $f_{1,\rm sw}$, $f_{2,\rm sw}$ and $h^2\Omega_{2,\rm sw}$ outlined above, but their peak region remains approximately confined in the same portion of the plane.  

These observations clearly show that the difficulty in reaching observable signals for non-relativistic walls in the models we have investigated is not related to a damping of the GW source for $v_w\lesssim v_{_J}$ (our analysis finds precisely the opposite), but rather to the fact that observable signals require too strong transitions for the plasma to build enough friction and stop the wall. 
Stronger transitions are associated with larger values of both $(HR)_p$ and $K_{\rm sw}$. An increase of the former leads to a larger amplitude, but also shifts $f_{1,\rm sw}$ and $f_{2, \rm sw}$ to smaller frequencies, eventually de-centering the spectral peak with respect to the dip in the LISA sensitivity curve. On the other hand, an increase in $K_{\rm sw}$ would shift the spectral curves upwards while keeping the frequency breaks unchanged. 
If non-relativistic walls could be found for those transitions that our analysis classified as ultra-relativistic detonations, Fig.~\ref{fig: varying vw SNR} suggests that an enhancement of roughly one order of magnitude in the SNR could be obtained, compared to the value found when imposing $v_w\lesssim 1$.

\printbibliography

\end{document}